\documentclass[aps,prd,notitlepage,showpacs,nofootinbib,superscriptaddress]{revtex4-2}
\usepackage[utf8]{inputenc}
\usepackage[margin=2cm]{geometry}
\usepackage{graphicx,booktabs,array,multirow,amsmath,amssymb,braket,float,comment,slashed,adjustbox}
\usepackage[caption=false]{subfig}
\usepackage[usenames,dvipsnames]{color}
\definecolor{darkred}{rgb}{0.6,0,0}
\usepackage[colorlinks=true,citecolor=darkred,urlcolor=darkred,linkcolor=darkred,pdfborder={0 0 0}]{hyperref}
\makeatletter
\renewcommand\paragraph{\@startsection{paragraph}{4}
  {\z@}{1.0ex plus 0.5ex minus 0.2ex}{-1em}
  {\normalfont\normalsize\bfseries}}
\makeatother
\begin{document}
\begin{flushright}
CQUeST-2026-0801\\
IISc/CHEP/2026/7
\end{flushright}

\title{Scotogenic Dark Matter under Kination: Muon Collider Signatures}

\author{Eung Jin Chun}\email{ejchun@kias.re.kr}
\affiliation{Korea Institute for Advanced Study, Seoul 02455, Korea}
\author{Sanjoy Mandal}
\email{smandal@kias.re.kr}
\affiliation{Korea Institute for Advanced Study, Seoul 02455, Korea}
\author{Abhishek Roy}
\email{abhishek@sogang.ac.kr}
\affiliation{Center for Quantum Spacetime, Sogang University, 35 Baekbeom-ro, Mapo-gu, Seoul, 121-742, South Korea}
\affiliation{Department of Physics, Sogang University, 35 Baekbeom-ro, Mapo-gu, Seoul, 121-742, South Korea}
\author{Chandrima Sen}
\email{chandrimas@iisc.ac.in}
\affiliation{Theoretical Physics Division, Physical Research Laboratory, Ahmedabad, 380009, Gujarat, India}
\affiliation{Centre for High Energy Physics, Indian Institute of Science, Bangalore 560012, India}

\begin{abstract}
We investigate fermionic dark matter in the scotogenic model within a non-standard cosmological history and explore its discovery prospects at a future $10~\mathrm{TeV}$ muon collider. For a compressed spectrum of the lightest singlet Majorana fermion $N_1$ and the inert scalars, efficient co-annihilation and scalar-pair annihilation lead to an underabundant dark matter relic in standard cosmology. An early kination-dominated epoch can restore the observed relic abundance through an enhanced expansion rate, while accommodating order-one Yukawa couplings consistent with neutrino oscillation data and existing experimental constraints. For representative dark matter masses of $260$--$480~\mathrm{GeV}$, the observed abundance is recovered for kination--radiation equality temperatures of $T_{\rm RH}\simeq0.3$--$1~\mathrm{GeV}$. Large muon-flavor Yukawa couplings substantially enhance charged scalar and heavy singlet fermion pair production at a muon collider. Our detector-level analysis of dilepton, trilepton, and inclusive $\geq4\ell$ signatures with missing transverse momentum reveals excellent discovery prospects. In particular, the nearly background-free $\geq4\ell$ channel can probe visible cross-sections as small as $\mathcal{O} (10^{-3})~\mathrm{fb}$ at an integrated luminosity of $10~\mathrm{ab}^{-1}$. These results establish a connection between radiative neutrino mass generation, fermionic dark matter, and the pre-BBN expansion history that can be explored at a high energy muon collider. 

\end{abstract}

\maketitle

{\hypersetup{linkcolor=black}
\tableofcontents}
%%%%%%%%%%%%%%%%%%%%
\section{Introduction}
%%%%%%%%%%%%%%%%%%%%%%%%
The origin of neutrino masses and the nature of dark matter~(DM) remain two of the most compelling open questions in
particle physics and cosmology~\cite{deSalas:2020pgw,Esteban:2020cvm,Capozzi:2021fjo,Planck:2018vyg}.
An attractive possibility is that both phenomena originate
from a common new physics sector. One of the simplest
realizations of this idea is the scotogenic model~\cite{Ma:2006km,Tao:1996vb}, which extends the Standard
Model (SM) by an inert scalar doublet $\Phi$ and three
singlet Majorana fermions $N_i$ ($i=1,2,3$), all odd under
an exact $\mathbb{Z}_2$ symmetry. This symmetry forbids
tree-level neutrino mass generation and stabilizes the
lightest $\mathbb{Z}_2$-odd particle, providing a viable
DM candidate. Neutrino masses arise radiatively at one loop
through the exchange of the singlet fermions and neutral
inert scalars. When the lightest singlet fermion $N_1$
constitutes DM, the same Yukawa interactions connect
neutrino mass generation, DM phenomenology, charged lepton
flavor violation (cLFV), and collider signatures \cite{AristizabalSierra:2008cnr,Ahriche:2018ger}.

The thermal relic abundance of fermionic DM in the
scotogenic model depends strongly on the mass hierarchy
within the $\mathbb{Z}_2$-odd sector. Away from the
co-annihilation regime, the relic abundance is primarily
determined by $N_1N_1$ annihilation into SM leptons through
inert scalar exchange. The leading unsuppressed contribution
is $p$-wave, typically requiring sizable Yukawa couplings
to reproduce the observed relic abundance. However, the
same couplings induce cLFV processes, imposing stringent
constraints on their flavor structure~\cite{Vicente:2014wga,Chun:2023vbh,Roy:2025moo}.
In a compressed spectrum, co-annihilation between $N_1$
and the inert scalars, together with the electroweak gauge
and Yukawa-mediated annihilations of the latter, can
substantially enhance the effective annihilation cross-section~\cite{Avnish:2023zbl,Lindner:2016kqk,Klasen:2013jpa,Baumholzer:2019twf}. For sufficiently light and nearly
degenerate states, these processes deplete the DM abundance
below the observed value in standard cosmology. Alternative
production mechanisms, such as conversion-driven freeze-out~\cite{Garny:2017rxs, DAgnolo:2017dbv, Heeck:2022rep, Sahoo:2026xlh}
and freeze-in~\cite{Molinaro:2014lfa, Hessler:2016kwm, Longas:2026yxq,Belanger:2026tpt}, can recover the observed abundance but
typically require suppressed DM Yukawa interactions,
limiting the associated Yukawa-mediated collider signatures.

The above conclusions rely on the assumption that the
Universe was radiation dominated during DM freeze-out.
However, the expansion history prior to Big Bang
nucleosynthesis (BBN) remains poorly constrained~\cite{Allahverdi:2020bys}.
In particular, the early Universe may have experienced
a kination-dominated epoch, characterized by an energy
component with an equation-of-state parameter $w=1$ and
an energy density scaling as $\rho_\phi\propto a^{-6}$,
where $a$ is the cosmological scale factor~\cite{Spokoiny:1993kt,Joyce:1996cp,Peebles:1998qn}.
The resulting enhancement of the Hubble expansion rate
leads to earlier DM freeze-out and reduces the subsequent
depletion of its abundance~\cite{Kamionkowski:1990ni,Pallis:2005hm, Arbey:2008kv,Visinelli:2017qga, Salati:2002md}. Consequently, regions of
parameter space that predict an underabundant thermal
relic in standard cosmology can become viable without
modifying the underlying particle physics interactions.

In this work, we investigate fermionic DM in the scotogenic
model with a compressed $N_1$--inert-scalar spectrum, assuming an
early kination-dominated epoch during freeze-out. We study the
parameter space compatible with the observed DM abundance, neutrino
oscillation data and the relevant theoretical and experimental
constraints. The radiative neutrino mass relation,
$m_\nu\propto\lambda_5(Y^\nu)^2$, permits order-one Yukawa
couplings for sufficiently small $|\lambda_5|$. In standard
cosmology, however, the observed abundance constrains these couplings
and the mass splittings, and some compressed spectra remain
underabundant even when Yukawa-mediated annihilations are negligible.
During kination, the temperature $T_{\rm RH}$ of kination--radiation
equality provides an additional cosmological parameter. For a fixed
particle physics point that is underabundant in standard cosmology,
a suitable $T_{\rm RH}$ can enhance the relic abundance, provided the
required value is consistent with BBN and thermal freeze-out. Thus
the same small $|\lambda_5|$ and large Yukawa couplings that enhance
annihilation can be compatible with the observed DM abundance.

This region offers particularly promising discovery
prospects at a future high energy muon collider~\cite{Delahaye:2019omf,Li:2023tbx,
InternationalMuonCollider:2025sys,Stratakis:2025ofm,AlAli:2021let,Aime:2022flm, Han:2020uak,Mondal:2026gil}.
Unlike conventional electroweak production, the
Yukawa-mediated processes are directly sensitive to the
muon-flavor structure of the neutrino Yukawa matrix.
In particular, sizable muon-flavor Yukawa couplings
enhance charged scalar pair production,
$\mu^+\mu^-\to H^+H^-$, through $t$-channel singlet
fermion exchange, and enable direct singlet fermion
production, $\mu^+\mu^-\to N_iN_j$, through charged
scalar exchange. The subsequent decays of the heavier
$\mathbb{Z}_2$-odd particles into SM leptons and the
stable DM candidate lead to characteristic multilepton
signatures accompanied by missing transverse momentum.

We investigate these signatures at a muon collider
operating at $\sqrt{s}=10~\mathrm{TeV}$ and perform a
detector-level analysis of the $2\ell$, $3\ell$, and
$\geq4\ell$ final states with missing transverse momentum.
These channels provide complementary probes of the
inert scalar and heavy singlet fermion sectors, with
the higher lepton multiplicities offering particularly
strong projected sensitivity owing to their suppressed SM backgrounds. Our analysis thus establishes a connection
between the cosmological viability of fermionic DM and
the collider accessibility of the particles responsible
for radiative neutrino mass generation. Conversely,
measurements of the spectrum and Yukawa interactions could, together
with information on the remaining model parameters, constrain the
pre-BBN expansion history needed to reproduce the observed abundance.

The remainder of this paper is organized as follows.
In Sec.~\ref{sec:model}, we introduce the scotogenic
framework and summarize the relevant theoretical and
experimental constraints. In Sec.~\ref{sec:DMobs}, we
investigate fermionic DM freeze-out in standard and
kination-dominated cosmologies. In Sec.~\ref{sec:production},
we discuss the production and decay phenomenology of the
new particles at a $10~\mathrm{TeV}$ muon collider following our detector-level
analysis and the corresponding discovery prospects.
Finally, we conclude in Sec.~\ref{sec:conclusion}. 
%%%%%%%%%%%%%%%%%%%%%%
%%%%%%%%%%%%%%%%%%%%%%%%%%%%%%%%%%%%%%%%%%%%%%%%%%%%%%%%%
\section{The scotogenic framework}
\label{sec:model}
%%%%%%%%%%%%%%%%%%%%%%%%%%%%%%%%%%%%%%%%%%%%%%%%%
\subsection{Particle content and Lagrangian}
\label{subsec:lagrangian}
The scotogenic model~\cite{Ma:2006km,Tao:1996vb} extends the SM by an inert
scalar doublet $\Phi\sim(\mathbf{1},\mathbf{2},1/2)$ and three singlet
Majorana fermions $N_i\sim(\mathbf{1},\mathbf{1},0)$, $i=1,2,3$. These new
fields are odd under an exact $\mathbb{Z}_2$ symmetry, while all SM fields
are even. The symmetry forbids a tree-level neutrino Yukawa coupling to the
SM Higgs doublet $H$. Because it remains unbroken ($\langle\Phi\rangle=0$),
it also stabilizes the lightest $\mathbb{Z}_2$-odd state. The relevant Yukawa
and mass terms are
\begin{equation}
-\mathcal{L}_{Y}\supset Y^{\ell}_{\alpha\beta}\,\overline{L}_\alpha H\,\ell_{R\beta}
+Y^{\nu}_{i\alpha}\,\overline{N}_i\,\tilde\Phi^\dagger L_\alpha
+\frac{1}{2}M_{N_i}\,\overline{N_i^c}N_i+\text{h.c.},
\label{eq:LagYL}
\end{equation}
where $\tilde\Phi=i\sigma_2\Phi^*$, $L_\alpha$ are the lepton doublets with
$\alpha=e,\mu,\tau$, and we work in the basis in which both the charged lepton
Yukawa matrix and the singlet mass matrix are diagonal. The $3\times3$ complex
matrix $Y^\nu_{i\alpha}$ couples the singlet $N_i$ to the lepton flavor
$\alpha$. It controls neutrino masses, dark matter interactions, cLFV and the collider signals discussed below. The scalar potential is
\begin{align}
V={}&\mu_1^2\,H^\dagger H+\mu_2^2\,\Phi^\dagger\Phi
+\frac{\lambda_1}{2}(H^\dagger H)^2+\frac{\lambda_2}{2}(\Phi^\dagger\Phi)^2
+\lambda_3(H^\dagger H)(\Phi^\dagger\Phi)+\lambda_4(\Phi^\dagger H)(H^\dagger\Phi)
\nonumber\\
&+\frac{\lambda_5}{2}\left[(\Phi^\dagger H)^2+\text{h.c.}\right].
\label{eq:potential}
\end{align}
A complex phase of $\lambda_5$ can be removed by a rephasing of $\Phi$, so we
take $\lambda_5$ real without loss of generality.

\subsection{Scalar spectrum}
\label{subsec:spectrum}
After electroweak symmetry breaking, in unitary gauge,
\begin{equation}
H=\begin{pmatrix}0\\[2pt](v+h)/\sqrt2\end{pmatrix},\qquad
\Phi=\begin{pmatrix}H^+\\[2pt](H^0+iA^0)/\sqrt2\end{pmatrix},
\label{eqmass}
\end{equation}
where $v\simeq246$~GeV and $h$ is the SM-like Higgs boson with
$M_h\simeq125$~GeV. The inert doublet contains a charged scalar $H^\pm$, a
CP-even neutral scalar $H^0$ and a CP-odd neutral scalar $A^0$, with masses
\begin{equation}
M_{H^\pm}^2=\mu_2^2+\frac{\lambda_3}{2}v^2,\qquad
M_{H^0}^2=\mu_2^2+\lambda_Lv^2,\qquad
M_{A^0}^2=\mu_2^2+\bar\lambda_Lv^2,
\label{eq:scalar_masses}
\end{equation}
where $\lambda_L\equiv(\lambda_3+\lambda_4+\lambda_5)/2$ and
$\bar\lambda_L\equiv(\lambda_3+\lambda_4-\lambda_5)/2$. The mass splittings
within the doublet are
\begin{equation}
M_{H^0}^2-M_{A^0}^2=\lambda_5v^2,\qquad
M_{H^\pm}^2-M_{H^0,A^0}^2=-\frac{1}{2}(\lambda_4\pm\lambda_5)v^2 .
\label{eq:splittings}
\end{equation}
In this work we focus on small $|\lambda_5|$, with benchmark values of order $10^{-11}$, so $H^0$ and $A^0$ are degenerate to
an extremely good approximation, $|M_{H^0}-M_{A^0}|\simeq|\lambda_5|v^2/(2M_{H^0})\sim\mathrm{eV}$.
We therefore write $M_{\eta^0}\equiv M_{H^0}\simeq M_{A^0}$, and we use
$\eta$ to denote any of the inert scalars $H^\pm$, $H^0$, $A^0$. The splitting
between the charged and neutral states is controlled by $\lambda_4$. 

\subsection{Radiative neutrino masses}
\label{subsec:numass}
Neutrino masses are generated at one loop through the exchange of $N_k$ and
the neutral inert scalars~\cite{Ma:2006km}:
\begin{equation}
(m_\nu)_{\alpha\beta}=\sum_{k=1}^3Y^\nu_{k\alpha}\,\Lambda_k\,Y^\nu_{k\beta}
\equiv\left(Y^{\nu T}\Lambda\,Y^\nu\right)_{\alpha\beta},
\label{eq:numass}
\end{equation}
with $\Lambda={\rm diag}(\Lambda_1,\Lambda_2,\Lambda_3)$ and
\begin{equation}
\Lambda_k=\frac{M_{N_k}}{32\pi^2}\left[
\frac{M_{H^0}^2}{M_{H^0}^2-M_{N_k}^2}\ln\frac{M_{H^0}^2}{M_{N_k}^2}
-\frac{M_{A^0}^2}{M_{A^0}^2-M_{N_k}^2}\ln\frac{M_{A^0}^2}{M_{N_k}^2}\right].
\label{eq:Lambda}
\end{equation}
The two terms cancel for $M_{H^0}=M_{A^0}$. As a result $\Lambda_k\propto\lambda_5$
at leading order, and neutrino masses vanish in
the limit $\lambda_5\to0$, in which lepton number is restored. The smallness
of $\lambda_5$ is therefore technically natural~\cite{Vicente:2014wga}, and it
allows large Yukawa couplings for fixed neutrino masses. This feature is
central to our analysis. We parametrize the Yukawa matrix in terms of low energy observables with the
Casas--Ibarra parametrization~\cite{Casas:2001sr,Toma:2013zsa},
\begin{equation}
Y^\nu=\Lambda^{-1/2}\,R\,\hat m_\nu^{1/2}\,U_{\rm lep}^\dagger,
\label{eq:Ynu}
\end{equation}
where $\hat m_\nu={\rm diag}(m_1,m_2,m_3)$, $U_{\rm lep}$ is the leptonic
mixing matrix defined by $U_{\rm lep}^T\,m_\nu\,U_{\rm lep}=\hat m_\nu$, and $R$
is an arbitrary complex orthogonal matrix, $R^TR=1$. The neutrino mass
differences and mixing angles are taken from global fits to oscillation
data~\cite{deSalas:2020pgw,Esteban:2020cvm,Capozzi:2021fjo}. The remaining
freedom resides in $R$, the lightest neutrino mass and the Majorana phases.

\subsection{Theoretical and experimental constraints}
\label{subsec:constraints}
%%%%%%%%%%%%%%%%%%%%%%%%%%%%%%
The parameter space of the scotogenic model is subject to several
theoretical and experimental constraints on the scalar mass spectrum,
quartic couplings, and neutrino Yukawa interactions. These constraints
are particularly relevant to the present study, as they directly
impact the dark matter phenomenology and collider signatures.
In the following, we summarize the constraints used in the numerical
analysis. 
%%%%%%%%%%%%%%%%%%%%%%%%%%%
\paragraph*{Vacuum stability.}
The potential of Eq.~\eqref{eq:potential} is bounded from below at tree level
if~\cite{Barbieri:2006dq}
\begin{equation}
\lambda_1>0,\qquad\lambda_2>0,\qquad
\lambda_3>-\sqrt{\lambda_1\lambda_2},\qquad
\lambda_3+\lambda_4-|\lambda_5|>-\sqrt{\lambda_1\lambda_2}\, .
\label{eq:BFB}
\end{equation}
We also impose $\mu_2^2>0$ and positive inert scalar squared masses,
and work in the inert vacuum with $\langle\Phi\rangle=0$. We require
perturbative quartic and Yukawa couplings, $|\lambda_i|<4\pi$ and
$|Y^\nu_{k\alpha}|\lesssim\sqrt{4\pi}$.

\paragraph*{LEP.}
The measured $Z$ and $W$ widths constrain their decays into pairs of inert
scalars~\cite{Cao:2007rm,Barbieri:2006dq}, and the absence of
$e^+e^-\to H^+H^-$ at LEP bounds the charged scalar
mass~\cite{Pierce:2007ut,LEP:2000pgt}. Together these give
\begin{equation}
M_{H^0}+M_{A^0}>M_Z,\qquad 2M_{H^\pm}>M_Z,\qquad
M_{H^\pm}+M_{H^0,A^0}>M_W,\qquad M_{H^\pm}\gtrsim70~\text{GeV}.
\label{eq:LEP}
\end{equation}
The reinterpretation of LEP-II neutralino searches provides additional
constraints in the low-mass region with $M_{H^0}\lesssim80$~GeV and
$M_{A^0}\lesssim100$~GeV, depending on the neutral scalar mass
splitting~\cite{Lundstrom:2008ai}. These bounds are automatically satisfied
by the benchmark spectra, which have $M_\eta\gtrsim270$~GeV.

\paragraph*{Electroweak precision data.}
Loops of the inert doublet contribute to the oblique parameters $S$ and
$T$~\cite{Barbieri:2006dq,Arcadi:2019lka,Ahriche:2017iar}, which are
constrained by $Z$-pole data~\cite{ALEPH:2005ab}. We compute them following
Refs.~\cite{Barbieri:2006dq,Belyaev:2016lok} and compare with the global fit
of Ref.~\cite{Lu:2022bgw},
\begin{equation}
S_{\rm exp}=0.05\pm0.08,\qquad T_{\rm exp}=0.09\pm0.07,\qquad
\rho_{ST}=+0.92,
\label{eq:ST}
\end{equation}
with $U=0$. The dominant contribution is to $T$, which vanishes when the
charged and neutral states are degenerate. For nearly degenerate $H^0$ and
$A^0$, it is approximately~\cite{Barbieri:2006dq}
\begin{equation}
T\simeq\frac{(M_{H^\pm}-M_{H^0})(M_{H^\pm}-M_{A^0})}{24\pi^2\alpha_{\rm em}v^2}.
\label{eq:T}
\end{equation}
For the benchmark splittings, $M_{H^\pm}-M_{\eta^0}\simeq19$--$40$~GeV,
this gives $T\lesssim0.016$. We impose the electroweak precision
constraints on the scanned points using the correlated $S$--$T$ fit.

\paragraph*{Charged-lepton flavor violation.}
The Yukawa couplings of Eq.~\eqref{eq:LagYL} induce cLFV at one loop through
$N_k$--$H^\pm$ exchange~\cite{Toma:2013zsa,Vicente:2014wga}. The radiative
decays are given by
\begin{equation}
\mathrm{BR}(\ell_\alpha\to\ell_\beta\gamma)=\frac{3(4\pi)^3\alpha_{\rm em}}{4G_F^2}\,
|A_D|^2\,\mathrm{BR}(\ell_\alpha\to\ell_\beta\nu_\alpha\bar\nu_\beta),
\qquad
A_D=\sum_{k=1}^3\frac{Y^{\nu*}_{k\beta}Y^\nu_{k\alpha}}{2(4\pi)^2}\,
\frac{1}{M_{H^\pm}^2}\,F_2\!\left(\frac{M_{N_k}^2}{M_{H^\pm}^2}\right),
\label{eq:lfv}
\end{equation}
with
$F_2(x)=\left(1-6x+3x^2+2x^3-6x^2\ln x\right)/\left[6(1-x)^4\right]$.
The three-body decays $\ell_\alpha\to3\ell_\beta$ receive additional
photon-penguin, $Z$-penguin and box contributions, which become important for
large Yukawa couplings~\cite{Toma:2013zsa}. We impose the current
limits~\cite{MEGII:2025gzr,BaBar:2009hkt,Belle:2021ysv,SINDRUM:1987nra}
\begin{equation}
\begin{aligned}
\mathrm{BR}(\mu\to e\gamma)&<1.5\times10^{-13}, &\qquad
\mathrm{BR}(\tau\to e\gamma)&<3.3\times10^{-8},\\
\mathrm{BR}(\tau\to\mu\gamma)&<4.2\times10^{-8}, &\qquad
\mathrm{BR}(\mu\to3e)&<1.0\times10^{-12}.
\end{aligned}
\label{eq:lfv_limits}
\end{equation}
Among these, $\mu\to e\gamma$ and $\mu\to3e$ are the most constraining. With
$\mathcal{O}(1)$ Yukawa couplings they require suppressed products
$Y^{\nu*}_{k\mu}Y^\nu_{ke}$ or cancellations among the $N_k$ contributions.
This restricts the allowed Yukawa textures (Sec.~\ref{subsec:yukawa}).
%The status of the individual illustrative benchmarks is discussed in Appendix~\ref{app:BPs}.

\paragraph*{Higgs diphoton rate.}
The charged scalar couples to the Higgs boson through
$\mathcal{L}\supset-\lambda_3v\,hH^+H^-$ and contributes to $h\to\gamma\gamma$
at one loop~\cite{Arhrib:2012ia}. We define the signal strength
\begin{equation}
R_{\gamma\gamma}=\frac{\Gamma(h\to\gamma\gamma)}{\Gamma^{\rm SM}(h\to\gamma\gamma)}\, ,
\label{eq:Rgg}
\end{equation}
and compare it with the ATLAS and CMS measurements,
$R_{\rm ATLAS}=1.04^{+0.10}_{-0.09}$~\cite{ATLAS:2022tnm} and
$R_{\rm CMS}=1.12\pm0.09$~\cite{CMS:2021kom}. Following
Refs.~\cite{Kraml:2019sis,Belanger:2024wca}, we combine them in a $\chi^2$
function and retain points with $\Delta\chi^2=\chi^2-\chi^2_{\rm min}<4$,
corresponding to the 95\% confidence level. Since
$M_{H^\pm}\simeq298$--$502$~GeV in our benchmarks, the charged scalar loop is
suppressed, and $R_{\gamma\gamma}$ lies close to unity unless $|\lambda_3|$ is
large. 
%%%%%%%%%%%%%%%%%%%%% Smodels Search %%%%%%%%%%%%%%%%%%%

\begin{table}[htbp]
	\centering
	%\footnotesize
	\setlength{\tabcolsep}{5pt}
	\renewcommand{\arraystretch}{1.15}
	\begin{tabular}{@{}llll@{}}
		\toprule
		\textbf{Signature} & \textbf{Production} & \textbf{ATLAS} & \textbf{CMS} \\
		\midrule
		\multicolumn{4}{@{}l}{\textit{Prompt searches}} \\
		\addlinespace[2pt]
		Monojet
		& \(H_iH_j+j_{\rm ISR}\)
		& \texttt{EXOT-2018-06}~\cite{ATLAS:2021kxv}
		& \texttt{EXO-20-004}~\cite{CMS:2021far} \\
		0 leptons + jets
		& \(H_iH_j+4j\)
		& \texttt{SUSY-2016-07}~\cite{ATLAS:2017mjy}
		& -- \\
		2 soft leptons + jets
		& \(H^+H^-,\,H^0A^0\)
		& \texttt{SUSY-2018-16}~\cite{ATLAS:2019lng}
		& -- \\
		2--3 soft leptons
		& \(H^\pm H^0\)
		& --
		& \texttt{SUS-18-004}~\cite{CMS:2021edw} \\
		High-\(p_T\) ISR, multi-leptons (jets)
		& \(H^+H^-\)
		& --
		& \texttt{SUS-23-003}~\cite{CMS:2025ttk} \\
		\midrule
		\multicolumn{4}{@{}l}{\textit{Long-lived \(H^\pm\) searches}} \\
		\addlinespace[2pt]
		Disappearing track
		& \(H^+H^-(H_i)\)
		& \texttt{SUSY-2016-06}~\cite{ATLAS:2017oal}
		& -- \\
		\quad (\(H^\pm\to A^0\pi^\pm\))
		& \(H^+H^-(H_i)\)
		& \texttt{SUSY-2018-19}~\cite{ATLAS:2022rme}
		& -- \\
		& \(H^+H^-,\,H^\pm H_i\)
		& --
		& \texttt{EXO-19-010}~\cite{CMS:2020atg} \\
		\addlinespace[2pt]
		Heavy Stable Charged Particles (HSCP)
		& \(H^+H^-(H_i)\)
		& \texttt{SUSY-2016-32}~\cite{ATLAS:2019gqq}
		& \texttt{EXO-13-006}~\cite{CMS:2015lsu} \\
		\bottomrule
	\end{tabular}
	\caption{LHC searches used to constrain the parameter points with \texttt{SModelS-3.2.1}~\cite{Altakach:2024jwk}, arranged by experimental signature. For each search, the production column gives the relevant final states produced in $pp$ collisions, where $H_i,H_j\in\{H^0,A^0,H^\pm\}$. The \texttt{ATLAS-} and \texttt{CMS-} prefixes are omitted from the analysis identifiers, and a dash means that no search from that experiment is listed for the entry. }
	\label{tab:Search_LHC}
\end{table}
%%%%%%%%%%%%%%%%%%%%%%%%%%%%%%%%%%%%%%%%
\paragraph*{Existing Collider Searches.} 
The $Z_2$-odd scalars $H^0$, $A^0$ and $H^\pm$ can be pair-produced at the LHC and are therefore constrained by existing searches. We evaluate these constraints with \texttt{SModelS-3.2.1}~\cite{Altakach:2024jwk}, which decomposes the signal of each parameter point into simplified-model topologies and compares it with published ATLAS and CMS results. Tab.~\ref{tab:Search_LHC} lists the searches used, covering both prompt decays and heavy stable charged particles; the latter are relevant for long-lived $H^\pm$. We exclude a point if the ratio of its predicted cross-section to the 95\% confidence-level upper limit satisfies $r=\sigma_{\mathrm{pred}}/\sigma_{\mathrm{UL}}\geq 1$ for at least one analysis.

%%%%%%%%%%%%%%%%%%%%%%%%%
\section{Fermionic DM in standard and kination cosmologies}
\label{sec:DMobs}
%%%%%%%%%%%%%%%%%%%%%%%%%%%%%%%%%%%%%%%%%%%%%
\subsection{Thermal freeze-out and co-annihilation}
\label{subsec:freezeout}
%%%%%%%%%%%%%%%%%%%%%%%%%%%
\paragraph*{Setup.}
The unbroken $\mathbb{Z}_2$ symmetry renders the lightest
$\mathbb{Z}_2$-odd particle stable. We identify the lightest singlet
Majorana fermion $N_1$ as the dark matter candidate and therefore impose
the hierarchy $M_{N_1}<M_{H^0},\,M_{A^0},\,M_{H^\pm},\,M_{N_{2,3}}$.
We label the two heavier singlets $N_2$ and $N_3$ without imposing an
ordering on their masses. Since $N_1$ is a gauge singlet, its interactions
with the SM are mediated by the inert doublet through the Yukawa term
$Y^\nu_{1\alpha}\overline{N}_1\tilde\Phi^\dagger L_\alpha$
in Eq.~\eqref{eq:LagYL}. We denote the predicted relic abundance by $\Omega_{N_1}h^2$ and the
observed DM abundance by $\Omega_{\rm DM}^{\rm obs}h^2\simeq0.12$.
We define
\begin{equation}
y_1\equiv\Big(\sum_{\alpha}|Y^\nu_{1\alpha}|^2\Big)^{1/2},
\label{eq:y1}
\end{equation}
which controls both the $N_1$ annihilation rate and its conversion into
the inert scalars, $\eta\in\{H^0,A^0,H^\pm\}$. The couplings
$Y^\nu_{2\alpha}$ and $Y^\nu_{3\alpha}$ of the heavier singlets do not
enter $N_1$ processes directly, but they do enter the annihilation of
the inert scalars, which becomes relevant in the compressed regime
discussed below.

In general, when several $\mathbb{Z}_2$-odd states $\chi_i$ are close in
mass to $N_1$, their abundances obey coupled Boltzmann equations. As long as the odd states remain in chemical
equilibrium with one another, through (inverse) decays such as
$H^\pm\leftrightarrow N_1\ell^\pm$ and conversions such as
$N_1\ell\leftrightarrow\eta\,V$ with $V$ a gauge boson, these equations
reduce to a single equation for the total abundance
$Y=\sum_i n_i/s$~\cite{Griest:1990kh,Edsjo:1997bg},
\begin{equation}
\frac{dY}{dx}=-\frac{s\,\langle\sigma_{\rm eff}v\rangle}{x\,H(x)}
\left(Y^2-Y_{\rm eq}^2\right),\qquad x\equiv\frac{M_{N_1}}{T},
\label{eq:Boltzmann}
\end{equation}
where the effective annihilation cross-section is
\begin{equation}
\sigma_{\rm eff}=\sum_{i,j}\sigma_{ij}\,\frac{g_ig_j}{g_{\rm eff}^2}
(1+\Delta_i)^{3/2}(1+\Delta_j)^{3/2}e^{-x(\Delta_i+\Delta_j)},\quad
g_{\rm eff}=\sum_i g_i(1+\Delta_i)^{3/2}e^{-x\Delta_i},\quad
\Delta_i=\frac{M_i-M_{N_1}}{M_{N_1}}.
\label{eq:sigeff}
\end{equation}
Here $g_{N_1}=2$, $g_{H^0}=g_{A^0}=1$ and $g_{H^\pm}=2$ counts the
two charged states together; equivalently one may sum over $H^+$ and
$H^-$ separately. The thermal average is computed following
Ref.~\cite{Gondolo:1990dk}. The heavy singlets $N_{2,3}$ are far from degenerate in all our benchmarks
(Tab.~\ref{Tab:BPs}), so they do not contribute to $g_{\rm eff}$; they
enter $\sigma_{\rm eff}$ only as $t$-channel mediators.
Eq.~\eqref{eq:Boltzmann} separates the two inputs that set the relic
density: the particle physics input $\langle\sigma_{\rm eff}v\rangle$,
discussed in this subsection, and the expansion rate $H(x)$, discussed
in Sec.~\ref{subsec:kination}. In this subsection we first work in standard radiation-dominated (RD)
cosmology,
\begin{equation}
H_{\rm RD}(T)=\sqrt{\frac{\pi^2g_*(T)}{90}}\,\frac{T^2}{M_P},
\label{eq:HRD}
\end{equation}
where $g_*(T)$ is the effective number of relativistic degrees of
freedom contributing to the energy density and
$M_P\simeq2.4\times10^{18}$~GeV is the reduced Planck mass. Freeze-out
then occurs at $x_f\simeq20$--$25$, and the relic abundance scales
roughly as $\Omega_{N_1}h^2\propto1/\langle\sigma_{\rm eff}v\rangle$.
Throughout this work, the numerical relic densities are computed with
\texttt{micrOMEGAs}~7.1.1~\cite{Belanger:2026asz}. The single-equation
expressions are used to understand the dependence on rates and the
expansion history in the chemical equilibrium limit.
% AUTHOR CHECK: The inactive appendix of the previous source mentioned
% darkOmegaNTR with separate inert-scalar and singlet sectors. Confirm
% the actual routine/sector definitions, g_* and g_*s treatment and
% whether chemical equilibrium was imposed or obtained dynamically.

\paragraph*{Non-degenerate regime: pure $N_1N_1$ annihilation.}
If all mass splittings satisfy $x_f\Delta_i\gg1$, or equivalently
$M_i-M_{N_1}\gg T_f$, the heavier states are Boltzmann suppressed at
freeze-out and $\sigma_{\rm eff}\to\sigma_{N_1N_1}$. The relevant
processes are $N_1N_1\to\ell^+_\alpha\ell^-_\beta$ and
$N_1N_1\to\nu_\alpha\bar\nu_\beta$, which proceed through $t$- and
$u$-channel exchange of $H^\pm$ and of the neutral inert scalars,
respectively. Each vertex carries one $Y^\nu_{1\alpha}$, so after
summing over final state flavors the rate depends on the Yukawa
couplings only through $\sum_{\alpha\beta}|Y^\nu_{1\alpha}Y^{\nu*}_{1\beta}|^2=y_1^4$.
Expanding in the relative velocity gives
$\langle\sigma v\rangle\simeq a+6b/x$, where, for massless final state
leptons and $M_{H^0}\simeq M_{A^0}\equiv M_{\eta^0}$
(as enforced by the tiny $\lambda_5$ considered
here)~\cite{Kubo:2006yx,Ibarra:2016dlb,Vicente:2014wga},
\begin{equation}
a\simeq0,\qquad
b=\frac{y_1^4\,M_{N_1}^2}{48\pi}\sum_{S=H^\pm,\,\eta^0}
\frac{M_{N_1}^4+M_S^4}{\left(M_{N_1}^2+M_S^2\right)^4}.
\label{eq:PAn1s}
\end{equation}
For $M_{H^\pm}=M_{\eta^0}$ this reduces to the familiar result
$b=y_1^4r^2(1-2r+2r^2)/(24\pi M_{N_1}^2)$ with
$r=M_{N_1}^2/(M_{N_1}^2+M_{\eta^0}^2)$~\cite{Kubo:2006yx,Vicente:2014wga}.
The $s$-wave coefficient $a$ vanishes up to terms of order
$m_\ell^2/M_{N_1}^2$. This is because a pair of identical Majorana
fermions in an $s$-wave must be in a $J=0$ state, and producing a
massless chiral fermion pair from that state requires a helicity flip.
Inserting Eq.~\eqref{eq:PAn1s} into the standard freeze-out solution gives
\begin{equation}
\Omega_{N_1}h^2\simeq\frac{1.07\times10^{9}~{\rm GeV}^{-1}}{\sqrt{g_*}\,M_{\rm Pl}}\,
\frac{x_f^2}{3\,b}
\;\propto\;\frac{1}{y_1^4}\,
\left[M_{N_1}^2\sum_{S}\frac{M_{N_1}^4+M_S^4}{\left(M_{N_1}^2+M_S^2\right)^4}\right]^{-1},
\label{eq:Omega_pure}
\end{equation}
with $M_{\rm Pl}=\sqrt{8\pi}M_P$. Up to the logarithmic dependence of
$x_f$ on the couplings, the abundance therefore scales as $y_1^{-4}$. At fixed
$M_{N_1}$ it also grows with the scalar masses, roughly as
$(M_S/M_{N_1})^4$ for $M_S\gg M_{N_1}$. Because the annihilation is
$p$-wave, reproducing $\Omega_{\rm DM}^{\rm obs}h^2\simeq0.12$ requires
$y_1=\mathcal{O}(1)$ for electroweak-scale
masses~\cite{Vicente:2014wga,Liu:2022byu}. Eq.~\eqref{eq:Omega_pure}
with $x_f\simeq25$ gives $y_1\simeq0.7$, $1.1$ and $1.5$ for
$M_{N_1}=100$, $260$ and $500$~GeV and $M_S=1.5\,M_{N_1}$, and the
required coupling grows roughly as $M_{N_1}^{1/2}$. Since $m_\nu\propto\lambda_5(Y^\nu)^2$, couplings of this size are
compatible with the measured neutrino masses only if $\lambda_5$ is very
small. Expanding Eq.~\eqref{eq:Lambda} to leading order in $\lambda_5$
gives~\cite{Toma:2013zsa}
\begin{equation}
\Lambda_k\simeq\frac{\lambda_5v^2}{32\pi^2}\frac{M_{N_k}}{M_{\eta^0}^2-M_{N_k}^2}
\left[1-\frac{M_{N_k}^2}{M_{\eta^0}^2-M_{N_k}^2}\ln\frac{M_{\eta^0}^2}{M_{N_k}^2}\right]
\;\xrightarrow{\;M_{\eta^0}\to M_{N_k}\;}\;
\frac{\lambda_5v^2}{64\pi^2M_{N_k}},
\label{eq:Lambda_small}
\end{equation}
so $y_1=\mathcal{O}(1)$ with $M_{N_1}\sim\mathcal{O}(100)$~GeV requires
$|\lambda_5|\sim10^{-11}$--$10^{-10}$. Such large
Yukawa couplings also induce cLFV processes, in particular
$\mu\to e\gamma$, at one loop. This creates a well-known tension between
the relic density requirement and flavor constraints, which can be
avoided only for specific flavor structures of
$Y^\nu$~\cite{Toma:2013zsa,Vicente:2014wga,Chun:2023vbh,Roy:2025moo}.

Fermionic $N_1$ dark matter is also comparatively difficult to probe
with conventional searches. In the minimal scotogenic model, $N_1$ has
no tree-level couplings to the $Z$ or to the Higgs boson, so elastic
scattering off nuclei arises only at one loop. For a Majorana fermion,
the electromagnetic contribution is restricted to the anapole moment.
Together with the $Z$- and Higgs-penguin contributions, this yields
spin-independent rates far below those of scalar inert-doublet dark
matter~\cite{Schmidt:2012yg,Ibarra:2016dlb}. The annihilation signals
relevant for indirect detection are likewise velocity suppressed in the
present Universe. An important channel is the three-body final
states $\ell^+\ell^-\gamma$ through internal bremsstrahlung, which lifts
the helicity suppression at the cost of a factor
$\alpha_{\rm em}/\pi$ and produces sharp gamma-ray spectral
features~\cite{Bringmann:2007nk,Garny:2015wea,deBoer:2021pon}. These features make
complementary collider probes of the Yukawa sector particularly important.

%%%%%%%%%%%% Process classes %%%%%%%%%%%%%%%%%%%%%%%
\begin{table}[t]
\renewcommand{\arraystretch}{1.3}
\centering
\begin{adjustbox}{max width=\linewidth}
\begin{tabular}{l c c c}
\hline
Process & Coupling dependence & Leading partial wave & Boltzmann weight\\
\hline
$N_1N_1\to\ell_\alpha\bar\ell_\beta,\,\nu_\alpha\bar\nu_\beta$ & $y_1^4$ & $p$-wave ($s$-wave helicity suppressed) & $1$\\
$N_1\eta\to\ell V$ ($V=W^\pm,Z,\gamma$) & $y_1^2\,g^2$ & $s$-wave & $e^{-x\Delta_\eta}$\\
$\eta\eta\to W^+W^-,ZZ,\gamma\gamma,f\bar f,hh$ & $g^4$, $\lambda_{3,4}$ & $s$-wave & $e^{-2x\Delta_\eta}$\\
$\eta\eta\to\nu\nu,\ \ell^\pm\ell^\pm$ via $t$-channel $N_k$ & $|Y^\nu_{k\alpha}Y^\nu_{k\beta}|^2$ & $s$-wave (Majorana mass insertion) & $e^{-2x\Delta_\eta}$\\
\hline
\end{tabular}
\end{adjustbox}
\caption{Representative classes of processes entering $\sigma_{\rm eff}$ in Eq.~\eqref{eq:sigeff}, with their dependence on the couplings, the leading term in the velocity expansion, and the Boltzmann weight relative to $N_1N_1$ annihilation. The first two classes depend directly on $y_1$; the last involves all three rows of $Y^\nu$ and is dominated by $N_{2,3}$ exchange for our benchmarks. The coupling dependences and Boltzmann weights are schematic; the calculation includes interference and individual mass splittings.}
\label{tab:processes}
\end{table}
%%%%%%%%%%%%%%%%%%%%%%%%%%%%%%%%%%%%%%%%%%%%%%%%%%

\paragraph*{Compressed regime.}
The situation changes qualitatively when one or more inert scalars lie
within a few $T_f$ of $N_1$, i.e.\ $x_f\Delta_\eta\lesssim\text{few}$~\cite{Klasen:2013jpa}.
The effective cross-section, Eq.~\eqref{eq:sigeff}, then collects the
four classes of processes listed in Tab.~\ref{tab:processes}. The first two depend directly on the DM coupling $y_1$, while
the Yukawa-mediated scalar pair channels depend on all three singlets. The scalar pair
annihilations split into a Yukawa independent part and a
Yukawa-mediated part. The gauge annihilations,
$\sigma_{\eta\eta}v\sim g^4/(16\pi M_\eta^2)$, and the Higgs-mediated
processes controlled by $\lambda_{3,4}$ are unsuppressed in the $s$-wave
and independent of $Y^\nu$. The Yukawa-mediated annihilations, such as
$H^0H^0,A^0A^0\to\nu\nu$ through $t$-channel $N_k$ exchange, are also
$s$-wave, since the Majorana mass insertion lifts the helicity
suppression. Schematically, they scale as
$|Y^\nu_{k\alpha}Y^\nu_{k\beta}|^2M_{N_k}^2/(M_{N_k}^2+M_\eta^2)^2$,
i.e.\ as $|Y^\nu_{k\alpha}|^4/M_{N_k}^2$ for $M_{N_k}\gg M_\eta$. The full amplitude includes a coherent sum over $k$. These channels
are therefore controlled by all three rows of $Y^\nu$ and, for our
benchmark textures, predominantly by the large couplings of $N_{2,3}$
(Sec.~\ref{subsec:yukawa}). Since $\langle\sigma_{\rm eff}v\rangle$ is a sum of these
contributions~\cite{Griest:1990kh,Edsjo:1997bg} and
$\Omega_{N_1}h^2\propto1/\langle\sigma_{\rm eff}v\rangle$ up to the logarithmic
dependence of $x_f$~\cite{Kolb:1990vq,Jungman:1995df,Steigman:2012nb},
the abundance in standard cosmology can be written as
\begin{equation}
\frac{1}{\Omega_{N_1}h^2}\simeq\frac{1}{\Omega_{\rm gauge}h^2}+\frac{1}{\Omega_{Y}h^2},
\label{eq:Omega_interp}
\end{equation}
where $\Omega_{\rm gauge}h^2$ denotes the abundance from the Yukawa-independent
(gauge and Higgs-portal) channels and $\Omega_Yh^2$ that from the Yukawa-driven
channels ($N_1N_1$, $N_1\eta$ and $\eta\eta\to\nu\nu,\ell\ell$). At fixed
masses $\Omega_Yh^2\propto|Y^\nu|^{-4}\propto\lambda_5^2$ when the $s$-wave
$\eta\eta$ channels dominate, and $\Omega_Yh^2\propto y_1^{-2}$ when
$N_1\eta$ co-annihilation dominates. For exact degeneracy,
Eq.~\eqref{eq:sigeff} gives
$\langle\sigma_{\rm eff}v\rangle\simeq(4/6)^2\langle\sigma_{\eta\eta}v\rangle$
for the scalar pair part, since $N_1$ carries two of the six degrees of
freedom but does not take part in gauge annihilation. Gauge annihilation
alone therefore depletes $N_1$ less efficiently than it depletes
inert-doublet dark matter of the same mass, for which the observed
abundance requires $M\simeq535$~GeV in the pure gauge
limit~\cite{Barbieri:2006dq,LopezHonorez:2006gr,Hambye:2009pw}.
Since $\Omega_{\rm gauge}h^2\propto M_{N_1}^2$ at fixed relative splittings
$\Delta_i$, it crosses the observed value at a mass $M_*$ that depends on
the splittings and on $\lambda_{3,4}$.

\begin{figure}[t]
  \centering
  \includegraphics[width=0.5\textwidth]{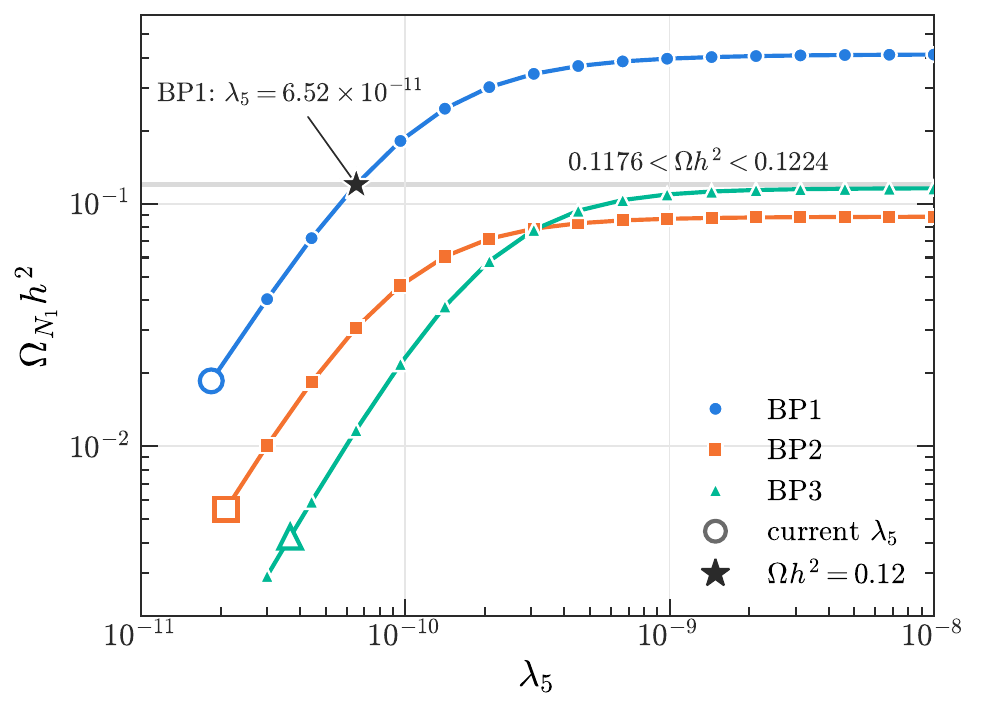}
  \caption{Relic density $\Omega_{N_1} h^2$ in standard (radiation-dominated) cosmology as a function of $\lambda_5$ for BP1--BP3
  (normal ordering, $R=\mathbb{I}$, singlet and charged scalar masses, the common neutral scalar mass, $\lambda_{3,4}$ and $m_{\rm light}$ fixed). The grey band shows
  $0.1176<\Omega_{N_1} h^2<0.1224$; open markers indicate the benchmark value of $\lambda_5$
  of each point, and the star marks BP1 at $\Omega_{N_1}h^2=0.12$.}
  \label{fig:relic_lambda5}
\end{figure}

To estimate $M_*$ we solve Eq.~\eqref{eq:Boltzmann} with only the
Yukawa-independent channels, using the $s$-wave cross-sections of the
inert doublet in the limit $M_\eta\gg M_W$. In this approximation pure
inert-doublet dark matter reproduces $\Omega_{\rm DM}^{\rm obs}h^2$ at
$M\simeq537$~GeV, in agreement with Ref.~\cite{Hambye:2009pw}. For an
exactly degenerate spectrum with $\lambda_{3,4}=0$, the factor $(4/6)^2$ and
the approximate inverse cross-section scaling give
$M_*\simeq355$~GeV, close to $(2/3)\times537~{\rm GeV}$; the small
difference comes from the logarithmic dependence of $x_f$. The Higgs-portal couplings increase the cross-section
and hence $M_*$: illustrative values $\lambda_3=0.1$, $0.3$ and $0.5$ give
$M_*\simeq370$, $475$ and $635$~GeV. For the spectra and couplings of the
benchmarks (Tab.~\ref{Tab:BPs}), we scale the large-$\lambda_5$ plateaus
of Fig.~\ref{fig:relic_lambda5}, which give $\Omega_{\rm gauge}h^2$ at the
benchmark masses, as $M_{N_1}^2$ at fixed $\Delta_i$. This gives
$M_*\simeq145$, $375$ and $490$~GeV for BP1, BP2 and BP3, respectively. The
direct estimate agrees within $10\%$ for BP1 and BP3 and gives $435$~GeV
for BP2. 

\paragraph*{Role of the Yukawa couplings in different mass regions.}
Eq.~\eqref{eq:Omega_interp} shows that how much the Yukawa couplings
matter depends on how $\Omega_{\rm gauge}h^2$ compares with the observed
abundance, and hence on $M_{N_1}$. For a compressed spectrum we can
distinguish three regions.
\begin{enumerate}
\item $M_{N_1}\lesssim M_W$. Scalar annihilation into $W^+W^-$ and $ZZ$
is kinematically suppressed and the gauge part is weak. The abundance
is set jointly by the Yukawa-driven channels and by the Higgs portal
$\lambda_{3,4}$, including $s$-channel Higgs resonances. The Yukawa
couplings matter, with $\Omega_{N_1}h^2$ scaling between $y_1^{-2}$ and
$|Y^\nu|^{-4}$ depending on which channel dominates.
\item $M_W\lesssim M_{N_1}\lesssim M_*$. Gauge annihilation alone already
gives $\Omega_{\rm gauge}h^2\lesssim0.12$. Additional Yukawa-mediated annihilation generally lowers the abundance
further, and in the chemical-equilibrium regime $N_1$ remains
underabundant unless the spectrum or relevant interactions change.
The Boltzmann factors set the gauge-dominated limiting abundance;
Yukawa interactions may still determine how far below that limit it lies. BP2 and BP3 lie in this
region, with $M_{N_1}\simeq321$ and $481$~GeV below their $M_*\simeq375$ and
$490$~GeV.
\item $M_{N_1}\gtrsim M_*$. Gauge annihilation alone overproduces $N_1$,
so the Yukawa-driven channels have to supply the missing cross-section.
The Yukawa couplings again set the abundance. BP1, the least compressed
of our benchmarks, behaves in this way, with $M_{N_1}=261$~GeV well above
its $M_*\simeq145$~GeV (see below). Since the required cross-section is fixed and the Yukawa-mediated rates fall as $1/M^2$, the
required couplings grow as $|Y^\nu|\propto M_{N_1}^{1/2}$, so perturbativity limits the masses attainable for a given spectrum
and Yukawa texture.
\end{enumerate}
The splitting interpolates between these results and the pure
annihilation regime. For $x_f\Delta_\eta\gtrsim5$, i.e.\
$\Delta_\eta\gtrsim0.2$, co-annihilation is strongly suppressed and
Eq.~\eqref{eq:Omega_pure}, with $\Omega_{N_1}h^2\propto y_1^{-4}$, is
recovered. For intermediate splittings, $x_f\Delta_\eta\sim1$--$3$, the
$p$-wave suppression of $N_1N_1$ annihilation means that even a
Boltzmann-suppressed $s$-wave co-annihilation channel can dominate. In
that case $\Omega_{N_1}h^2\propto y_1^{-2}e^{x_f\Delta_\eta}$, which is
very sensitive to the splitting. Co-annihilation can thus reproduce the
observed abundance with a smaller $y_1$ than in the pure $N_1N_1$
regime, which can relax the cLFV
tension~\cite{Avnish:2023zbl}. This mechanism has also been exploited in
the scotogenic and generalized scotogenic
models~\cite{Suematsu:2009ww,Hagedorn:2018spx}.

%%%%%%%%%%%% Benchmark Points %%%%%%%%%%%%%%%%%%%%%%%

\begin{table*}[t]
    \footnotesize
	\renewcommand{\arraystretch}{1.35}
	\centering
	\begin{tabular}{c c c c c c c| c c |c c c}
		\hline
		\multirow{2}{*}{BP}
		& \multicolumn{6}{c|}{Mass and cosmological parameters} & \multicolumn{2}{c|}{Scalar couplings} &
		\multicolumn{3}{c}{$\mu$-flavor Yukawa couplings} \\
		\cline{2-7}
		\cline{8-9}
		\cline{10-12}
		& $M_{H^0}\simeq M_{A^0}$ & $M_{H^\pm}$ & $M_{N_1}$ & $M_{N_2}$ & $M_{N_3}$ & $T_{\rm RH}$ & $\lambda_3=-\lambda_4$ & $\lambda_5$
		& $Y^\nu_{1\mu}$ & $Y^\nu_{2\mu}$ & $Y^\nu_{3\mu}$ \\
		& (GeV) & (GeV) & (GeV) & (GeV) & (GeV) & (GeV) & & & & & \\
		\hline

		BP1 & 272.3 & 297.5 & 260.5 & 1914.2 & 2367.1 & 0.987 & 0.473 &$1.84\times10^{-11}$ & -0.219 & 0.595 & 2.354 \\

		BP2 & 327.0 & 366.8 & 320.7 & 2934.4 & 2304.3 & 0.340 & 0.912 &$2.10\times10^{-11}$ & -0.243 & 0.647 & 2.311 \\

		BP3 & 482.8 & 502.1 & 480.6 & 2962.6 & 2159.2 & 0.273 & 0.628 &$3.67\times10^{-11}$ & -0.292 & 0.558 & 1.962 \\
		\hline
	\end{tabular}
	\caption{Illustrative normal-ordering benchmark points (BPs): masses of the inert scalar and singlet-fermion states, the temperature $T_{\rm RH}$ of kination--radiation equality that reproduces the observed DM relic density, the scalar couplings $\lambda_3=-\lambda_4$ and $\lambda_5$, and the muon-flavor Yukawa couplings relevant for the muon collider analysis. All three points are used in the subsequent collider analysis. The determination of $T_{\rm RH}$ and its phenomenological implications are discussed in Sec.~\ref{subsec:kination} and Sec.~\ref{subsec:relic}.}
	\label{Tab:BPs}
\end{table*}
%%%%%%%%%%%%%%%%%%%%%%%%%%%%%%%%%%%%%%%%%%%%%%%%%%

\paragraph*{Numerical illustration.}
Fig.~\ref{fig:relic_lambda5} illustrates these statements for the
benchmarks of Tab.~\ref{Tab:BPs} in standard cosmology. We vary
$\lambda_5$ while keeping all masses, $\lambda_{3,4}$, the lightest
neutrino mass $m_{\rm light}$ and $R=\mathbb{I}$ fixed (normal ordering), so that all Yukawa
couplings scale as $Y^\nu\propto\lambda_5^{-1/2}$
(Sec.~\ref{subsec:yukawa}). At the benchmark values of $\lambda_5$, the
Yukawa-mediated annihilations $H^0H^0,A^0A^0\to\nu\nu$ through $N_{2,3}$
exchange dominate $\langle\sigma_{\rm eff}v\rangle$, and
$\Omega_{N_1}h^2\simeq0.019$, $0.0055$ and $0.0043$ for BP1, BP2 and BP3,
well below $\Omega_{\rm gauge}h^2$. The $N_1$--$\eta$ co-annihilation,
which scales as $y_1^2$ with $y_1\simeq0.48$--$0.63$, is subleading. As
$\lambda_5$ increases, the Yukawa-driven channels decouple and
$\Omega_{N_1}h^2$ rises roughly as $\lambda_5^2$, as expected from
Eq.~\eqref{eq:Omega_interp}. For $\lambda_5\gtrsim10^{-9}$ it saturates
at $\Omega_{\rm gauge}h^2$, set by the gauge and Higgs-portal
annihilations of the inert scalars: $\simeq0.4$, $0.088$ and $0.116$ for
BP1, BP2 and BP3, respectively. BP1 has the largest plateau although it
is the lightest point, because it is the least compressed
($x_f\Delta_{\eta^0}\simeq1.0$ and $x_f\Delta_{H^\pm}\simeq3.1$ for
$x_f\simeq22$), so its inert scalars are more Boltzmann suppressed. With
$\Omega_{\rm gauge}h^2>0.12$, it belongs to region~3 above and is the
only benchmark that reaches the observed abundance in standard
cosmology, at $\lambda_5=6.52\times10^{-11}$ (range
$6.42$--$6.63\times10^{-11}$), where $|Y^\nu_{3\mu}|\simeq1.25$ instead of
$2.35$. BP2 and BP3, with $\Omega_{\rm gauge}h^2<0.12$, belong to region~2
and remain underabundant throughout the chemical-equilibrium regime at these fixed spectra. The curves of BP2 and BP3
cross near $\lambda_5\simeq3\times10^{-10}$. Below this value BP3
annihilates more efficiently, because at fixed $\lambda_5$ its Yukawa
couplings are larger and its more degenerate scalars are more abundant
at freeze-out. Above it the Yukawa channels have decoupled, and the
heavier inert scalars of BP3 ($M_{H^0}\simeq483$~GeV, compared with
$327$~GeV for BP2) annihilate less efficiently into gauge bosons, giving
BP3 the larger relic density.

For these spectra, with the remaining Casas--Ibarra parameters fixed
and chemical equilibrium maintained, the standard thermal relic-density
condition either selects a restricted range of $\lambda_5$ or cannot be
satisfied. In particular, the displayed benchmark Yukawa textures with
$|Y^\nu_{3\mu}|\sim2$ give an underabundant thermal relic in RD cosmology.

\paragraph*{Chemical equilibrium and the size of $y_1$.}
The single-fluid treatment of Eq.~\eqref{eq:Boltzmann} requires the
conversions between $N_1$ and the inert scalars to be faster than the
expansion at freeze-out. An illustrative conversion rate is the decay
$H^\pm\to N_1\ell^\pm$, with total width
\begin{equation}
\Gamma(H^\pm\to N_1\ell^\pm)\simeq\frac{y_1^2M_{H^\pm}}{16\pi}
\left(1-\frac{M_{N_1}^2}{M_{H^\pm}^2}\right)^2
\;\simeq\;\frac{y_1^2M_{H^\pm}\Delta_{H^\pm}^2}{4\pi}\quad(\Delta_{H^\pm}\ll1).
\label{eq:GammaHN1}
\end{equation}
Comparing this decay width with $H(T_f)$ gives an indicative
condition $y_1\Delta_{H^\pm}\gtrsim[4\pi H(T_f)/M_{H^\pm}]^{1/2}$.
A complete chemical-equilibrium test must include the thermally
averaged inverse decays, their equilibrium-density factors, neutral scalar
conversions and scattering rates. Since $H(T_f)$ is enhanced during
kination [Eq.~\eqref{eq:Hkin}], the indicative threshold increases
roughly by $(T_f/T_{\rm RH})^{1/2}$, neglecting changes in the
relativistic degrees of freedom. For the benchmark charged scalar splittings, this gives a threshold of order $10^{-7}$--$10^{-6}$ in
kination, compared with $10^{-8}$--$10^{-7}$ in RD cosmology.
For BP3, for instance, $\Gamma(H^\pm\to N_1\ell^\pm)$ is of order
$10^{-2}$~GeV, much larger than the Hubble rate of order
$10^{-13}$~GeV at $T_f\simeq22$~GeV and $T_{\rm RH}=0.273$~GeV.
The benchmark values $y_1\simeq0.48$--$0.63$ are therefore safely in
the rapid-conversion regime. This justifies using chemical equilibrium
for the benchmarks, but does not imply that the relic abundance is
exactly independent of $y_1$: $N_1N_1$ annihilation and $N_1\eta$
co-annihilation still depend on this coupling.

For much smaller Yukawa couplings, chemical equilibrium can fail,
leading to conversion-driven freeze-out~\cite{Garny:2017rxs,DAgnolo:2017dbv}
or, in the feebly coupled limit, freeze-in~\cite{Molinaro:2014lfa}.
At very small splittings, scatterings such as
$N_1\ell\leftrightarrow\eta\gamma$ can be more efficient than the
phase space suppressed decays. Charged scalars near the conversion
threshold can be long-lived, since
$c\tau_{H^\pm}\propto(y_1\Delta_{H^\pm})^{-2}$ when the leptonic
decay dominates. Dedicated displaced object or disappearing-track
searches would then be appropriate. In contrast, the benchmark
charged scalars decay promptly.

This motivates the alternative pursued here. A pre-BBN kination epoch
leaves $\langle\sigma_{\rm eff}v\rangle$ unchanged but enhances $H(x)$ in
Eq.~\eqref{eq:Boltzmann}, inducing an earlier freeze-out. It can
therefore compensate for the over-efficient depletion, whether it comes
from gauge annihilation (region~2) or from Yukawa-mediated annihilation
at small $\lambda_5$ (regions~2 and~3), without requiring small Yukawa
couplings or a larger $\lambda_5$. The compressed $N_1$--inert scalar
spectrum combined with a modified expansion history thus defines a region
of fermionic dark matter parameter space with large, potentially
observable Yukawa-driven signals.
%%%%%%%%%%%%%%%%%%%%%%
\subsection{Modified expansion history during kination}
\label{subsec:kination}
%%%%%%%%%%%%%%%%%%%
We consider a pre-BBN epoch in which the energy budget of the Universe
is dominated by a homogeneous scalar field $\phi$ (the kinaton) whose
energy density is almost entirely kinetic,
$\rho_\phi\simeq\dot\phi^{\,2}/2$~\cite{Spokoiny:1993kt,Joyce:1996cp,Peebles:1998qn,Kamionkowski:1990ni}.
Its equation-of-state parameter is then $w_\phi=p_\phi/\rho_\phi\simeq1$, so that
$\rho_\phi\propto a^{-3(1+w_\phi)}=a^{-6}$. We remain agnostic about the
origin of kination. It arises, for example, when a scalar field rolls
down a steep post-inflationary potential, as in quintessential
inflation~\cite{Spokoiny:1993kt,Peebles:1998qn,Chung:2007vz}, or from the rotation of
an axion field in field space~\cite{Co:2019wyp,Co:2021lkc,Gouttenoire:2021jhk}.
Following Refs.~\cite{DEramo:2017gpl,DEramo:2017ecx}, we treat kination
as the $n=2$ member of the family of fast-expanding cosmologies with
$\rho_\phi\propto a^{-(4+n)}$, where $n=3w_\phi-1$.

The kinaton is assumed to be decoupled from the SM plasma and from the dark sector. Unlike in an early matter-dominated era, it therefore
is assumed neither to decay significantly nor to inject entropy. The SM entropy is conserved
throughout, and the radiation temperature scales as
$T\propto g_{*s}^{-1/3}a^{-1}$ both during and after kination. The
transition to radiation domination happens on its own, because $\rho_\phi$
redshifts faster than $\rho_R$. We parametrize it by the temperature
$T_{\rm RH}$ at which the two components are equal,
\begin{equation}
\rho_\phi(T_{\rm RH})=\rho_R(T_{\rm RH}),\qquad
\rho_R(T)=\frac{\pi^2}{30}g_*(T)\,T^4.
\label{eq:TRH_def}
\end{equation}
We keep the label $T_{\rm RH}$, as in
Refs.~\cite{Salati:2002md,Redmond:2017tja,Pallis:2005hm,Arbey:2008kv,Visinelli:2017qga}, but stress that no reheating
takes place: $T_{\rm RH}$ is simply the temperature of kination--radiation
equality, called $T_r$ in Refs.~\cite{DEramo:2017gpl,DEramo:2017ecx}.
Entropy conservation then fixes the kination energy density as a function
of the plasma temperature,
\begin{equation}
\rho_\phi(T)=\rho_R(T_{\rm RH})
\left(\frac{g_{*s}(T)}{g_{*s}(T_{\rm RH})}\right)^{2}
\left(\frac{T}{T_{\rm RH}}\right)^{6},
\label{eq:rhophi}
\end{equation}
and the Friedmann equation $H^2=(\rho_R+\rho_\phi)/(3M_P^2)$ gives
\begin{equation}
H(T)=\sqrt{\frac{\pi^2g_*(T)}{90}}\,\frac{T^2}{M_P}
\left[1+\frac{g_*(T_{\rm RH})}{g_*(T)}
\left(\frac{g_{*s}(T)}{g_{*s}(T_{\rm RH})}\right)^{2}
\left(\frac{T}{T_{\rm RH}}\right)^{2}\right]^{1/2}
\;\simeq\;H_{\rm RD}(T)\times
\begin{cases}
T/T_{\rm RH}, & T\gg T_{\rm RH},\\[2pt]
1, & T\ll T_{\rm RH},
\end{cases}
\label{eq:Hkin}
\end{equation}
where $H_{\rm RD}$ is the radiation-dominated rate of
Eq.~\eqref{eq:HRD}~\cite{DEramo:2017gpl}. The limiting forms in
Eq.~\eqref{eq:Hkin} assume slowly varying relativistic degrees of
freedom. In the kination-dominated limit, $H\propto T^3$ rather than
$T^2$, and the enhancement is approximately $T/T_{\rm RH}$. For the benchmark points of Tab.~\ref{Tab:BPs}, $T_f\simeq M_{N_1}/x_f\simeq12$--$22$~GeV lies a factor
of $12$--$80$ above $T_{\rm RH}$, so the Hubble rate at freeze-out is
enhanced by one to two orders of magnitude. Since $T_{\rm RH}=0.27$--$0.99$~GeV is in a range where QCD thermodynamics
can affect the degrees of freedom, where $g_*$ and $g_{*s}$ change rapidly, the ratios of degrees
of freedom in Eq.~\eqref{eq:Hkin} should be kept rather than set to one.

\paragraph*{Impact on freeze-out.} Inserting Eq.~\eqref{eq:Hkin} into Eq.~\eqref{eq:Boltzmann} changes the
freeze-out dynamics in two ways~\cite{Salati:2002md,Profumo:2003hq,DEramo:2017gpl,Redmond:2017tja}.
First, the freeze-out condition $n_{\rm eq}\langle\sigma_{\rm eff}v\rangle\simeq H$
is met earlier, at a smaller $x_f$, so the abundance at departure from
equilibrium is larger. Second, after departure from equilibrium the
annihilation term in Eq.~\eqref{eq:Boltzmann} decreases only as
$dY/dx\propto-Y^2/x$ during kination, instead of $-Y^2/x^2$ in radiation
domination. Annihilations therefore continue to deplete the abundance
logarithmically until $T\sim T_{\rm RH}$. This is the $n=2$ limiting case
of the ``relentless'' behavior identified in Ref.~\cite{DEramo:2017gpl}.
For a velocity-independent $\langle\sigma v\rangle$, approximately constant
relativistic degrees of freedom, $T_f\gg T_{\rm RH}$ and comparable
freeze-out values of $x_f$ in the two cosmologies, integrating
Eq.~\eqref{eq:Boltzmann} gives
\begin{equation}
\frac{Y_\infty^{\rm kin}}{Y_\infty^{\rm RD}}\simeq
\frac{x_{\rm RH}}{x_f\left[1+\ln(x_{\rm RH}/x_f)\right]},
\qquad x_{\rm RH}\equiv\frac{M_{N_1}}{T_{\rm RH}},
\label{eq:enhancement}
\end{equation}
in agreement with Refs.~\cite{DEramo:2017gpl,Redmond:2017tja}. For a $p$-wave cross section the post-freeze-out depletion during
kination is not logarithmic, and the ratio grows as $x_{\rm RH}/x_f$.
For constant $\langle\sigma v\rangle$, this estimate can be compared
with the numerical solution of the Boltzmann equation.
For the benchmark values of $x_{\rm RH}$ ($\simeq260$, $940$ and $1760$
for BP1--BP3) and $x_f\simeq22$, Eq.~\eqref{eq:enhancement} gives an
enhancement of about $3.4$, $9$ and $15$. In the compressed regime the
effective cross section is dominated by $s$-wave annihilations of the
inert scalars (Yukawa-mediated at the benchmark values of $\lambda_5$,
gauge-mediated at larger $\lambda_5$; Sec.~\ref{subsec:freezeout}), so
Eq.~\eqref{eq:enhancement} is a useful guide. For these compressed spectra it tends to underestimate the enhancement. As $x$ grows after freeze-out, the factors $e^{-x\Delta_i}$ in
Eq.~\eqref{eq:sigeff} switch off co-annihilation, and
$\langle\sigma_{\rm eff}v\rangle$ falls to the $p$-wave $N_1N_1$ value
well before $T_{\rm RH}$ is reached (e.g.\ $x_{\rm RH}\Delta_{\eta^0}\simeq12$
for BP1). The logarithmic depletion in Eq.~\eqref{eq:enhancement} is
therefore cut off, and the enhancement can be larger than the constant-cross-section estimate,
and the pure $p$-wave scaling $x_{\rm RH}/x_f\simeq12$, $43$ and $80$
provides another useful reference. The
numerical results give $\left.\Omega_{N_1}h^2\right|_{\rm kin}/\left.\Omega_{N_1}h^2\right|_{\rm RD}
\simeq6.3$, $22$ and $28$ for BP1--BP3 (Fig.~\ref{fig:relic_lambda5}),
between these approximate estimates. All results presented below are obtained by solving
the freeze-out evolution including all relevant annihilation and co-annihilation channels using
\texttt{micrOMEGAs}~\cite{Belanger:2026asz}, with the Hubble rate of
Eq.~\eqref{eq:Hkin}. Reproducing $\Omega_{\rm DM}^{\rm obs}h^2$ during kination
thus requires more efficient thermal depletion than in standard cosmology
for the same DM mass, although the conversion from the abundance enhancement
to a cross section is not universal for temperature-dependent co-annihilation. This is precisely what the
inert-scalar annihilations provide in the compressed scotogenic spectrum.

\paragraph*{Cosmological consistency.}
The kination contribution must be sufficiently small during BBN
so that it does not appreciably modify light-element synthesis. For
$\rho_\phi\propto a^{-(4+n)}$ this requires
$T_{\rm RH}\gtrsim(15.4)^{1/n}$~MeV~\cite{DEramo:2017gpl}, i.e.\
$T_{\rm RH}\gtrsim4$~MeV for kination. The benchmark values
$T_{\rm RH}=0.27$--$0.99$~GeV satisfy this bound by about two orders of
magnitude. Our scenario also assumes that kination already dominates
at $T_f\sim10$--$25$~GeV. Its onset must therefore lie above $T_f$; its value depends on the microscopic realization of kination. A long kination
era blue-tilts the spectrum of primordial gravitational waves. The
resulting contribution to $\Delta N_{\rm eff}$ can constrain the duration of kination and the primordial tensor
spectrum; the resulting bounds depend on the assumed onset and
gravitational-wave amplitude~\cite{Figueroa:2019paj,Gouttenoire:2021jhk}.
Finally, kination enhances the growth of dark matter perturbations on
scales that enter the horizon before $T_{\rm RH}$, leading to denser
microhalos that can boost present-day annihilation
signals~\cite{Redmond:2018xty}. The resulting gamma-ray constraints on
thermal dark matter produced during kination~\cite{Redmond:2017tja}
apply mainly to $s$-wave annihilation into SM final states. They are
substantially weakened here, because the present-day $N_1N_1$
annihilation is $p$-wave and helicity suppressed
(Sec.~\ref{subsec:freezeout}). The larger cross section is needed only
at freeze-out, where it is provided by the inert scalars.
%%%%%%%%%%%%%%%%%%%%%%%%%%%%%%%%%
\subsection{Relic abundance and benchmark scenarios}
\label{subsec:relic}
We now combine the particle-physics input of Sec.~\ref{subsec:freezeout}
with the expansion history of Sec.~\ref{subsec:kination}. The relic
density is computed with \texttt{micrOMEGAs}~\cite{Belanger:2026asz}.
We solve the freeze-out evolution, including the relevant annihilation and
co-annihilation channels of $N_1$, $H^0$, $A^0$ and $H^\pm$, for
both the radiation-dominated Hubble rate, Eq.~\eqref{eq:HRD}, and the
kination Hubble rate, Eq.~\eqref{eq:Hkin}. We first discuss the three
benchmark points of Tab.~\ref{Tab:BPs}, which illustrate how
$\Omega_{N_1}h^2$ depends on $T_{\rm RH}$ and on the mass splitting
between the inert scalars and $N_1$. We then present a scan over the
parameter ranges of Tab.~\ref{tab:range}.

To quantify how much the kination era contributes to the final abundance,
we follow Ref.~\cite{Chun:2026tsq} and define
\begin{equation}
R_{\Omega}\equiv1-\frac{\Omega_{N_1}h^2\big|_{\rm RD}}{\Omega_{\rm DM}^{\rm obs}h^2},
\label{eq:ROmega}
\end{equation}
where $\Omega_{N_1}h^2|_{\rm RD}$ is the relic abundance obtained for the
same particle-physics parameters in standard cosmology, i.e.\ in the limit
$T_{\rm RH}\gg T_f$. For points that reproduce the observed abundance
during kination, $R_\Omega=1-Y_\infty^{\rm RD}/Y_\infty^{\rm kin}$. Hence
$R_\Omega$ measures directly the enhancement factor of
Eq.~\eqref{eq:enhancement}:
\begin{itemize}
\item $R_\Omega\to0$: kination is irrelevant and the observed abundance is
already obtained in standard cosmology.
\item $R_\Omega\to1$: standard cosmology would give only a negligible
fraction of the observed dark matter, and the kination era is essential.
\end{itemize}
For the points that are underabundant in standard cosmology and
reproduce the observed abundance with kination, $0<R_\Omega<1$.
Using Eq.~\eqref{eq:enhancement}, an approximate estimate is
\begin{equation}
R_\Omega\simeq1-\frac{x_f\left[1+\ln(x_{\rm RH}/x_f)\right]}{x_{\rm RH}},
\qquad x_{\rm RH}=\frac{M_{N_1}}{T_{\rm RH}}.
\label{eq:ROmega_est}
\end{equation}

%%%%%%%%%%%%%%%%%%%%%%%%%%%%%%%%%%%%%%%%%%%%%%%%%%%%%%
\begin{figure}[t]
    \centering
    \subfloat[]{
        \includegraphics[width=0.47\textwidth]{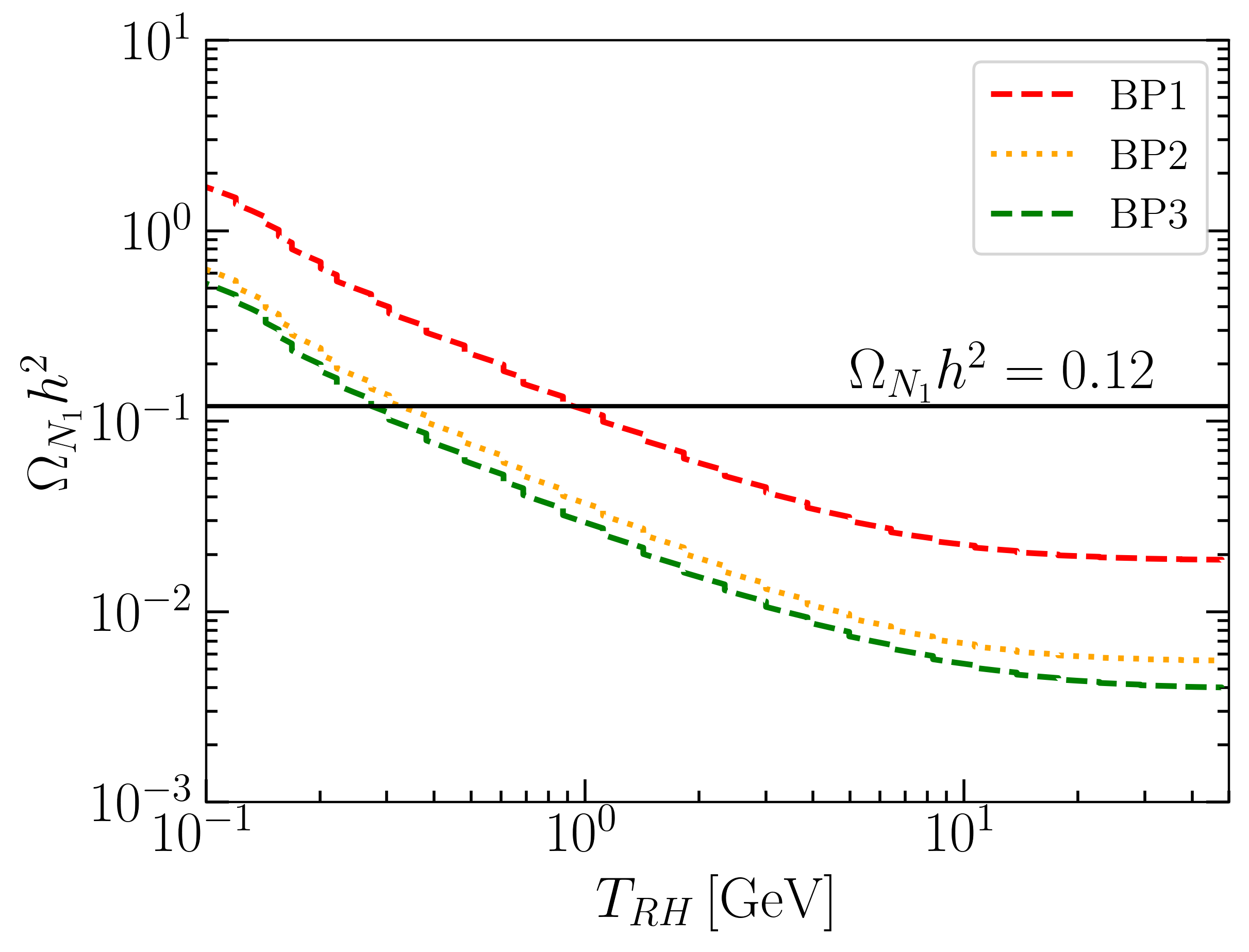}
        \label{Fig:BP1a}
    }
    \hfill
    \subfloat[]{
        \includegraphics[width=0.47\textwidth]{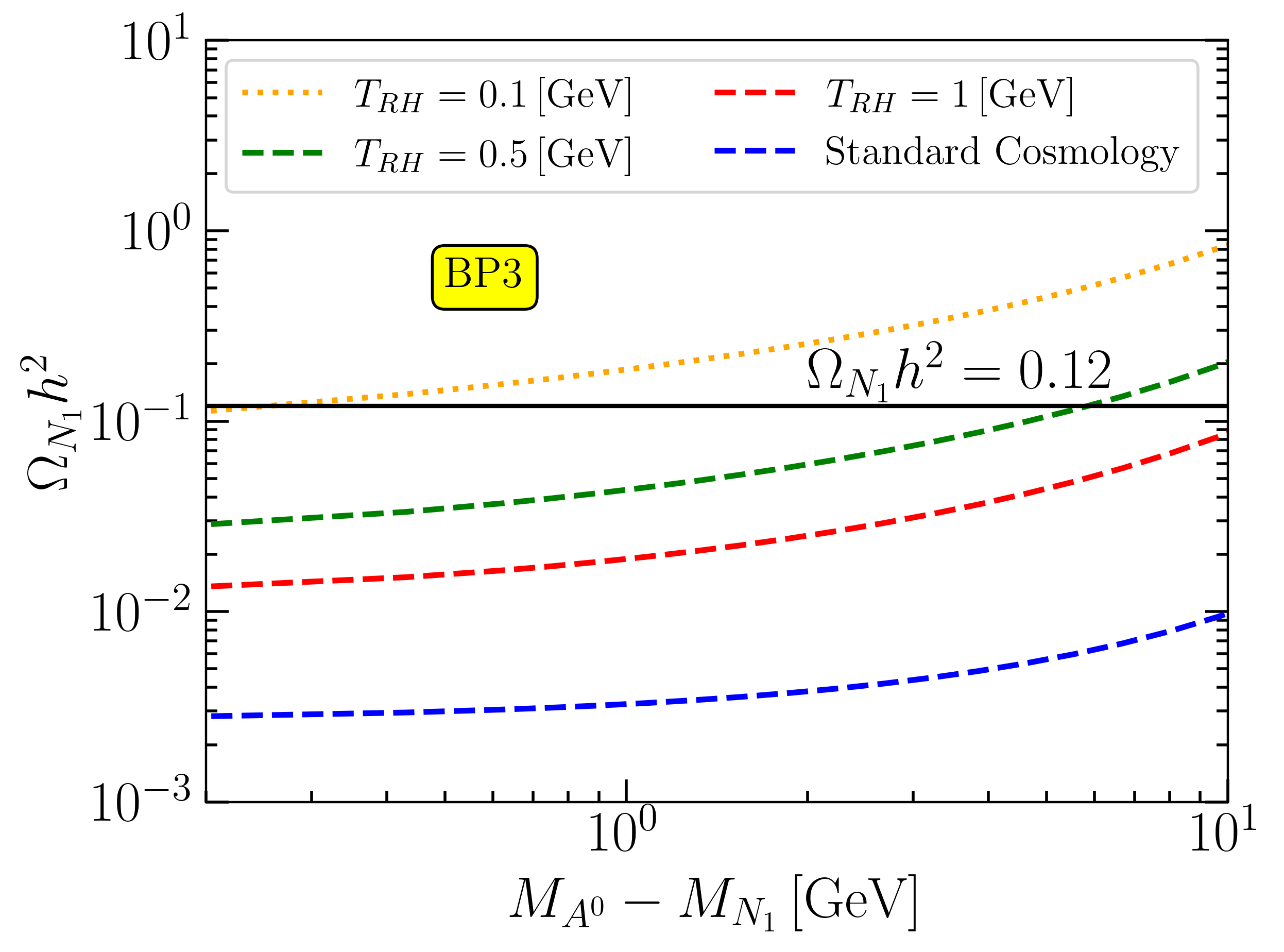}
        \label{Fig:BP1b}
    }
	\caption{In (a), we show the correlation between $T_{\rm RH}$ and the relic density $\Omega_{N_1}h^2$ for three benchmark points (BPs), as listed in Tab.~\ref{Tab:BPs}. In (b), we show the correlation between $M_{A^0}-M_{N_1}$ and $\Omega_{N_1}h^2$ for different values of $T_{\rm RH}$ corresponding to BP3. Note that all the points are consistent with the best-fit neutrino oscillation data.}
	\label{fig:Benchmark_Point}
\end{figure}

Fig.~\ref{Fig:BP1a} shows $\Omega_{N_1}h^2$ as a function of
$T_{\rm RH}$ for the three benchmark points. The relevant quantity for
co-annihilation is the Boltzmann exponent $x_f\Delta_i$ of
Eq.~\eqref{eq:sigeff}. For $x_f\simeq22$, the neutral-scalar splitting
gives $x_f\Delta_{\eta^0}\simeq1.0$, $0.43$ and $0.10$ for BP1, BP2 and BP3,
respectively. For BP1 and BP2 the charged scalar is less degenerate,
with $x_f\Delta_{H^\pm}\simeq3.1$. For BP3, however, $x_f\Delta_{H^\pm}\simeq1.0$.
From BP1 to BP3, the inert scalars are therefore increasingly populated at
freeze-out. The effective cross section grows accordingly, and the
standard-cosmology abundance, given by the large-$T_{\rm RH}$ plateau of each
curve, decreases. For $T_{\rm RH}\lesssim T_f$, the faster expansion
during kination makes $\Omega_{N_1}h^2$ grow as $T_{\rm RH}$ decreases,
roughly as $1/T_{\rm RH}$ up to the logarithm in Eq.~\eqref{eq:enhancement}.
The observed abundance, shown by the horizontal black line, is thus
reached at $T_{\rm RH}=0.987$, $0.340$ and $0.273$~GeV for BP1--BP3,
respectively. Within this benchmark sequence the stronger depletion
requires a smaller equality temperature, i.e.\ a larger $x_{\rm RH}$. For the benchmark values
of $x_{\rm RH}\simeq260$, $940$ and $1760$, Eq.~\eqref{eq:ROmega_est} gives
$R_\Omega\approx0.7$, $0.9$ and $0.9$, while the full results of
Fig.~\ref{fig:relic_lambda5} give $R_\Omega\simeq0.84$, $0.95$ and $0.96$.
The difference reflects the cut-off of the late-time depletion discussed
below Eq.~\eqref{eq:enhancement}.

Fig.~\ref{Fig:BP1b} shows $\Omega_{N_1}h^2$ as a function of
$M_{A^0}-M_{N_1}$ for BP3 and several values of $T_{\rm RH}$. The
abundance increases with the splitting, because the inert-scalar
contributions to $\sigma_{\rm eff}$ are suppressed by $e^{-x_f\Delta_i}$.
At fixed splitting, lowering $T_{\rm RH}$ increases the abundance. Across
the whole splitting range shown, standard cosmology yields an
underabundant $N_1$. This agrees with the expectation of
Sec.~\ref{subsec:freezeout}. For BP3, which lies just below its
$M_*\simeq490$~GeV, gauge annihilation alone already
gives $\Omega_{\rm gauge}h^2\simeq0.116<0.12$, and at the benchmark $\lambda_5$ the
Yukawa-mediated scalar annihilations lower the abundance by a further
factor of almost $30$. The benchmark underabundance therefore follows from efficient scalar
annihilation and co-annihilation. The amount of depletion depends on
the full spectrum and Yukawa texture, not solely on the degree of
compression.

%%%%%%%%%%%%%%%%%%%%%%%%%% Scan Table %%%%%%%%%%%%%%%%%%%%%%%%%%%%%%
\begin{table}[t]
\begin{center}
\begin{tabular}{| c | c | c | c |}
  \hline
  Parameter    &   Range   &   Parameter    &   Range [GeV]  \\
\hline
$\lambda_{2}$     &  	 $0.1$            &
$M_{A^0}$   &  $[100,600]$            \\
$\lambda_{3}$   &   $\pm[10^{-8},1]$           &
$M_{N_1}$   &   $[100,500]$   	   \\
$\lambda_{4}$   &   $\pm[10^{-8},1]$   	   &
$M_{N_2}$   &   $[10^{2},5000]$   	   \\
$\lambda_{5}$          &	     $[10^{-12},10^{-9}]$   &
$M_{N_3}$    &	  $[10^{2},10^4]$       \\
    \hline
  \end{tabular}
\end{center}
\caption{Parameter ranges considered in our numerical analysis, with $N_1$ being the lightest $\mathbb{Z}_2$-odd particle.}
 \label{tab:range}
\end{table}
%%%%%%%%%%%%%%%%%%%%%%%%%% Scan Result %%%%%%%%%%%%%%%%%%%%%%%%%%%
\begin{figure}[tbh]
	\centering
	\subfloat[]{\includegraphics[width=0.47\textwidth]{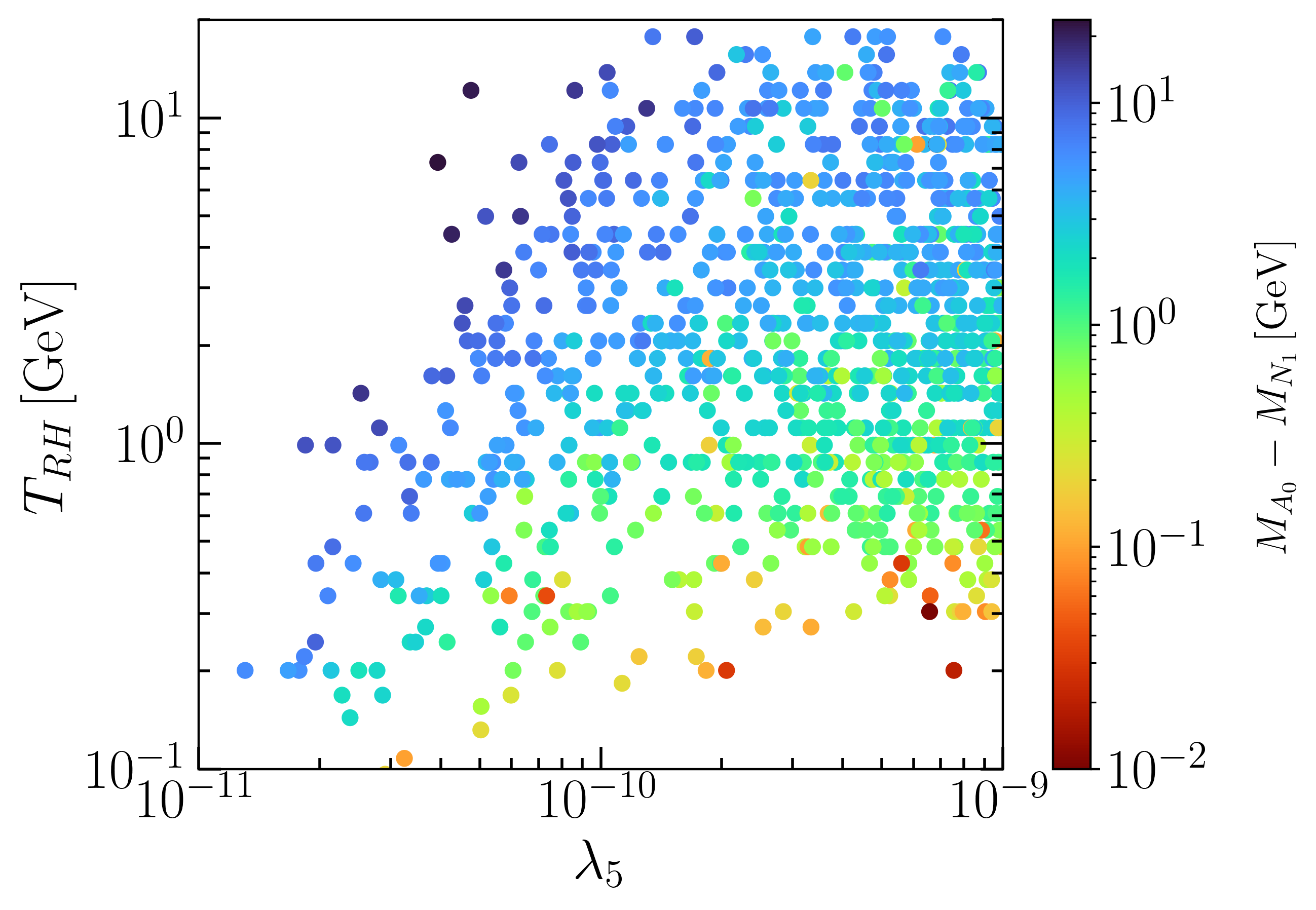}\label{fig:relic_correlation1a}}\quad
    \subfloat[]{\includegraphics[width=0.47\textwidth]{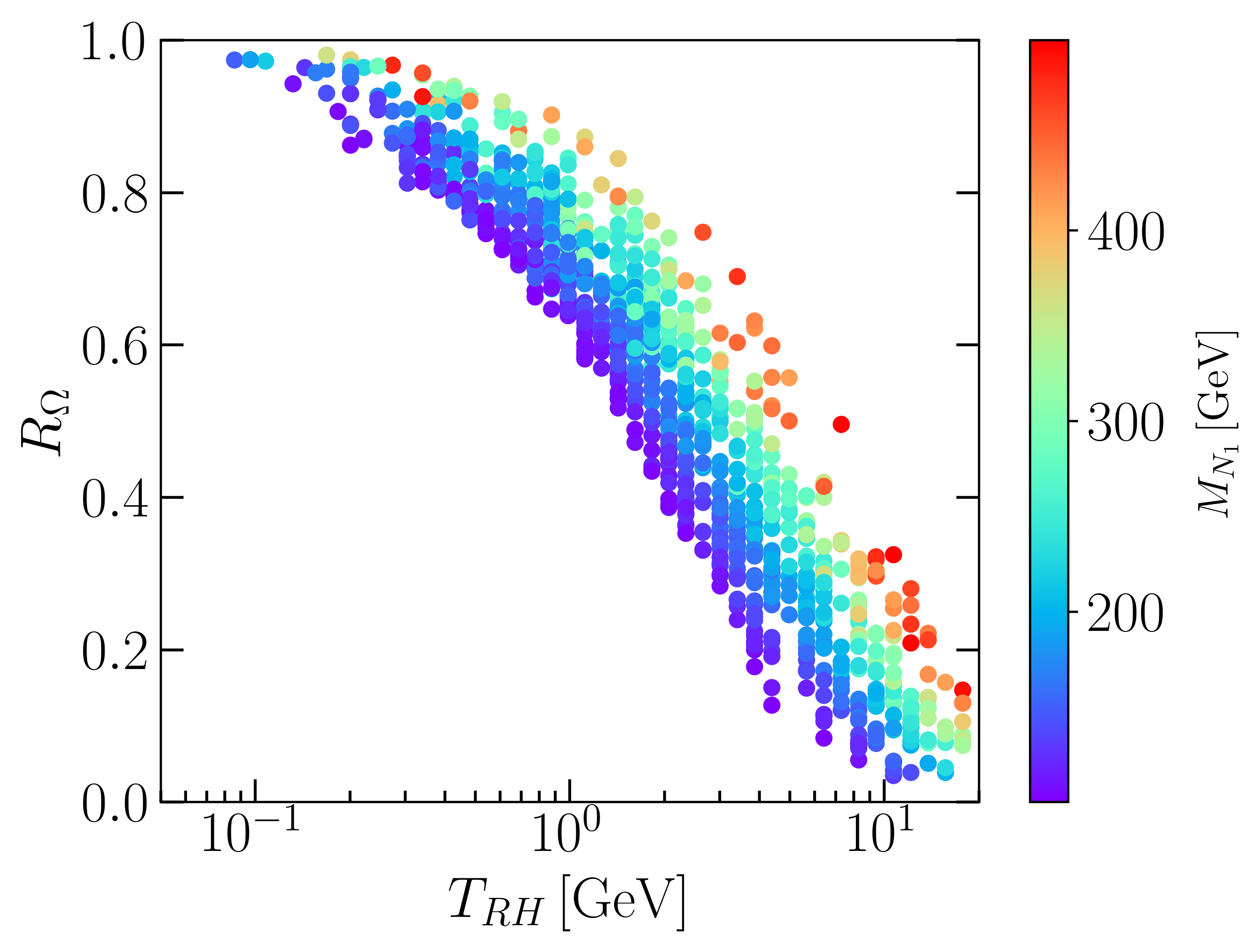}\label{fig:relic_correlation1b}}

    \caption{In Fig.~\ref{fig:relic_correlation1a}, we show allowed points in the $\lambda_5$--$T_{\rm RH}$ plane, with the color scale representing the mass splitting $M_{A^0}-M_{N_1}$, and Fig.~\ref{fig:relic_correlation1b} shows the variation of $R_\Omega$ with $T_{\rm RH}$, with the color scale representing the DM mass $M_{N_1}$. The results illustrate the interplay between co-annihilation and the kination-dominated expansion history in reproducing the observed DM relic abundance. The points are constructed using the best-fit neutrino oscillation parameters and satisfy the adopted $2\sigma$ relic-density interval. }
	\label{fig:relic_correlation1}
\end{figure}
%%%%%%%%%%%%%%%%%%%%%%%%%% %%%%%%%%%%%%%%%%%%%%%%%%%%%%%%
The scan varies the parameters of Tab.~\ref{tab:range} and constructs the Yukawa matrix through the Casas--Ibarra parametrization,
Eq.~\eqref{eq:Ynu}, using the best-fit oscillation data. The scan points are selected using the constraints described in
Sec.~\ref{subsec:constraints}; $T_{\rm RH}$ is determined by requiring
$\Omega_{N_1}h^2$ to lie within the $2\sigma$ observed interval
$0.1176$--$0.1224$. 
Fig.~\ref{fig:relic_correlation1a} shows the viable points in the
$\lambda_5$--$T_{\rm RH}$ plane, colored by the mass splitting
$M_{A^0}-M_{N_1}$. The splitting controls the efficiency of
co-annihilation through $e^{-x_f\Delta_{\eta^0}}$. Points with smaller
splittings have a smaller standard-cosmology abundance. They therefore
require a lower $T_{\rm RH}$, i.e.\ a stronger kination effect, to
reproduce $\Omega_{\rm DM}^{\rm obs}h^2$. The required $T_{\rm RH}$ also depends on
$\lambda_5$. As shown in Sec.~\ref{subsec:freezeout}, for
$\lambda_5\lesssim10^{-10}$ the Yukawa-mediated annihilations
$\eta\eta\to\nu\nu$ through $N_{2,3}$ exchange dominate, so that the
standard-cosmology abundance grows as $\lambda_5^2$. Smaller values of
$\lambda_5$, i.e.\ larger Yukawa couplings, therefore also require a lower
$T_{\rm RH}$. This is visible as the rise of the upper edge of the
distribution in Fig.~\ref{fig:relic_correlation1a}: points with
$\lambda_5\lesssim3\times10^{-11}$ require $T_{\rm RH}\lesssim1$~GeV,
whereas $T_{\rm RH}$ of $10$~GeV or more is reached mainly for
$\lambda_5\gtrsim10^{-10}$. At fixed $\lambda_5$, the remaining spread in
$T_{\rm RH}$ is driven by the splitting, together with $M_{N_1}$, the
$N_{2,3}$ masses and the $R$ matrix.

Fig.~\ref{fig:relic_correlation1b} shows $R_\Omega$ as a function of
$T_{\rm RH}$, colored by the dark matter mass $M_{N_1}$. $R_\Omega$
decreases as $T_{\rm RH}$ increases, as expected from
Eq.~\eqref{eq:ROmega_est}. In the kination-dominated limit the enhancement of the expansion rate
scales approximately as $T_f/T_{\rm RH}\simeq x_{\rm RH}/x_f$. It
becomes negligible for $T_{\rm RH}\gg T_f\sim M_{N_1}/20$, where
the abundance tends to its RD value and $R_\Omega\to0$. At low $T_{\rm RH}$,
$R_\Omega$ approaches unity: these points would make up only a small
fraction of the dark matter in standard cosmology. At fixed $T_{\rm RH}$,
Eq.~\eqref{eq:ROmega_est} also predicts a larger $R_\Omega$ for heavier
$N_1$, since $x_{\rm RH}\propto M_{N_1}$, and this ordering is seen across
the whole scanned range. A turnover would be expected only for masses at
which neither the gauge nor the Yukawa-mediated annihilations deplete the
abundance far below the observed value, which the scan does not reach.
The scan thus illustrates a continuous region of parameter space in
which efficient annihilation and co-annihilation would otherwise leave
$N_1$ underabundant. For a fixed particle-physics point the required
$T_{\rm RH}$ follows from its full annihilation and co-annihilation
network, which depends on the spectrum, scalar quartics and Yukawa
texture. The size of the Yukawa couplings is correlated with $\lambda_5$.

\subsection{Implications for the neutrino Yukawa sector}
\label{subsec:yukawa}
The relic-density constraint must be read together with the radiative
neutrino mass relation, Eq.~\eqref{eq:numass}. Since the tiny $\lambda_5$
values considered here make $H^0$ and $A^0$ almost degenerate,
the loop functions are linear in $\lambda_5$ to excellent accuracy,
$\Lambda_k\propto\lambda_5$, as in Eq.~\eqref{eq:Lambda_small}. The
Casas--Ibarra parametrization, Eq.~\eqref{eq:Ynu}, then gives, for fixed
masses, oscillation data and $R$ matrix,
\begin{equation}
Y^\nu_{k\alpha}\propto\Lambda_k^{-1/2}\propto|\lambda_5|^{-1/2}.
\label{eq:Yscaling}
\end{equation}
Small values of $\lambda_5$ thus imply large Yukawa couplings, as
emphasized in
Refs.~\cite{Toma:2013zsa,Vicente:2014wga,Hagedorn:2018spx}. The scaling
also depends on the singlet masses. For $M_{N_k}\gg M_{\eta^0}$,
Eq.~\eqref{eq:Lambda} gives
\begin{equation}
\Lambda_k\simeq\frac{\lambda_5v^2}{32\pi^2M_{N_k}}\left[\ln\frac{M_{N_k}^2}{M_{\eta^0}^2}-1\right].
\label{eq:Lambda_heavy}
\end{equation}
For otherwise comparable Casas--Ibarra factors, the heavy singlets
$N_{2,3}$ can therefore have larger Yukawa couplings than $N_1$, with
$|Y^\nu_{k\alpha}|\propto\left[M_{N_k}/(\lambda_5\ln(M_{N_k}^2/M_{\eta^0}^2))\right]^{1/2}$.
This hierarchy appears in all benchmarks of Tab.~\ref{Tab:BPs}, where
$|Y^\nu_{1\mu}|\simeq0.2$--$0.3$ while $|Y^\nu_{3\mu}|\simeq2$.

Two conditions bound $\lambda_5$ from below. The first is perturbativity,
$|Y^\nu_{k\alpha}|\lesssim\sqrt{4\pi}$. The second is cLFV. The
$\mu\to e\gamma$ amplitude is proportional to
$\sum_kY^{\nu*}_{k\mu}Y^\nu_{ke}F(M_{N_k}^2/M_{H^\pm}^2)$, with $F$ a loop
function~\cite{Toma:2013zsa}. Large muon-flavor couplings are therefore
allowed only if the electron-flavor couplings are correspondingly small,
or if the contributions of different $N_k$ cancel. Within the
Casas--Ibarra parametrization, this condition is met for suitable choices
of the $R$ matrix and the Majorana phases~\cite{Vicente:2014wga,Chun:2023vbh}.
At a muon collider, the relevant couplings are those of the muon flavor.
We therefore define
\begin{equation}
Y_\mu^{\rm eff}\equiv\Big(\sum_{k=1}^3|Y^\nu_{k\mu}|^2\Big)^{1/2}.
\label{eq:Ymu_eff}
\end{equation}
This quantity summarizes the overall muon-flavor coupling strength.
It is a useful proxy for the Yukawa-mediated charged-scalar production
rate, although the amplitudes weight the individual couplings by
mass-dependent propagators. Individual singlet-pair channels instead
depend on the corresponding coupling products.
\begin{figure}[tbh]
	\centering
    \includegraphics[width=0.55\textwidth]{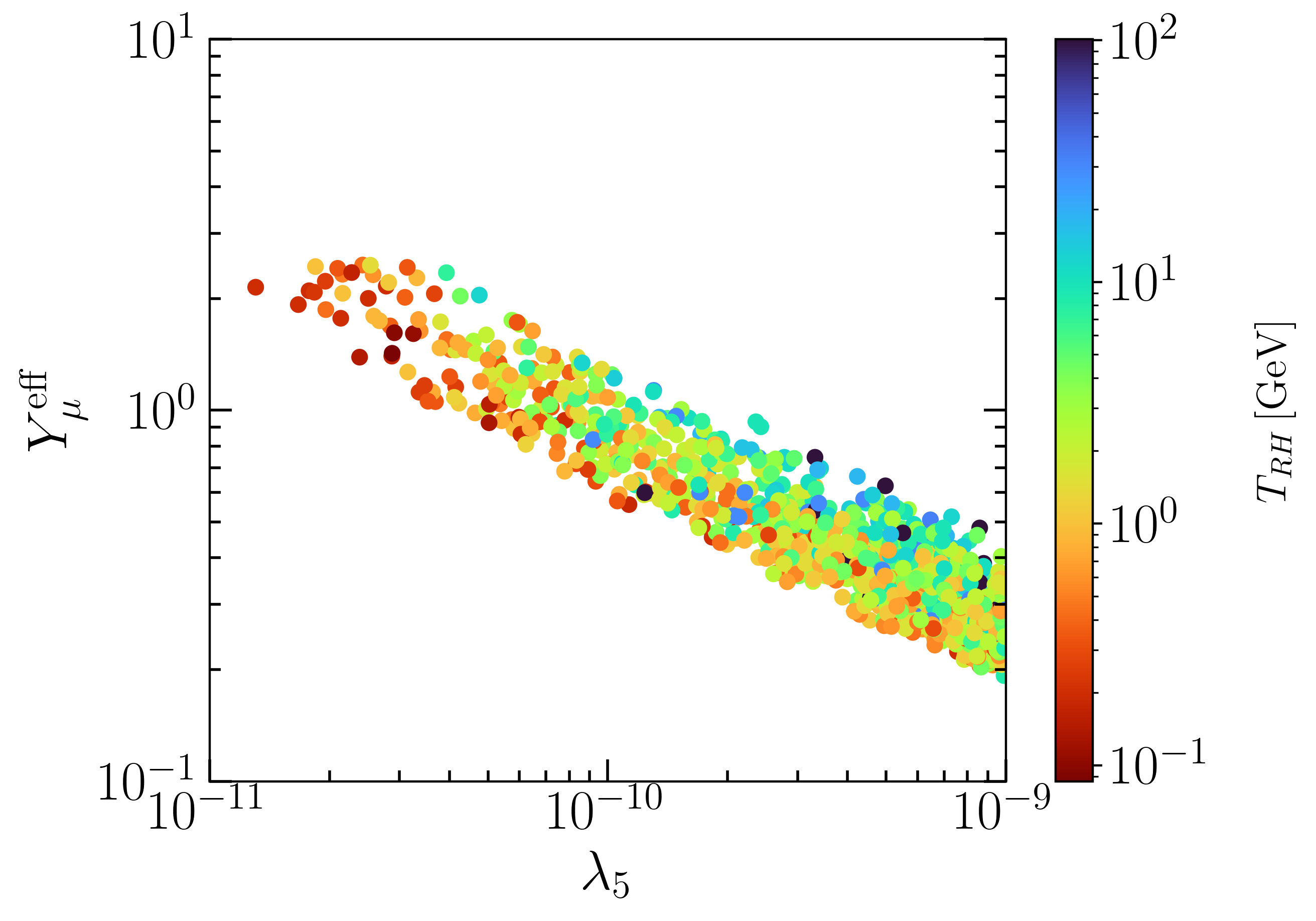}
	\caption{Correlation between the effective muon-sector Yukawa coupling $Y_\mu^{\rm eff}$ and the scalar coupling $\lambda_5$ for the viable parameter points. The color scale denotes the kination--radiation equality temperature $T_{\rm RH}$ required to reproduce the observed DM relic abundance in the kination-dominated cosmology. The points satisfy the selection criteria of the numerical scan described in Sec.~\ref{subsec:relic}.}
	\label{fig:Yeff_lambda5}
\end{figure}
%%%%%%%%%%%%%%%%%%%%%%%%%%%%%%%%%%%%%%%%%%%%%%%%%%%%%%%%%%%%%

Fig.~\ref{fig:Yeff_lambda5} shows the expected anticorrelation between
$Y_\mu^{\rm eff}$ and $\lambda_5$, $Y_\mu^{\rm eff}\propto\lambda_5^{-1/2}$,
following Eq.~\eqref{eq:Yscaling}. The spread at fixed $\lambda_5$
reflects the remaining freedom in the singlet masses and in the
Casas--Ibarra parameters. The color scale gives the value of $T_{\rm RH}$ required by
the relic-density constraint. The two are correlated: the points with the
largest couplings, $Y_\mu^{\rm eff}\gtrsim1.5$, mostly require
$T_{\rm RH}\lesssim1$~GeV, because the same large Yukawa couplings drive
the scalar annihilations $\eta\eta\to\nu\nu$ and lower the
standard-cosmology abundance (Sec.~\ref{subsec:relic}). The relic density
does not, however, fix the Yukawa couplings. The viable scan points span a range of $\lambda_5$ for which an equality
temperature above the BBN bound can restore the observed abundance.
For such underabundant particle-physics points, kination allows the
relic-density condition to constrain $T_{\rm RH}$ rather than uniquely
select the Yukawa scale. It removes the requirement that the depletion by
co-annihilation and scalar annihilation be weak, which in standard
cosmology would push the spectrum away from the compressed limit, require
$\lambda_5$ large enough to suppress the Yukawa couplings, or require
$y_1$ small enough for conversion-driven freeze-out
(Sec.~\ref{subsec:freezeout}). Conversely, measurements of the spectrum and muon-flavor couplings
could constrain $T_{\rm RH}$ if the other couplings governing the
freeze-out cross section were independently determined. Configurations with
$Y_\mu^{\rm eff}=\mathcal{O}(1)$, a compressed inert spectrum and the
observed dark matter abundance are thus viable. These are the
configurations that give the enhanced muon-collider signals studied in
the following sections.
%%%%%%%%%%%%%%%%%%%%%%%%%%%%%%%%%%%%%%%%%%%%%%
\section{Collider analysis}
\label{sec:production}

The kination-modified relic density constraint allows compressed scotogenic spectra with sizable neutrino Yukawa couplings (Sec.~\ref{subsec:yukawa}). A high energy muon collider~\cite{Delahaye:2019omf,Li:2023tbx,InternationalMuonCollider:2025sys,Stratakis:2025ofm}
provides a direct probe of the muon-flavor entries $Y^\nu_{i\mu}$, which connect the initial-state muons to the $\mathbb{Z}_2$-odd sector. In addition to the electroweak production of inert scalars, these interactions enable Yukawa-mediated charged scalar and singlet fermion production. In this section we first study the production rates at $\sqrt{s}=10~\mathrm{TeV}$ and the decay patterns of three illustrative normal-ordering benchmark spectra. We then perform a detector-level analysis of the resulting dilepton, trilepton and inclusive $\geq 4 \ell$ signatures at $\mathcal{L}=10~\mathrm{ab}^{-1}$, and estimate their discovery sensitivity.

\begin{figure}[tbh]
	\centering
	\subfloat[]{\includegraphics[width=0.30\textwidth]{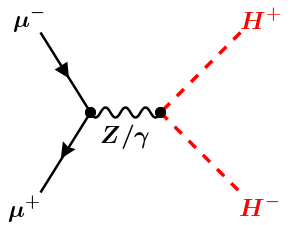}}\hfill
    \subfloat[]{\includegraphics[width=0.30\textwidth]{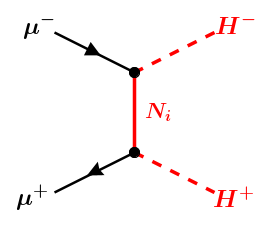}}\hfill
    \subfloat[]{\includegraphics[width=0.34\textwidth]{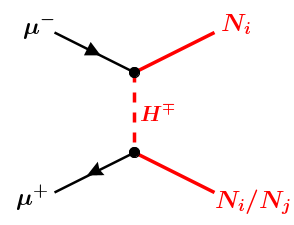}}
	\caption{Tree-level Feynman diagrams for the production mechanisms considered at the muon collider. Panels (a) and (b) show charged scalar pair production, $\mu^+\mu^-\to H^+H^-$, through the electroweak $s$-channel $\gamma/Z$ exchange and the Yukawa-mediated $t$-channel $N_i$ exchange, respectively. Panel (c) shows a representative $t$-channel charged scalar exchange contributing to $\mu^+\mu^-\to N_iN_j$.}
	\label{fig:feyn}
\end{figure}

The production processes relevant to the multilepton analysis are $\mu^+\mu^-\to H^+H^-$ and $\mu^+\mu^-\to N_iN_j$ with at least one heavy singlet ($i,j=1,2,3$ and $(i,j)\neq(1,1)$), illustrated in Fig.~\ref{fig:feyn}. For the benchmark spectra, $H^0,A^0\to N_1\nu$ and $N_1$ is stable; direct neutral-scalar or $N_1N_1$ production is therefore invisible at parton level in the absence of additional radiation, and is not included in our multilepton signal samples. We restrict the signal calculation to the listed annihilation processes and leave a dedicated study of vector-boson-fusion contributions and their associated event topologies for future work.

%%%%%%%%%%%%%%%%%%%%%%%%%%%%%%%%%%%%%%%%%%%%%%%%%

\subsection{Charged scalar pair production}
\label{subsec:HpHm}
\begin{figure}[tbh]
	\centering
 	\includegraphics[width=0.55\textwidth]{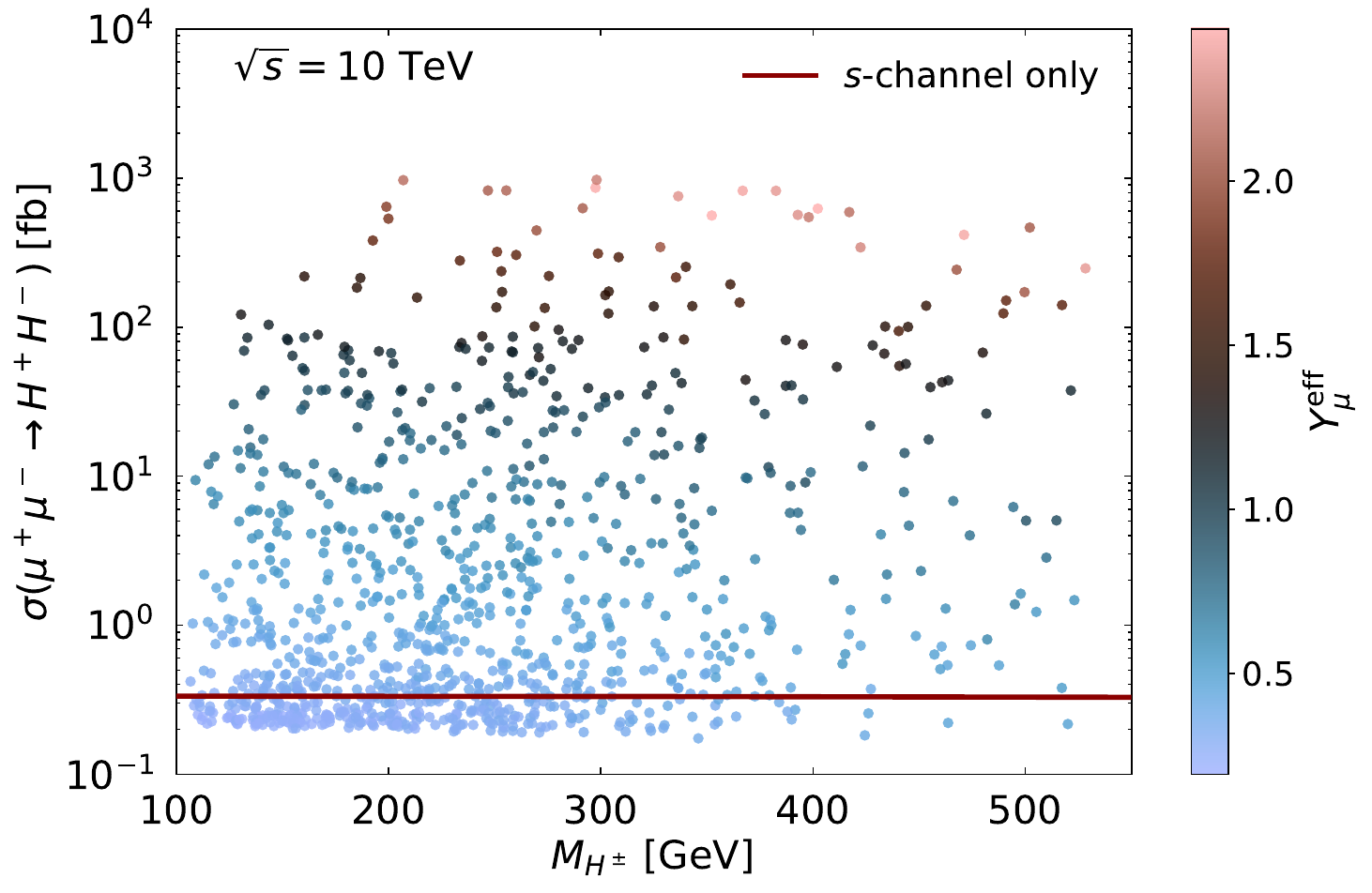}
	\caption{Total production cross-section for $\mu^+\mu^-\to H^+ H^-$ at a $\sqrt{s}=10~{\rm TeV}$ muon collider as a function of the charged scalar mass $M_{H^\pm}$. The color scale represents the effective muon-sector Yukawa coupling $Y_\mu^{\rm eff}$ of Eq.~\eqref{eq:Ymu_eff}. The solid red line denotes the electroweak $s$-channel contribution from $\gamma/Z$ exchange alone. The enhancement of the total production rate above the $s$-channel prediction originates from $t$-channel $N_i$ exchange, while points lying below the red curve result from destructive interference between the $s$- and $t$-channel amplitudes.}
	\label{fig:HpHm_xsec}
\end{figure}

Charged scalar pair production, $\mu^+\mu^-\to H^+H^-$, receives the usual electroweak $s$-channel contribution from $\gamma/Z$ exchange, Fig.~\ref{fig:feyn}(a). In addition, it receives a $t$-channel contribution from $N_i$ exchange, Fig.~\ref{fig:feyn}(b), which is proportional to $|Y^\nu_{i\mu}|^2$. Since $N_i$ couples only to the lepton doublet, the $t$-channel amplitude involves left-chiral muon fields. It therefore interferes only with the left-handed part of the $s$-channel amplitude. The total cross-section reads~\cite{Liu:2022byu},
\begin{eqnarray}
	\sigma(\mu^+\mu^-\to H^+H^-) &=& \frac{\pi\alpha^2}{s}\Bigg\{\frac{\beta^3}{3}\left[1+g_L(g_L+g_R)\,\chi_Z+\frac{1}{2}g_L^2\left(g_L^2+g_R^2\right)\chi_Z^2\right]
	\nonumber\\
	&&+\sum_{i,j=1}^3\frac{|Y^\nu_{i\mu}|^2|Y^\nu_{j\mu}|^2}{64\pi^2\alpha^2}\,H_{ij}
	+\sum_{i=1}^3\frac{|Y^\nu_{i\mu}|^2}{8\pi\alpha}\left(1+g_L^2\,\chi_Z\right)F_i\Bigg\},
	\qquad \chi_Z\equiv\frac{s}{s-M_Z^2}.
	\label{eq:HpHm_xsec}
\end{eqnarray}
The three terms correspond to the electroweak $s$-channel contribution, the pure $t$-channel contribution and the $s$--$t$ interference, respectively. The left- and right-handed $Z$ couplings of the muon are
\begin{equation}
	g_L=\frac{-1+2s_W^2}{2s_Wc_W},
	\qquad
	g_R=\frac{s_W}{c_W},
	\label{eq:gLgR}
\end{equation}
normalized to the positron charge $e$, with $s_W=\sin\theta_W$ and $c_W=\cos\theta_W$. The $ZH^+H^-$ coupling in this convention is $-eg_L$. The left- and right-chiral $s$-channel amplitudes, relative to their photon exchange parts, are proportional to $1+g_L^2\chi_Z$ and $1+g_Lg_R\chi_Z$, respectively. The helicity average of their squared magnitudes gives the first term in Eq.~\eqref{eq:HpHm_xsec}, including the factor $1/2$ multiplying $\chi_Z^2$. The kinematic functions are
\begin{eqnarray}
	H_{ij} &=& \left\{
	\begin{array}{lc}
		-2\beta+\xi_i \ln \dfrac{\xi_i+\beta}{\xi_i-\beta} & \quad i=j, \\[8pt]
		\dfrac{F_j-F_i}{\xi_i-\xi_j} & \quad i\neq j,
	\end{array}\right.\\
	F_i &=&  \xi_i \beta - \frac{\xi_i^2-\beta^2}{2}\ln \frac{\xi_i+\beta}{\xi_i-\beta},
\end{eqnarray}
with
\begin{equation}
	\xi_i= \frac{2}{s} \left(M_{H^\pm}^2-M_{N_i}^2\right)-1,
	\qquad
	\beta= \sqrt{1-\frac{4M_{H^\pm}^2}{s}}.
	\label{eq:xi_beta}
\end{equation}
At $\sqrt{s}=10$~TeV the electroweak contribution is almost independent of
$M_{H^\pm}$ in the mass range of interest and amounts to
$\sigma_{s}\simeq0.3$~fb. Fig.~\ref{fig:HpHm_xsec} shows the total cross-section for the viable points of the scan, with the color scale giving
$Y_\mu^{\rm eff}$. Including $N_i$ exchange enhances the rate dramatically.
For a large fraction of the points the cross-section reaches
$1$--$10^2$~fb, and the largest values approach
$\mathcal{O}(10^3)$~fb, i.e.\ more than three orders of magnitude above the
electroweak rate. The pure $t$-channel term scales as $|Y^\nu_{i\mu}|^2|Y^\nu_{j\mu}|^2$.
For many points with $Y_\mu^{\rm eff}=\mathcal{O}(1)$ it dominates,
so $\mu^+\mu^-\to H^+H^-$ is sensitive to the muon-flavor Yukawa
couplings and the masses of the exchanged singlets.

Fig.~\ref{fig:HpHm_xsec} also shows a large spread of the cross-section at
fixed $M_{H^\pm}$. Unlike the electroweak term, the full rate depends on all
three couplings $Y^\nu_{i\mu}$ and on the masses $M_{N_i}$, through the
functions $H_{ij}$ and $F_i$. Larger cross-sections are generally associated with larger $Y_\mu^{\rm eff}$. However, $Y_\mu^{\rm eff}$ does not determine
the rate uniquely, because the individual couplings are weighted by
$N_i$ mass dependent functions. A small subset of points lies slightly below
the electroweak prediction. For these points the negative interference term,
which is linear in $|Y^\nu_{i\mu}|^2$, is not compensated by the pure
$t$-channel term, which is quadratic. This happens for small Yukawa couplings.

%%%%%%%%%%%%%%%%%% muon collider charged Higgs Production
%%%%%%%%%%%%%%%%%%%%%%%%%%%%%%%%%%%%%%%%%%%%%%%%%%%%%%%%%%%%%%%%%%%%%%%%

\subsection{Singlet fermion production}
\label{subsec:NN}
\begin{figure}[h]
	\begin{center}

		\mbox{\subfloat[]{\includegraphics[width=0.31\linewidth,angle=0]{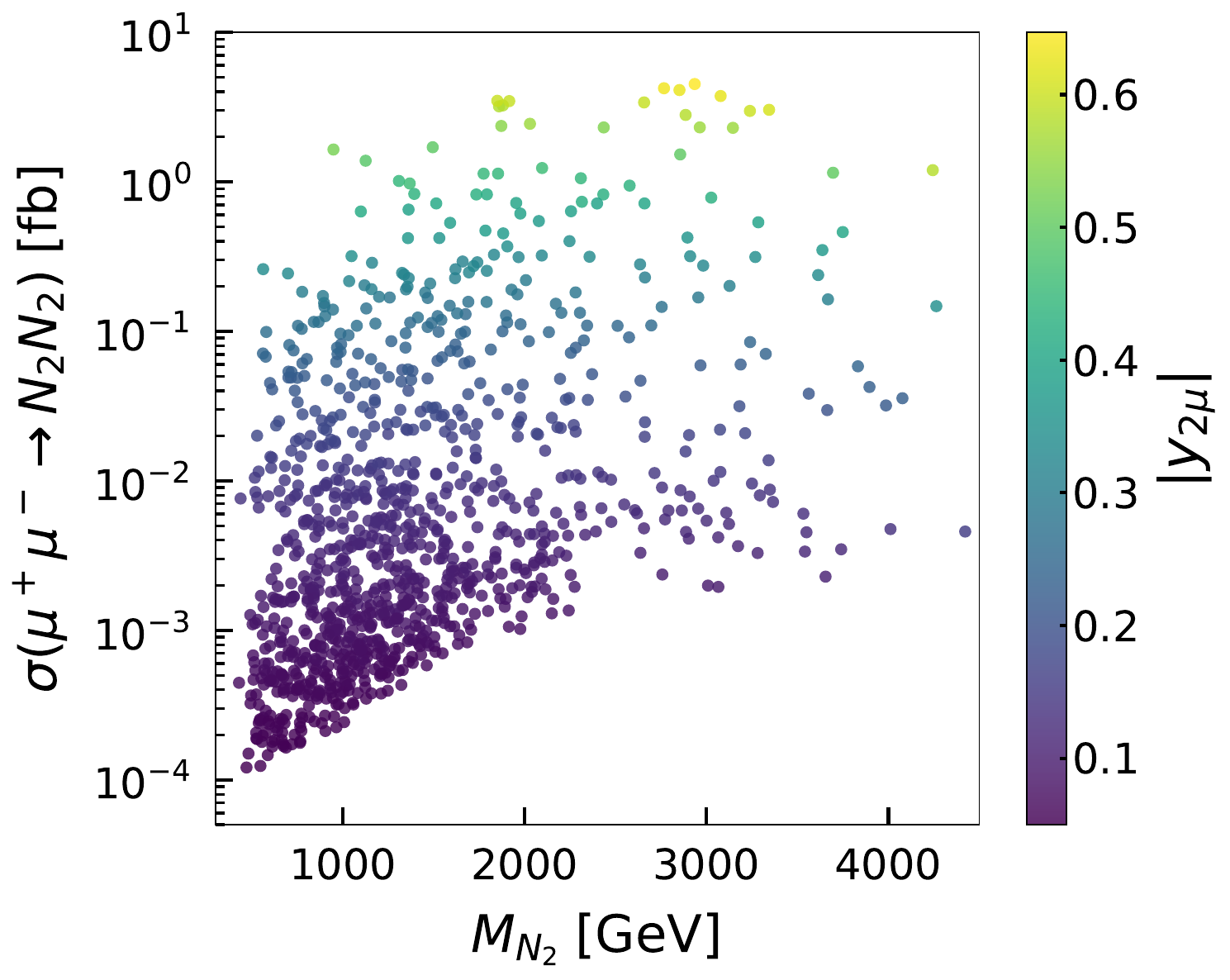}}\quad \quad
			\subfloat[]{\includegraphics[width=0.31\linewidth,angle=0]{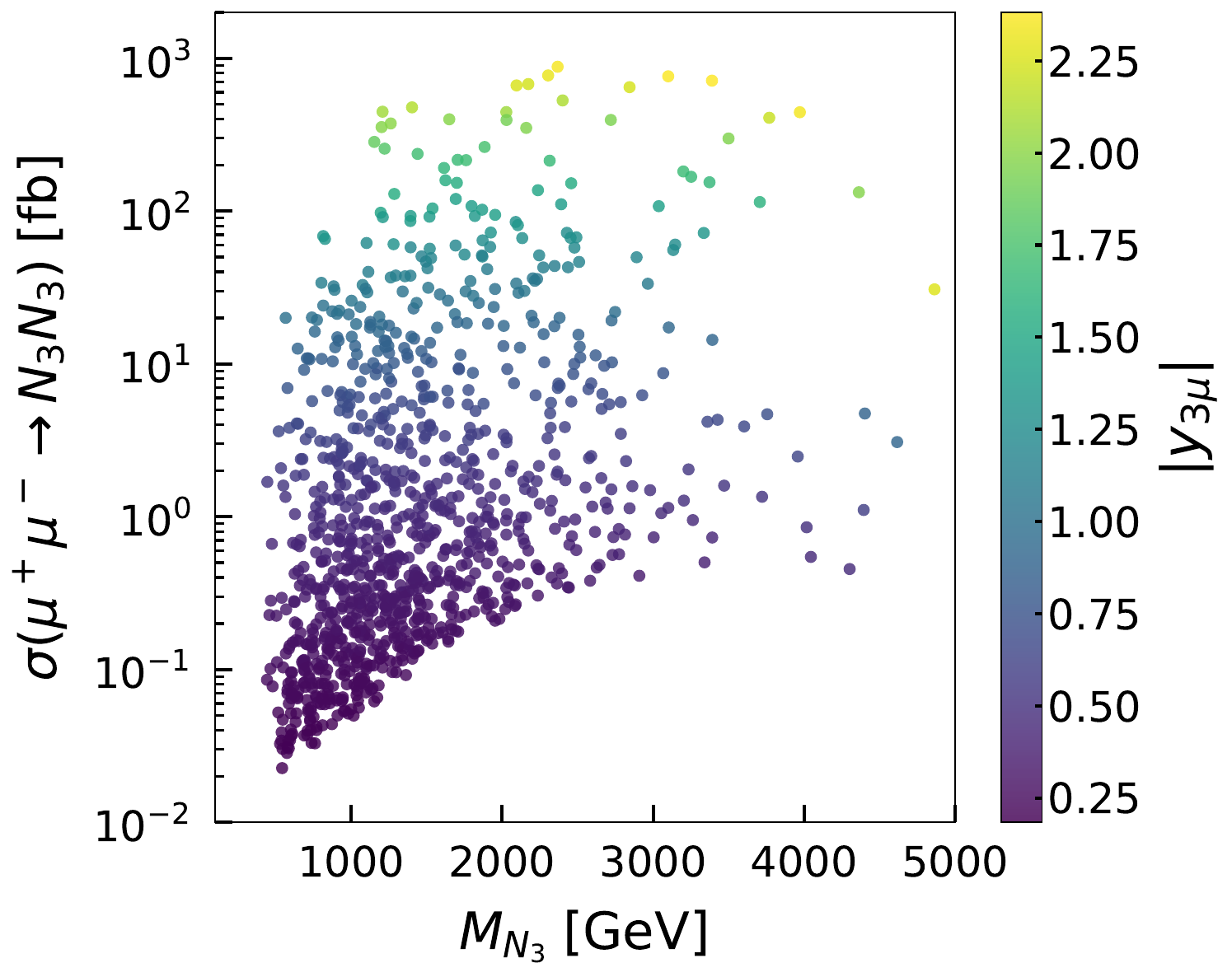}}}
		\mbox{\subfloat[]{\includegraphics[width=0.31\linewidth,angle=0]{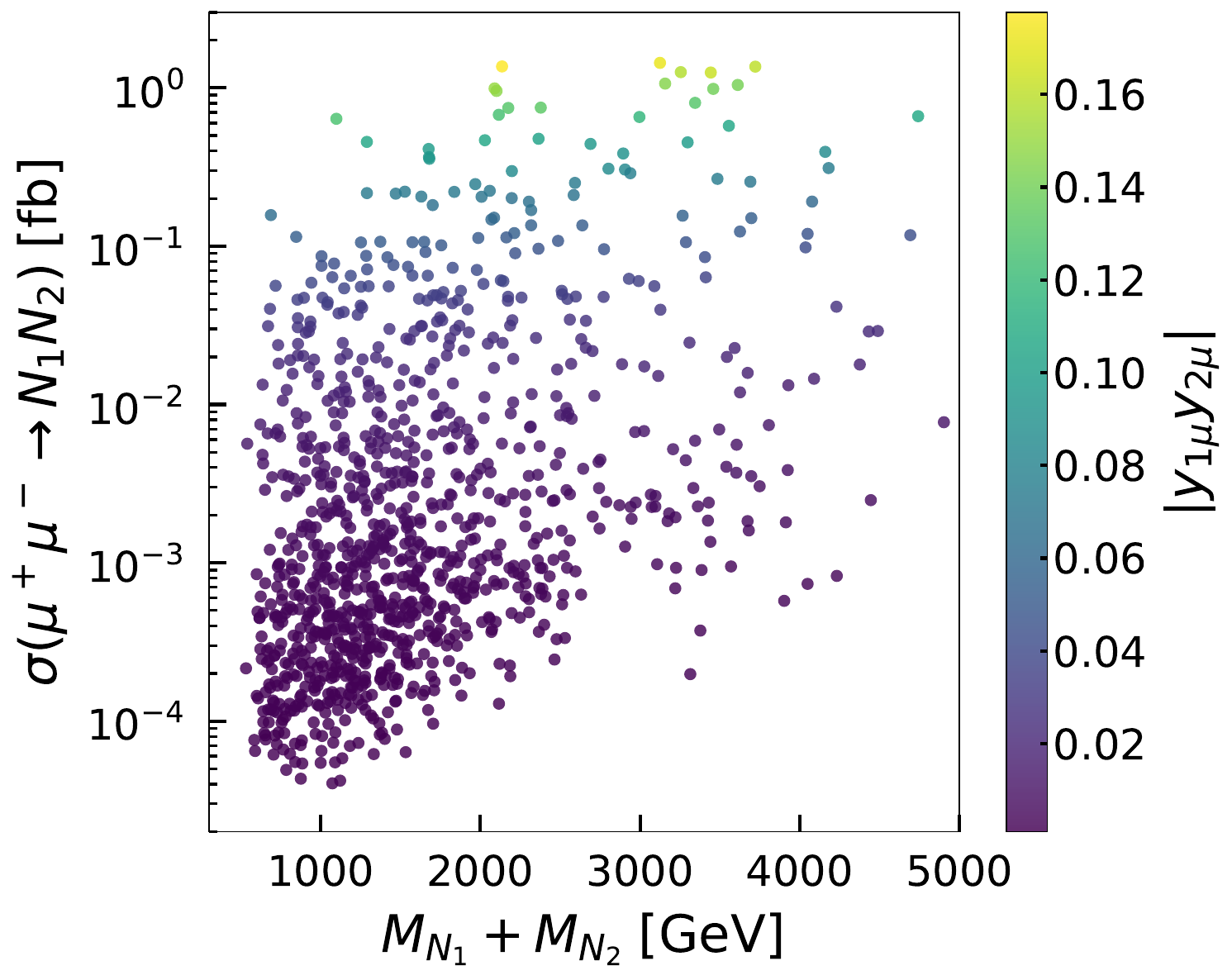}}\enspace
			\subfloat[]{\includegraphics[width=0.31\linewidth,angle=0]{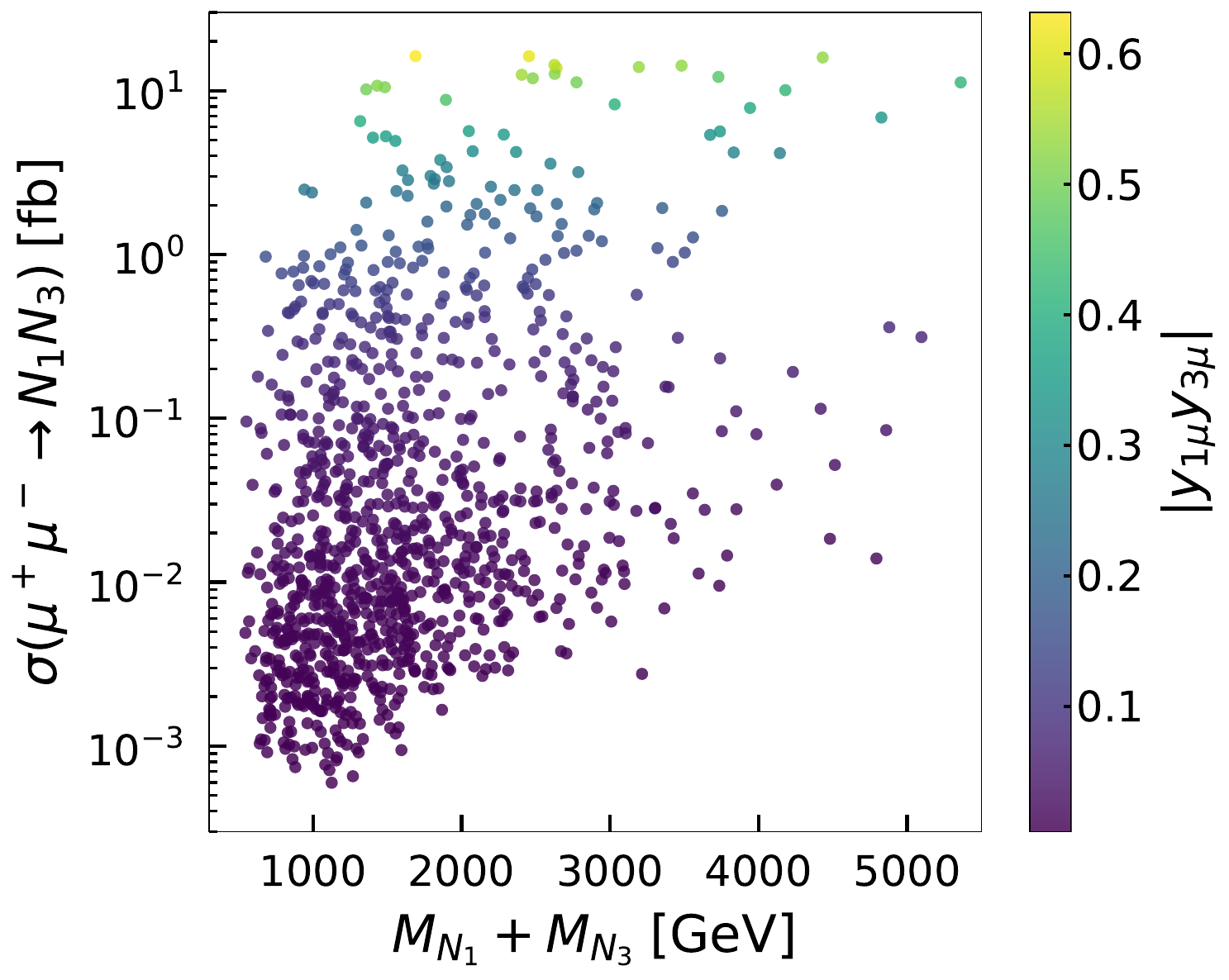}}\enspace
			\subfloat[]{\includegraphics[width=0.31\linewidth,angle=0]{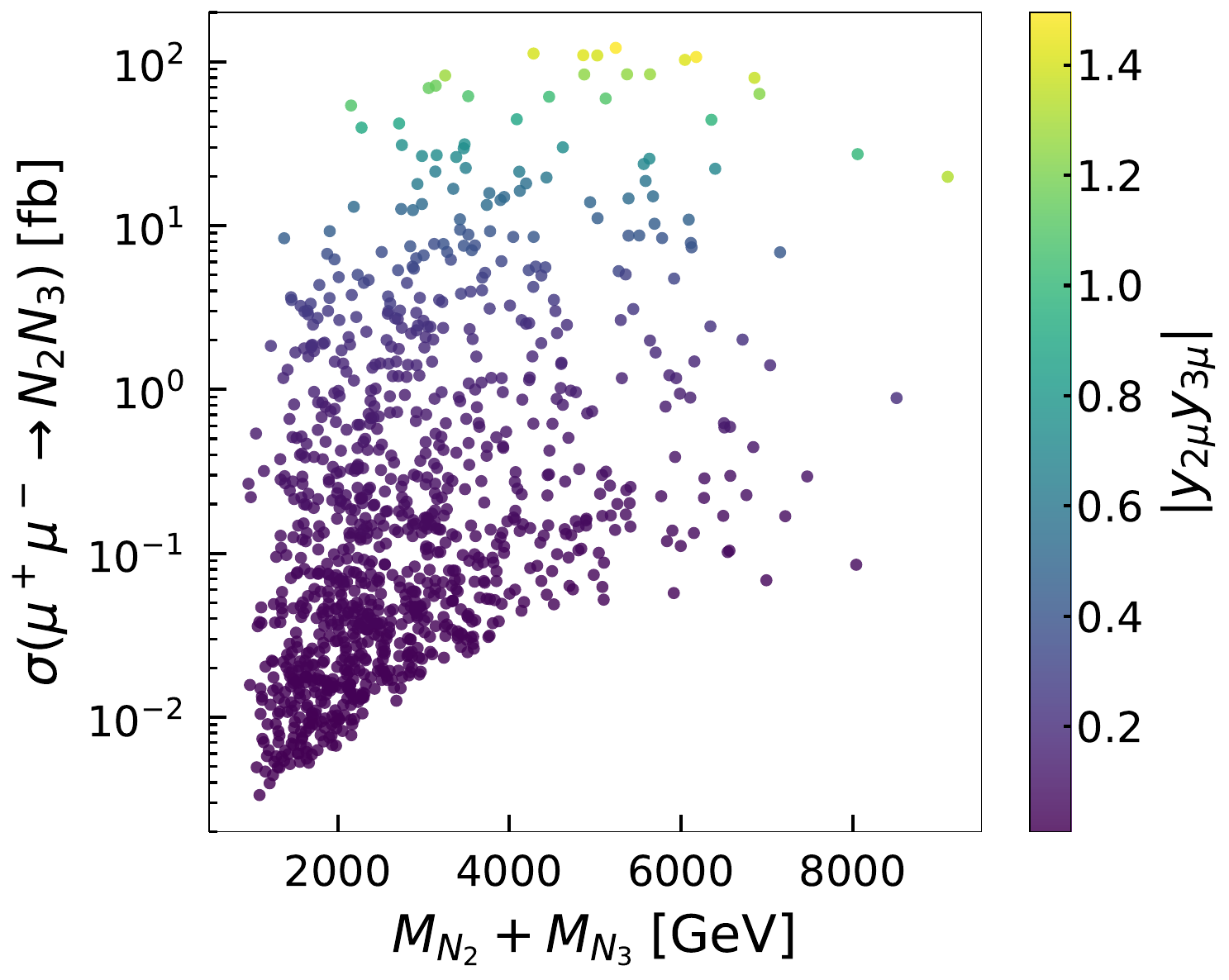}}}
		\caption{Production cross-sections for the singlet fermions at a $\sqrt{s}=10~\mathrm{TeV}$ muon collider for the viable parameter points considered in our analysis. The diagonal production channels $\mu^+\mu^-\to N_2N_2$ and $\mu^+\mu^-\to N_3N_3$ are shown in panels (a) and (b), respectively, as functions of the corresponding singlet-fermion masses. The associated production channels $\mu^+\mu^-\to N_1N_2$, $N_1N_3$, and $N_2N_3$ are shown in panels (c), (d), and (e), respectively, as functions of the corresponding mass sums. The color scales denote the Yukawa combinations relevant for each channel: $|Y^\nu_{2\mu}|$, $|Y^\nu_{3\mu}|$, $|Y^\nu_{1\mu}Y^\nu_{2\mu}|$, $|Y^\nu_{1\mu}Y^\nu_{3\mu}|$, and $|Y^\nu_{2\mu}Y^\nu_{3\mu}|$, respectively.}\label{fig:crosec_NN}
	\end{center}
\end{figure}

The same Yukawa interactions allow the direct production of singlet-fermion
pairs, $\mu^+\mu^-\to N_iN_j$, through $t$- and $u$-channel $H^\pm$ exchange
(Fig.~\ref{fig:feyn}(c)). The fermions are gauge singlets, so these processes
have no electroweak contribution. At fixed masses and relative Yukawa phases, their cross-sections scale
with the coupling magnitudes as $|Y^\nu_{i\mu}|^4$ for $i=j$ and
$|Y^\nu_{i\mu}Y^\nu_{j\mu}|^2$ for $i\neq j$. Fig.~\ref{fig:crosec_NN} shows the production rates for the viable
points, colored by the relevant Yukawa coupling or product.

The diagonal channels show a clear hierarchy. $N_3N_3$ production reaches
much larger cross sections than $N_2N_2$ production, because the viable points
typically have $|Y^\nu_{3\mu}|>|Y^\nu_{2\mu}|$. This hierarchy reflects the Yukawa textures of the selected points;
it is not a universal consequence of the singlet mass ordering. At fixed singlet mass, the spread also reflects the individual
couplings and the dependence on $M_{H^\pm}$ through the propagators. The associated channels
$\mu^+\mu^-\to N_1N_2$ and $N_1N_3$ produce the dark matter particle directly
together with a heavier singlet. They are controlled by
$|Y^\nu_{1\mu}Y^\nu_{2\mu}|^2$ and $|Y^\nu_{1\mu}Y^\nu_{3\mu}|^2$,
respectively, and are therefore suppressed by the smaller $N_1$ coupling. The
$N_2N_3$ channel involves only the heavier states. It becomes sizable when
both $Y^\nu_{2\mu}$ and $Y^\nu_{3\mu}$ are large.

%%%  Cross-section plots for NN pair production  %%%
%%%
\subsection{Benchmark production rates and decays}
\label{subsec:BP_decays}
%%%%%%%%%%%%%%%%%%%%%%%%%%%%%%%%%%%%%%%%
The observable collider signatures of these production modes are determined by both their production cross-sections and the subsequent decay patterns of the $\mathbb{Z}_2$-odd states. In particular, the heavier singlet fermions can decay via charged and neutral inert scalars, giving rise to final states with varying lepton multiplicities accompanied by missing momentum. The relative importance of these signatures thus depends on the interplay between the production cross-sections and the corresponding decay branching fractions. To investigate this, we focus on the normal-ordering benchmark points listed in Tab.~\ref{Tab:BPs}, which feature sizable Yukawa-mediated production rates, and examine their decay patterns to identify the most promising multilepton signatures. These benchmarks illustrate how the large Yukawa couplings responsible for efficient dark matter depletion in the early Universe can also lead to enhanced production rates and distinctive signatures at a muon collider.

In all three cases $N_1$ is the lightest $\mathbb{Z}_2$-odd state. The heavier singlets $N_2$ and $N_3$ have TeV-scale masses, while
$M_{H^\pm}\simeq298$--$502~\mathrm{GeV}$. The charged scalar--DM
mass splittings,
$\Delta M_\pm\equiv M_{H^\pm}-M_{N_1}$, are $37.0$,
$46.1$ and $21.5~\mathrm{GeV}$ for BP1--BP3, respectively.
Correspondingly, the charged lepton from $H^\pm\to N_1\ell^\pm$
has rest-frame energy
$E_\ell^*\simeq (M_{H^\pm}^2-M_{N_1}^2)/(2M_{H^\pm})$,
which is about $35$, $43$ and $21~\mathrm{GeV}$. BP3 thus
illustrates a more compressed charged-scalar spectrum, although the
observed lepton momenta also depend on the boost of the parent scalar.

%%%%%%%%%%%% Cross-sections %%%%%%%%%%%%%%%%%%%%%%%
\begin{table*}[t]
	\centering
	\renewcommand{\arraystretch}{1.2}
	\setlength{\tabcolsep}{5pt}

	\begin{tabular}{@{}lrrrrrr@{}}
		\toprule
		& \multicolumn{6}{c}{$\sigma(\mu^+\mu^- \to X)$ [fb]} \\
		\cmidrule(lr){2-7}
		BP & $H^+H^-$ & $N_2N_2$ & $N_3N_3$ & $N_1N_2$ & $N_1N_3$ & $N_2N_3$ \\
		\midrule
		BP1 & 860.9 & 3.46 & 881.0 & 0.75 & 12.65 & 112.2 \\
		BP2 & 821.6 & 4.50 & 773.0 & 1.26 & 14.35 & 121.51 \\
		BP3 & 465.4 & 2.31 & 350.5 & 1.25 & 13.7 & 59.6 \\
		\bottomrule
	\end{tabular}
	\caption{Production cross sections, in fb, for the charged scalar and singlet-fermion channels at a $\sqrt{s}=10~\mathrm{TeV}$ muon collider for the benchmark scenarios defined in 	Tab.~\ref{Tab:BPs}. These are nominal on-shell leading-order production rates, before decay and detector selection.} \label{Tab:crosec}
\end{table*}
%%%%%%%%%%%%%%%%%%%%%%%%%%%%%%%%%%%%%%%%%%%%%%%%%%

Tab.~\ref{Tab:crosec} summarizes the leading-order production cross-sections. The charged scalar pair production rate is $465$--$861~\mathrm{fb}$, over three orders of magnitude above its electroweak contribution of about $0.3~\mathrm{fb}$. In these benchmarks the $N_3$ exchange dominates the $t$-channel amplitude because $|Y^\nu_{3\mu}|\simeq2$. The decrease of the rate from BP1 to BP3 is mainly associated with the reduction in this coupling, since $(1.962/2.354)^4\simeq0.48$, in addition to differences in the singlet masses and charged scalar propagator kinematics. The same flavor hierarchy explains why $N_3N_3$ production is much larger than $N_2N_2$ production, and why $N_1N_3$ is enhanced relative to $N_1N_2$. The mixed heavy-singlet channel $N_2N_3$ also has sizable rates of about $60$--$122~\mathrm{fb}$. These production rates depend on the particle physics parameters, not directly on $T_{\rm RH}$; kination makes otherwise underabundant, strongly coupled spectra cosmologically accessible.

\paragraph*{Inert-scalar decays.}
The stable $N_1$ escapes detection. Since the charged scalar is
lighter than $N_2$ and $N_3$ for all three benchmarks, its
kinematically accessible two-body Yukawa decays are
$H^\pm\to\ell_\alpha^\pm N_1$, with
$\alpha=e,\mu,\tau$. Neglecting the charged lepton mass,
\begin{equation}
\Gamma(H^\pm\to\ell_\alpha^\pm N_1)
=\frac{|Y^\nu_{1\alpha}|^2}{16\pi}M_{H^\pm}
\left(1-\frac{M_{N_1}^2}{M_{H^\pm}^2}\right)^2.
\label{eq:GammaHp}
\end{equation}
The charged and neutral inert scalars are sufficiently close in
mass that on-shell $W$-mediated charged scalar decays are closed.
Neglecting the phase-space suppressed off-shell weak channels, the
branching fractions are determined by
$\mathrm{BR}(H^\pm\to\ell_\alpha^\pm N_1)
\simeq |Y^\nu_{1\alpha}|^2/y_1^2$, with $y_1$ defined in
Eq.~\eqref{eq:y1}. From the normal-ordering Yukawa matrices we obtain
approximately $67\%$, $21\%$ and $12\%$ for the electron, muon and
tau channels, respectively, for all three benchmarks. The charged
scalar thus decays promptly and directly produces an electron or
muon in about $88\%$ of its Yukawa decays. The neutral inert scalars
decay invisibly via $H^0,A^0\to N_1\nu$ (including conjugate modes).

\paragraph*{Heavy-singlet decays.}
The heavier Majorana singlets have the two-body decay modes
\begin{equation}
N_i\to H^\pm\ell_\alpha^\mp,\qquad
N_i\to H^0\nu_\alpha,\qquad
N_i\to A^0\nu_\alpha,
\qquad i=2,3,
\end{equation}
including the charge-conjugate neutral modes. The charged mode
produces a two lepton cascade,
\begin{equation}
N_i\to H^\pm\ell_\alpha^\mp
\to N_1\ell_\alpha^\mp\ell_\beta^\pm.
\end{equation}
When the inert scalar masses are much smaller than $M_{N_i}$, the
total branching fraction into charged scalars is approximately
$1/2$, and the two neutral scalars share the remaining half.
This is a good approximation for the benchmark mass ratios.

\paragraph*{Signal topologies.}
Charged scalar pair production yields $2\ell+E_T^{\rm miss}$ before
leptonic acceptance and flavor requirements. For $N_1N_i$
production ($i=2,3$), the charged cascade of $N_i$ gives the same
nominal two-lepton topology, while its neutral decay is invisible.
For $N_iN_j$ with $i,j=2,3$, the probability of two charged
cascades is approximately $1/4$, producing four charged leptons
and two stable $N_1$ states; the probability of one charged
cascade is approximately $1/2$, yielding two charged leptons.
The remaining neutral--neutral cascades are invisible. Additional
neutrinos may arise from the decays of taus. These are truth-level
topologies: finite acceptance, thresholds, identification,
isolation, tau decays and additional radiation can change the
number of reconstructed electrons and muons. In particular, the
trilepton category is predominantly populated when one of the
four charged leptons is not reconstructed as an electron or muon.
These considerations motivate the three mutually exclusive
reconstructed multiplicity categories studied below. We do not
consider the single-lepton category, which is less distinctive
and subject to appreciable SM backgrounds.

\subsection{Simulation, baseline selection and statistical treatment}
\label{subsec:event_simulation}

We implement the model in \texttt{FeynRules}~\cite{Alloul:2013bka} and export it in UFO
format~\cite{Degrande:2011ua}. Signal and SM background samples are generated at leading
order with \texttt{MadGraph5\_aMC@NLO}~\cite{Alwall:2014hca} at
$\sqrt{s}=10~\mathrm{TeV}$, showered and hadronized with
\texttt{Pythia8}~\cite{Bierlich:2022pfr}, and passed through \texttt{Delphes}~\cite{deFavereau:2013fsa} using the muon
collider detector configuration. Jets are reconstructed with the
inclusive VLC algorithm~\cite{Boronat:2016tgd} with radius parameter $R=0.5$, retaining
$b$-tagging information. The event yields are normalized using
the leading-order rates; no process dependent higher-order
$K$-factors are applied. Throughout we use
$\mathcal{L}=10~\mathrm{ab}^{-1}$.
The projections below use the benchmark production rates and the
selection efficiencies obtained from the generated samples.

We consider the SM background samples labeled
$\ell^+\ell^-$, $\tau^+\tau^-$, $\ell^+\ell^-\nu\bar\nu$,
$t\bar t$, $t\bar t Z$, $VV$, $VVV$ and $VV\nu\bar\nu$~\cite{Costantini:2020stv, Han:2020uid} in the
cut flow tables. Here $\ell$ denotes electrons or muons in the
direct dilepton sample, and $V$ denotes the electroweak gauge
bosons in the multiboson samples. The background estimates refer
to these simulated samples; generator-level process definitions
and decay selections must be specified to verify that samples
with identical final states do not overlap. A zero entry in a
cut flow means that no simulated events survive the corresponding
selection, not that the physical background is exactly zero.

A specific experimental challenge is the beam-induced background
(BIB) from decays of the circulating muons. Shielding, timing and
dedicated reconstruction can mitigate its impact~\cite{Accettura:2023ked,MAIA:2025hzm,Andreetto:2025mrd,Bartosik:2020xwr}. Our fast detector simulation does not include an event-by-event
BIB overlay. The lepton selections are intended to suppress
sensitivity to the predominantly soft BIB component, but
reconstruction efficiencies, fake lepton backgrounds and
$E_T^{\rm miss}$ may be affected. The results should therefore be
interpreted as projected sensitivities under the stated detector
and SM-background assumptions.

\paragraph*{Common baseline.}
We select reconstructed electrons and muons with
$p_T^\ell\geq10~\mathrm{GeV}$ and $|\eta_\ell|<2.5$, and
require the leading selected lepton to satisfy
$p_T^{\ell_1}\geq20~\mathrm{GeV}$. We denote these requirements
by $\mathcal{C}_0$ and classify events according to the number of
selected leptons, $N_\ell=2$, $N_\ell=3$ or $N_\ell\geq4$.
No jet or missing transverse momentum cut is applied at this
stage. We use $E_T^{\rm miss}$ for the magnitude of the
reconstructed missing transverse momentum throughout; the dilepton
categories do not apply an explicit $E_T^{\rm miss}$ threshold,
whereas the higher-multiplicity categories do.

For an unweighted sample of process $a$, the expected selected
event yield in region $r$ is
\begin{equation}
N_{a,r}=\mathcal{L}\,\sigma_a\,\epsilon_{a,r},
\qquad
\epsilon_{a,r}=\frac{N_{a,r}^{\rm sel}}{N_a^{\rm gen}}.
\label{eq:event_yield}
\end{equation}
For weighted samples the efficiency is defined using the weighted
sums. The normalization must include the relevant decay branching
fractions, either in the inclusive efficiency or in $\sigma_a$
if a specific decay chain is generated. The total signal and
background are obtained by summing their respective contributions.

\paragraph*{Discovery significance.}
We use the same statistical prescription for all signal
regions~\cite{Cowan:2010js}. For expected final yields $S$ and
$B$, the statistics-only Asimov discovery significance is
\begin{equation}
Z_A=\sqrt{2\left[(S+B)\ln\left(1+\frac{S}{B}\right)-S\right]}.
\label{eq:ZA}
\end{equation}
We also consider a fractional uncertainty $\delta_B$ on the total
SM background normalization, with $\sigma_B=\delta_B B$. The
corresponding profile-likelihood Asimov expression is
\begin{equation}
Z_A^2=2\left[
(S+B)\ln\left(\frac{(S+B)(B+\sigma_B^2)}
{B^2+(S+B)\sigma_B^2}\right)
-\frac{B^2}{\sigma_B^2}
\ln\left(1+\frac{\sigma_B^2S}{B(B+\sigma_B^2)}\right)
\right],
\label{eq:ZA_sys}
\end{equation}
with $\delta_B=0$, $5\%$ and $10\%$ considered in the analysis
(the $\delta_B=0$ limit is Eq.~\eqref{eq:ZA}). These uncertainties
do not include BIB, signal normalization, higher-order effects,
detector efficiencies or the uncertainties associated with sparse
or incompletely modeled background samples. Large values of
$Z_A$ for the benchmarks indicate rates far above the nominal
discovery threshold under these assumptions, not a quantitatively
validated significance of hundreds or thousands of standard
deviations.

For the statistics-only discovery reach when the expected
background is small, we use the exact Poisson counting
distribution. Let $n_5$ be the smallest integer observed
multiplicity for which
$\mathrm{Prob}(n\geq n_5\mid B)\leq2.87\times10^{-7}$, the
one-sided $5\sigma$ probability. The median discovery yield
$S_5$ then satisfies
$\mathrm{Prob}(n\geq n_5\mid S_5+B)\geq1/2$.
The corresponding minimum post-selection cross-section is
$\sigma_{\rm vis}^{5\sigma}=S_5/\mathcal{L}$.
For regions with larger background we obtain the visible-rate
reach from Eq.~\eqref{eq:ZA}; for nonzero $\delta_B$ we quote
the Asimov estimates from Eq.~\eqref{eq:ZA_sys}.

%%%%%%%%%%%%  Signal Table : Baseline %%%%%%%%%%%%%%%%%

\begin{table*}[tbh]
	\centering
	\renewcommand{\arraystretch}{1.35}
	\setlength{\tabcolsep}{5.5pt}
	\resizebox{\textwidth}{!}{
		\begin{tabular}{ccrrrrrrr}
			\toprule
			\multirow{2}{*}{Final state}
			& \multirow{2}{*}{Benchmark}
			& \multicolumn{6}{c}{Expected signal events after $\mathcal{C}_0$}
			& \multirow{2}{*}{Total} \\
			\cmidrule(lr){3-8}
			&  & $H^+H^-$ & $N_1N_2$ & $N_1N_3$ & $N_2N_3$ & $N_2N_2$ & $N_3N_3$ & \\
			\midrule
			\multirow{3}{*}{$N_\ell=2$} & BP1 & $5.38\times10^{6}$ & $1.73\times10^{3}$ & $3.21\times10^{4}$ & $3.33\times10^{5}$ & $9.90\times10^{3}$ & $2.71\times10^{6}$
			& $8.47\times10^{6}$ \\

			& BP2 & $5.12\times10^{6}$ & $2.93\times10^{3}$ & $3.67\times10^{4}$ & $3.69\times10^{5}$ & $1.35\times10^{4}$ & $2.38\times10^{6}$ & $7.92\times10^{6}$ \\

			& BP3 & $2.74\times10^{6}$ & $2.75\times10^{3}$ & $3.33\times10^{4}$ & $1.76\times10^{5}$ & $6.74\times10^{3}$ & $1.05\times10^{6}$ & $4.01\times10^{6}$ \\

			\midrule

			\multirow{3}{*}{$N_\ell=3$} & BP1 & $7.09\times10^{3}$ & $1.43$ & $23.8$ & $1.11\times10^{5}$ & $3.33\times10^{3}$ & $8.98\times10^{5}$ & $1.02\times10^{6}$ \\

			& BP2 & $6.26\times10^{3}$ & $2.65$ & $26.1$ & $1.24\times10^{5}$ & $4.58\times10^{3}$
			& $7.90\times10^{5}$ & $9.25\times10^{5}$ \\

			& BP3 & $3.05\times10^{3}$ & $2.00$ & $20.8$ & $5.88\times10^{4}$ & $2.25\times10^{3}$
			& $3.46\times10^{5}$ & $4.10\times10^{5}$ \\

			\midrule

			\multirow{3}{*}{$N_\ell\geq4$} & BP1 & $3.79\times10^{2}$ & $0.12$ & $3.04$ & $5.80\times10^{4}$ 	& $1.57\times10^{3}$ & $5.15\times10^{5}$ & $5.75\times10^{5}$ \\

			& BP2 & $5.59\times10^{2}$ & $0.15$ & $2.58$ & $6.65\times10^{4}$ & $2.32\times10^{3}$
			& $4.59\times10^{5}$ & $5.28\times10^{5}$ \\

			& BP3 & $3.26\times10^{2}$ & $0.15$ & $2.19$ & $2.89\times10^{4}$ & $1.08\times10^{3}$
			& $1.88\times10^{5}$ & $2.18\times10^{5}$ \\
			\bottomrule
	\end{tabular}}
	\caption{Expected signal event yields in the reconstructed multilepton channels at a $\sqrt{s}=10~\mathrm{TeV}$ muon collider with an integrated luminosity of $\mathcal{L}=10~\mathrm{ab}^{-1}$. The baseline selection $\mathcal{C}_0$ requires 		$p_T^{\ell_1}\geq20~\mathrm{GeV}$, $p_T^{\ell_{i>1}}\geq10~\mathrm{GeV}$, and 		$|\eta_\ell|<2.5$. No additional kinematic selection is imposed at this stage.}
	\label{Tab:FS_sig}
\end{table*}

Tab.~\ref{Tab:FS_sig} gives the signal composition after
$\mathcal{C}_0$ for all three multiplicities. Charged scalar pair
production accounts for about $63$--$68\%$ of the baseline
dilepton signal, while $N_3N_3$ contributes about $26$--$32\%$.
In contrast, the trilepton and inclusive four-or-more-lepton
categories are dominated by $N_3N_3$ and $N_2N_3$, together
accounting for over $98\%$ of the signal. The $N_1N_{2,3}$
channels mainly populate the dilepton category. Thus the different
lepton multiplicities probe complementary production mechanisms,
and are optimized separately. In every category the first
requirement beyond $\mathcal{C}_0$ is a veto on events containing a
$b$-tagged jet, $N_b=0$, to suppress top quark backgrounds.
% AUTHOR CHECK: the baseline totals of Tables FS_sig and cutflow_2l/4l
% differ at the sub-percent level for some BPs; verify the unrounded
% normalization and use the same event totals in the final tables.

\subsection{Dilepton channel}
\label{subsec:2l_analysis}

\begin{figure}[tbh]
	\begin{center}
		\mbox{\subfloat[]{\includegraphics[width=0.31\linewidth,angle=0]{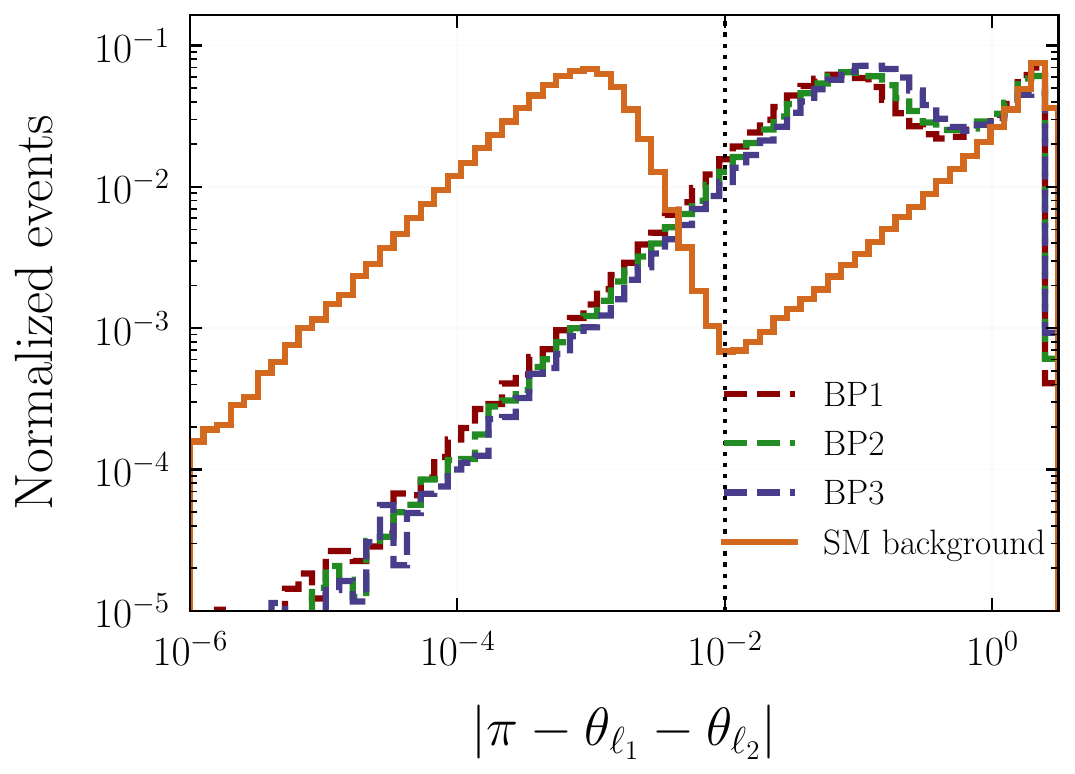}}\enspace
			\subfloat[]{\includegraphics[width=0.31\linewidth,angle=0]{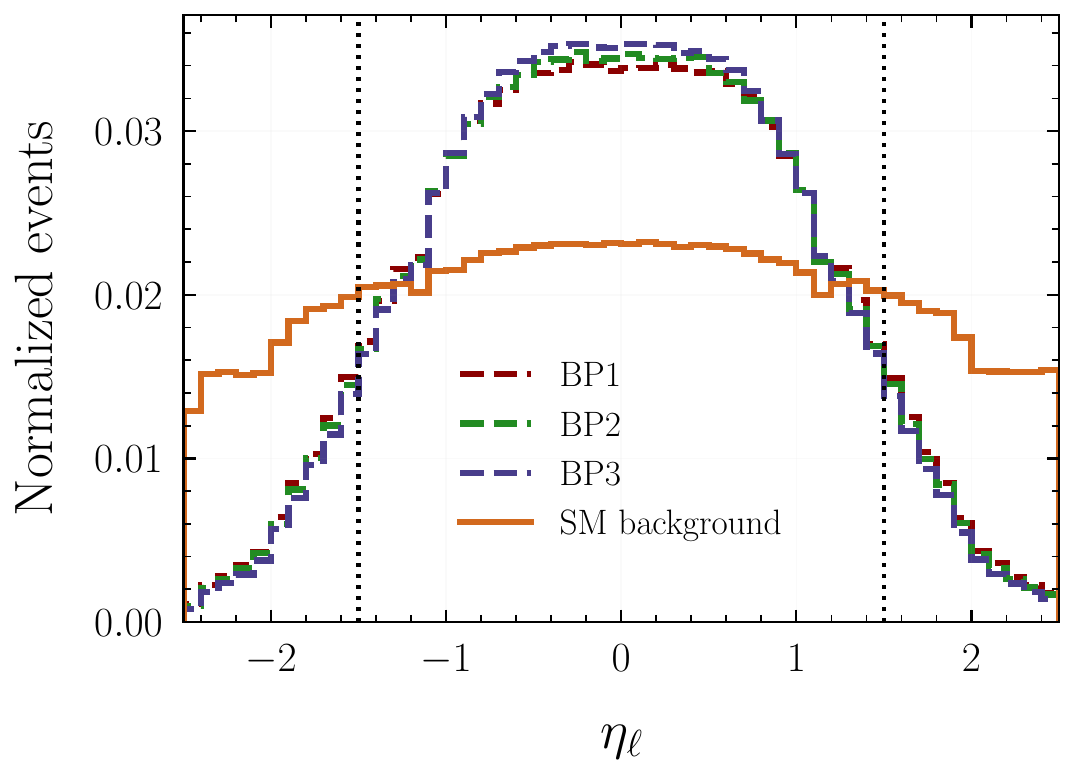}}\enspace
			\subfloat[]{\includegraphics[width=0.31\linewidth,angle=0]{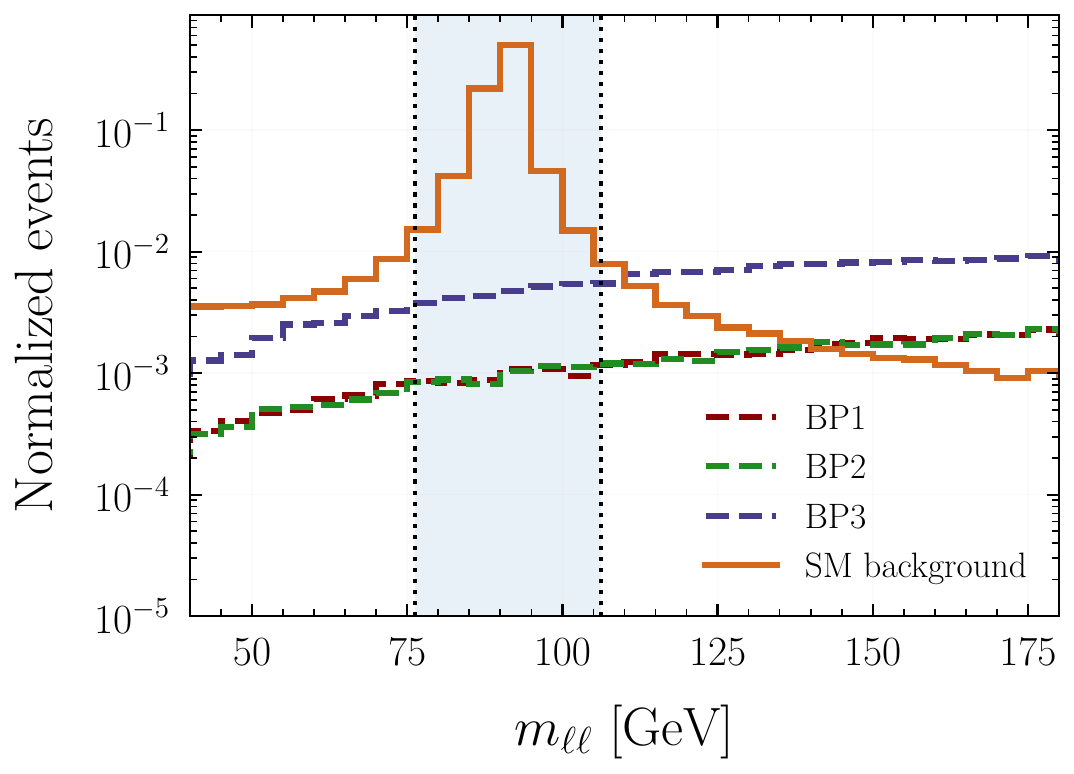}}}
		\caption{Normalized kinematic distributions for the three benchmark scenarios and the total SM background in the inclusive $2\ell+E_T^{\rm miss}$ channel. Panel (a) shows the dilepton polar acollinearity after the baseline selection and $b$-jet veto. Panel (b) shows the lepton pseudorapidity after additionally requiring $A_{\ell\ell}>0.01$. Panel (c) shows the SFOS dilepton invariant mass after the acollinearity and central lepton requirements, prior to applying the $Z$ veto. The vertical dotted lines indicate the selections used in the analysis, while the shaded region in panel (c) denotes the veto window $|m_{\ell\ell}-M_Z|<15~\mathrm{GeV}$. All distributions are normalized to unit area.}\label{fig:2l_kinematics}
	\end{center}
\end{figure}

We first consider the inclusive dilepton category, defined by
exactly two selected electrons or muons, without an explicit
charge, flavor or $E_T^{\rm miss}$ requirement. Both $H^+H^-$
and $N_1N_{2,3}$ can give two charged leptons directly, and
$N_iN_j$ ($i,j=2,3$) contributes through single charged cascades
and migrations from the four-lepton topology. We include all
production processes in Tab.~\ref{Tab:crosec}. The dominant
backgrounds after $\mathcal{C}_0$ are direct dilepton production
and $\ell^+\ell^-\nu\bar\nu$. Fig.~\ref{fig:2l_kinematics}
illustrates the observables used to suppress these backgrounds.

%%%  2l inclusive kinematic plots  %%%
%%%

The polar acollinearity
$A_{\ell\ell}\equiv|\pi-\theta_{\ell_1}-\theta_{\ell_2}|$,
illustrated in Fig.~\ref{fig:2l_kinematics}(a), discriminates
against direct dilepton production. In an approximately two-body
event the polar angles satisfy
$\theta_{\ell_1}+\theta_{\ell_2}\simeq\pi$, whereas the
invisible $N_1$ states and the cascade kinematics broaden the
signal distribution. Requiring $A_{\ell\ell}>0.01$ reduces the
direct $\ell^+\ell^-$ background from $3.97\times10^6$ to
$9.91\times10^2$ events, retaining about $93$--$96\%$ of the
signal after the $b$-jet veto.

The remaining signal leptons are more central than the background
[Fig.~\ref{fig:2l_kinematics}(b)]. The requirement
$|\eta_{\ell_{1,2}}|<1.5$ reduces the total background from
$1.98\times10^6$ to $9.78\times10^5$ events and retains about
$78$--$81\%$ of the preceding signal yield. Finally, background
events with an on-shell $Z$ boson produce a pronounced peak in the
same-flavor opposite-sign (SFOS) dilepton invariant mass
[Fig.~\ref{fig:2l_kinematics}(c)]. We reject an event if its two
leptons form an SFOS pair with $|m_{\ell\ell}-M_Z|<15~\mathrm{GeV}$.
Other charge/flavor combinations are retained. This suppresses
$\ell^+\ell^-\nu\bar\nu$ from $8.54\times10^5$ to
$1.43\times10^5$ events, with a small signal loss.

% ============================================================

\begin{table*}[tbh]
	\centering
	\resizebox{\textwidth}{!}{%
		\begin{tabular}{l|ccc|cccccccc|c}
			\hline
			\multirow{2}{*}{Selection} & \multicolumn{3}{c|}{Signal} & \multicolumn{8}{c|}{SM backgrounds}
			& \multirow{2}{*}{$B_{\rm tot}$} \\
			\cline{2-12}
			& BP1 & BP2 & BP3 & $\ell^+\ell^-$ & $\tau^+\tau^-$ & $\ell^+\ell^-\nu\bar{\nu}$ &
			$t\bar t$ & $t\bar t Z$ & $VV$  &  $VVV$  & $VV\nu\bar{\nu}$ &  \\
			\hline

			Baseline cut $(\mathcal{C}_0)$ &  $8.46\times10^{6}$ &  $7.92\times10^{6}$ &
			$4.01\times10^{6}$ 	& $3.97\times10^{6}$ &  $8.44\times10^{2}$  & $1.76\times10^{6}$
			& $2.39\times10^{2}$ & 	$1.43\times10^{2}$ & $5.91\times10^{3}$  &  $4.54\times10^{3}$
			& $2.44\times10^{5}$ &  $5.98\times10^{6}$ \\

			$N_b=0$ & $8.45\times10^{6}$ &  $7.91\times10^{6}$ & $4.00\times10^{6}$ & $3.97\times10^{6}$
			& $8.43\times10^{2}$ & $1.76\times10^{6}$ &  $2.15\times10^{1}$ & $1.57\times10^{1}$
			& $5.85\times10^{3}$ & $4.21\times10^{3}$ & $2.29\times10^{5}$ & $5.97\times10^{6}$ \\

			$|\pi-\theta_{\ell_1}-\theta_{\ell_2}|>0.01$ & $7.90\times10^{6}$ & $7.48\times10^{6}$
			& $3.82\times10^{6}$ & $9.91\times10^{2}$ & $7.57\times10^{1}$ & $1.75\times10^{6}$
			& $1.99\times10^{1}$ & $1.55\times10^{1}$ & $4.04\times10^{3}$ & $4.07\times10^{3}$
			& $2.27\times10^{5}$ & $1.98\times10^{6}$ \\

			$|\eta_{\ell_{1,2}}|<1.5$ & $6.16\times10^{6}$ & $5.90\times10^{6}$ & $3.09\times10^{6}$
			& $9.17\times10^{2}$ & $6.52\times10^{1}$ & $8.54\times10^{5}$ & $1.29\times10^{1}$
			& $8.71$ & $1.97\times10^{3}$ & $2.25\times10^{3}$ & $1.19\times10^{5}$ & $9.78\times10^{5}$ \\

			SFOS $Z$ veto & $6.15\times10^{6}$ & $5.88\times10^{6}$ & $3.04\times10^{6}$ &
			$9.17\times10^{2}$ & $6.51\times10^{1}$ & $1.43\times10^{5}$ & $1.28\times10^{1}$ & $4.28$
			& $1.91\times10^{3}$ & $1.12\times10^{3}$ & $4.61\times10^{4}$ & $1.94\times10^{5}$ \\
			\hline
		\end{tabular}}
	\caption{Cut flow for the inclusive $2\ell+E_T^{\rm miss}$ signal region at a $\sqrt{s}=10~\mathrm{TeV}$ muon collider. The event yields correspond to an integrated luminosity of $\mathcal{L}=10~\mathrm{ab}^{-1}$.
	The baseline selection $\mathcal{C}_0$ requires $p_T^{\ell_1}\geq20~\mathrm{GeV}$, $p_T^{\ell_2}\geq10~\mathrm{GeV}$, and $|\eta_\ell|<2.5$. The $Z$ veto rejects events containing an SFOS pair with $|m_{\ell\ell}-M_Z|<15~\mathrm{GeV}$. No explicit $E_T^{\rm miss}$ threshold is imposed.}\label{tab:cutflow_2l}
\end{table*}

The cumulative cut flow is given in Tab.~\ref{tab:cutflow_2l}.
After the baseline, $b$-jet veto, acollinearity, central-lepton
requirement and SFOS $Z$ veto, the total background is reduced
from $5.98\times10^6$ to $1.94\times10^5$ events, while
$6.15\times10^6$, $5.88\times10^6$ and $3.04\times10^6$
signal events survive for BP1--BP3, respectively. Other
observables, including $E_T^{\rm miss}$, $E_{\ell\ell}$,
$\Delta\phi_{\ell\ell}$ and the dilepton mass away from the
$Z$ resonance, were examined but did not improve the sensitivity
for the adopted selection.

\paragraph*{Opposite-flavor dilepton category}
%%%%%%%%%%%%%%%%%%%%%%%%%%%%%%%%%%%%%%%%%%%%%%%%%%
Requiring exactly one selected electron and one selected muon
defines the opposite-flavor $e\mu$ category. No additional
charge requirement is imposed. Although it is a subset of the
inclusive dilepton sample at baseline, its final selection
differs from the inclusive selection and overlaps with it; the
two categories are therefore treated as alternatives and their
significances are not statistically combined. The large direct
same-flavor background and the on-shell $Z\to\ell^+\ell^-$
contribution are strongly suppressed by the flavor requirement,
so neither the acollinearity cut nor the SFOS $Z$ veto is used
for this category.

\begin{figure}[tbh]
	\centering
	\includegraphics[width=0.5\textwidth]{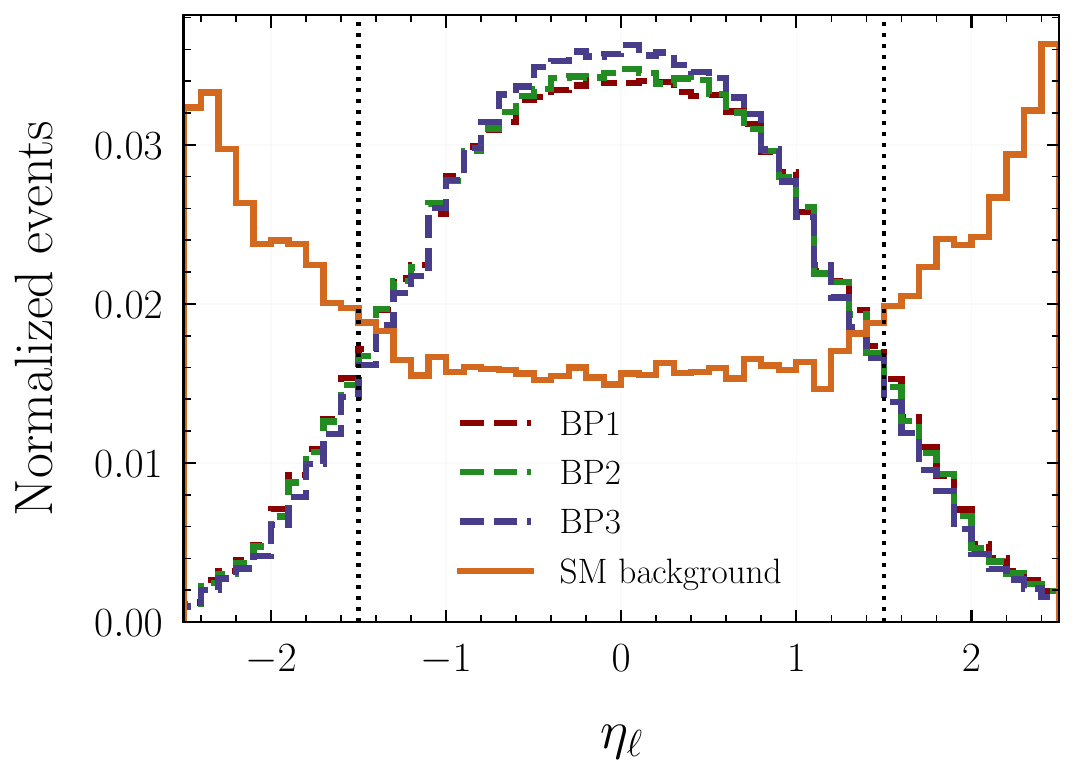}
	\caption{Normalized lepton pseudorapidity distributions for the three benchmark scenarios and the total SM background in the $e\mu+E_T^{\rm miss}$ category after the baseline selection and $b$-jet veto. Exactly one reconstructed electron and one reconstructed muon are required. The vertical dotted lines indicate the central lepton selection $|\eta_\ell|<1.5$ adopted in the analysis. All distributions are normalized to unit area.}
	\label{fig:emu_eta}
\end{figure}

Fig.~\ref{fig:emu_eta} shows the normalized $\eta_\ell$ distributions after the baseline selection, the $b$-jet veto, and the $e\mu$ flavor requirement. The signal is concentrated in the central region, whereas the total SM background develops a comparatively larger forward component. We therefore impose $|\eta_{\ell_{1,2}}|<1.5$. This requirement reduces the background from $2.21\times10^5$ to $4.32\times10^4$ events, while retaining $3.11\times10^6$, $2.92\times10^6$, and $1.50\times10^6$ signal events for
BP1, BP2, and BP3, respectively, as shown in Tab.~\ref{tab:cutflow_emu}.

% ============================================================
% e-mu signal region
% ============================================================

\begin{table*}[tbh]
	\centering
	\resizebox{\textwidth}{!}{%
		\begin{tabular}{l|ccc|cccccccc|c}
			\hline
			\multirow{2}{*}{Selection} & \multicolumn{3}{c|}{Signal} & 	\multicolumn{8}{c|}{SM backgrounds} & \multirow{2}{*}{$B_{\rm tot}$} \\
			\cline{2-12}
			& BP1 & BP2 & BP3 & $\ell^+\ell^-$ & $\tau^+\tau^-$ & $\ell^+\ell^-\nu\bar{\nu}$
			& $t\bar t$ & $t\bar t Z$ & $VV$ & $VVV$ & $VV\nu\bar{\nu}$ & \\
			\hline

			Baseline cut $(\mathcal{C}_0)$ & $4.09\times10^{6}$ & $3.81\times10^{6}$ &
			$1.90\times10^{6}$ & $8.19$ & $423.4$ & $1.62\times10^{5}$ & $119.0$ & $40.7$ & $2.74\times10^{3}$ & $1.23\times10^{3}$ & $5.49\times10^{4}$ & $2.22\times10^{5}$ \\

			$N_b=0$ & $4.09\times10^{6}$ & $3.81\times10^{6}$ & $1.89\times10^{6}$ &
			$8.19$ & $422.8$ & $1.62\times10^{5}$ & $10.7$
			& $4.48$ & $2.73\times10^{3}$ & $1.10\times10^{3}$ & $5.43\times10^{4}$
			& $2.21\times10^{5}$ \\

			$|\eta_{\ell_{1,2}}|<1.5$ & $3.11\times10^{6}$ & $2.92\times10^{6}$ &
			$1.50\times10^{6}$ & $0$ & $371.5$ & $1.69\times10^{4}$ & $6.9$
			& $2.18$ & $1.43\times10^{3}$ & $593.0$ & $2.39\times10^{4}$ &
			$4.32\times10^{4}$ \\
			\hline
		\end{tabular}}
	\caption{Cut flow for the $e\mu+E_T^{\rm miss}$ signal region at a $\sqrt{s}=10~\mathrm{TeV}$ muon collider. The event yields correspond to an integrated luminosity of $\mathcal{L}=10~\mathrm{ab}^{-1}$. The $e\mu$ signal region requires exactly one reconstructed electron and one reconstructed muon satisfying the baseline selection $\mathcal{C}_0$. After the $b$-jet veto, a tighter central lepton requirement, $|\eta_{\ell_{1,2}}|<1.5$, is imposed. No explicit $E_T^{\rm miss}$ threshold is imposed.}
	\label{tab:cutflow_emu}
\end{table*}

Additional requirements on the acollinearity and dilepton energy were tested but were not retained. The acollinearity cut lowers the sensitivity once the direct same-flavor background is removed, while $E_{\ell\ell}<3~\mathrm{TeV}$ improves BP3 only marginally and decreases the sensitivity for BP1 and BP2. The central lepton requirement therefore defines the final optimized $e\mu$ selection beyond the common baseline and $b$-jet veto.

For the comparison of dilepton sensitivities, we use the common
statistical treatment of Sec.~\ref{subsec:event_simulation}.
The final inclusive $2\ell$ region retains roughly twice the
signal of $e\mu$, but the latter has a background smaller by a
factor of about $4.5$. Consequently, the $e\mu$ category offers
a higher discovery significance once the assumed background
normalization uncertainty is included. The combined comparison of
all categories is presented in Sec.~\ref{sec:collider_reach}.

\subsection{Trilepton channel}
\label{subsec:3l_analysis}

\begin{figure}[tbh]
	\begin{center}
		\mbox{\subfloat[]{\includegraphics[width=0.31\linewidth,angle=0]{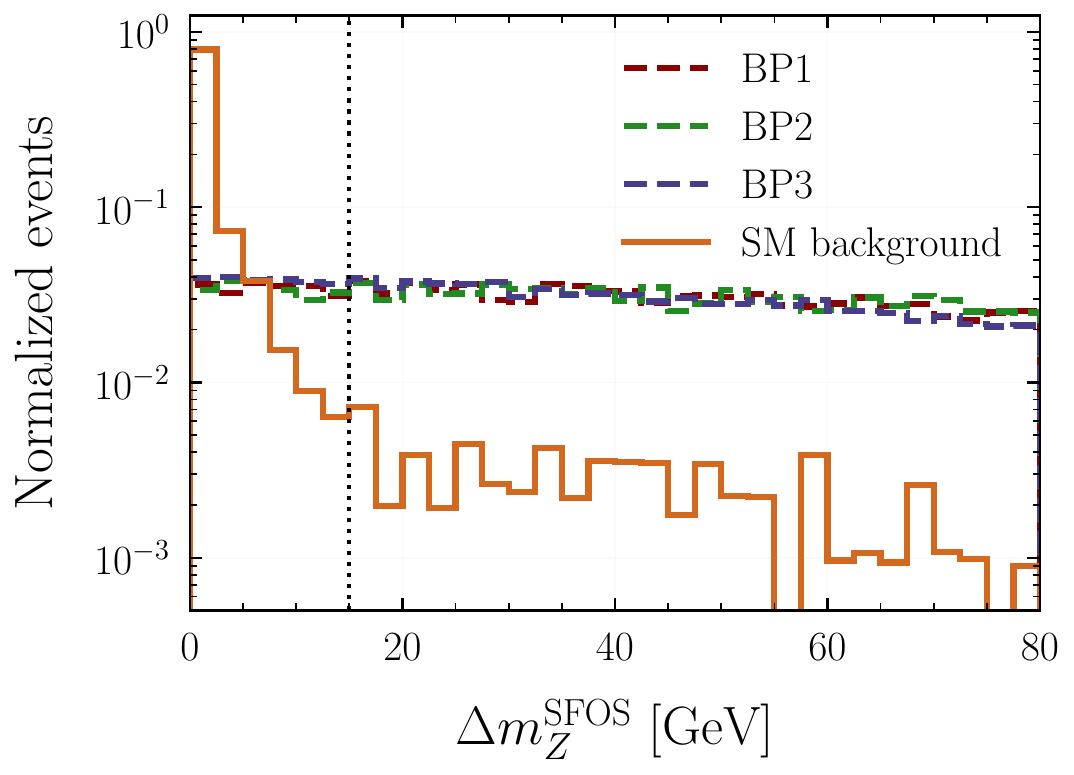}}\enspace
			\subfloat[]{\includegraphics[width=0.31\linewidth,angle=0]{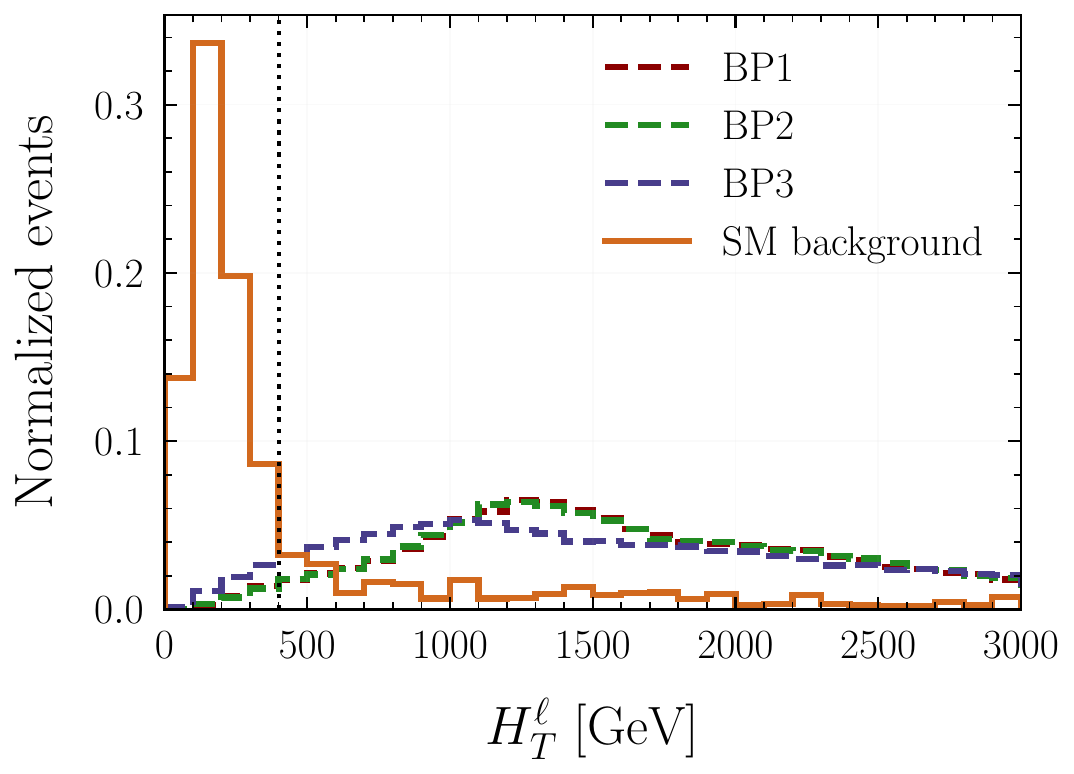}}\enspace
			\subfloat[]{\includegraphics[width=0.31\linewidth,angle=0]{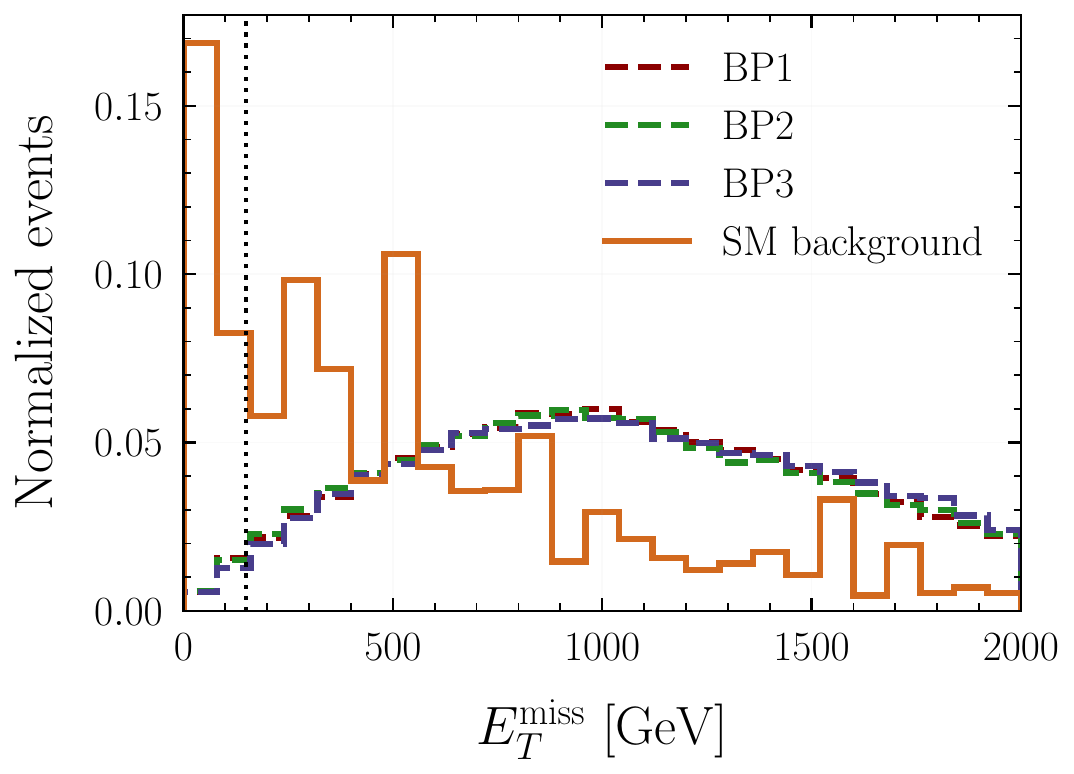}}}
			\caption{Normalized kinematic distributions for the three benchmark scenarios and the total background in the $3\ell+E_T^{\rm miss}$ channel. Panel (a) shows $\Delta m_Z^{\rm SFOS}$ after the baseline selection and $b$-jet veto for events containing at least one SFOS lepton pair. Panel (b) shows the leptonic scalar transverse momentum $H_T^\ell$ after additionally applying the SFOS $Z$ veto, while panel (c) shows the missing transverse momentum after the $Z$ veto and the requirement $H_T^\ell>400~{\rm GeV}$. The vertical dotted lines indicate the corresponding selections used in the analysis. All distributions are normalized to unit area.}\label{fig:3l_kinematics}
	\end{center}
\end{figure}

The trilepton category requires exactly three selected electrons
or muons. The dominant signal is heavy singlet pair production,
with a migration from the two charged cascade topology when one
of the four leptons is not reconstructed as an electron or muon.
It consequently probes mainly $N_3N_3$ and $N_2N_3$ rather than
direct charged scalar pair production. After the common baseline,
the largest background contributions are $VV\nu\bar\nu$ and
$VVV$, followed by $\ell^+\ell^-\nu\bar\nu$. We impose the
common $b$-jet veto and optimize the remaining selection using the
kinematic distributions in Fig.~\ref{fig:3l_kinematics}.

%%%  3l kinematic plots  %%%%%%%%%%%%%%%%%%%%%%%%%%%%%%%%%%%%%%%%%
%%%%%%%%%%%%%%%%%%%%%%%%%%%%%%%%%%%%%%%%%%%%%%%%%%%%%%%%%%%%%%%%
For events containing at least one SFOS pair, we define
\begin{equation}
\Delta m_Z^{\rm SFOS}\equiv
\min_{(i,j)\in\mathrm{SFOS}}
|m_{\ell_i\ell_j}-M_Z|,
\label{eq:delta_mZ}
\end{equation}
where the minimum is taken over all SFOS combinations of the
three selected leptons. The electroweak background contains many
$Z\to\ell^+\ell^-$ decays and therefore peaks at small
$\Delta m_Z^{\rm SFOS}$, while the cascade signal has a much
broader distribution [Fig.~\ref{fig:3l_kinematics}(a)].
We reject events with $\Delta m_Z^{\rm SFOS}<15~\mathrm{GeV}$
and retain events without an SFOS pair. This reduces the
background from $5.49\times10^3$ to $607.4$ events while
retaining at least about $96\%$ of the signal.

We next exploit the harder lepton spectra from the TeV-scale
heavy singlet decays [Fig.~\ref{fig:3l_kinematics}(b)], defining
$H_T^\ell=\sum_{i=1}^{3}p_T^{\ell_i}$.
The requirement $H_T^\ell>400~\mathrm{GeV}$ lowers the total
background to $189.1$ events and retains approximately
$96$--$98\%$ of the preceding signal. Finally, the two stable
$N_1$ states and possible neutrinos produce genuine missing
momentum [Fig.~\ref{fig:3l_kinematics}(c)]. We require
$E_T^{\rm miss}>150~\mathrm{GeV}$, with a small further loss
of signal efficiency.

\begin{table*}[t]
	\centering
	\resizebox{\textwidth}{!}{%
		\begin{tabular}{l|ccc|cccccccc|c}
			\hline
			\multirow{2}{*}{Selection} & \multicolumn{3}{c|}{Signal} & \multicolumn{8}{c|}{SM backgrounds} & \multirow{2}{*}{$B_{\rm tot}$}\\
			\cline{2-12}
			& BP1 & BP2 & BP3 & $\ell^+\ell^-$ & $\ell^+\ell^-\nu\bar{\nu}$ & $\tau^+\tau^-$ & $t\bar t$ & $t\bar t Z$ & $VV$ & $VVV$ & $VV\nu\bar{\nu}$ & \\
			\hline

			Baseline cut $(\mathcal{C}_0)$ & $1.02\times10^{6}$ & $9.25\times10^{5}$ &
			$4.10\times10^{5}$ & $32.8$ & $299.0$ & $1.51$ & $2.54$
			& $22.4$ & $19.5$ & $632.7$ & $5.02\times10^{3}$ & $6.03\times10^{3}$ \\

			$N_b=0$ & $1.01\times10^{6}$ & $9.19\times10^{5}$ & $4.08\times10^{5}$ &
			$32.8$ & $299.0$ & $1.49$ & $0.22$ & $2.47$ & $19.1$ & $616.2$ & $4.52\times10^{3}$ &
			$5.49\times10^{3}$ \\

			SFOS $Z$ veto & $1.00\times10^{6}$ & $9.07\times10^{5}$ & $3.94\times10^{5}$ & $32.8$
			& $194.8$ & $1.43$ & $0.21$ & $0.38$ & $11.6$
			& $83.4$ & $282.8$ & $607.4$ \\

			$H_T^\ell>400~{\rm GeV}$ & $9.81\times10^{5}$ & $8.91\times10^{5}$ & $3.77\times10^{5}$ &
			$32.8$ & $47.6$ & $1.38$ & $0.17$ & $0.29$
			& $11.6$ & $78.7$ & $16.6$ & $189.1$ \\

			$E_T^{\rm miss}>150~{\rm GeV}$ & $9.65\times10^{5}$ & $8.77\times10^{5}$ & $3.72\times10^{5}$ &
			$0$ & $45.3$ & $1.32$  &  $0.14$ &  $0.27$ & $10.8$
			& $71.3$ & $16.6$ & $145.8$ \\
			\hline
		\end{tabular}}
	\caption{Cut flow for the $3\ell+E_T^{\rm miss}$ signal region at a $\sqrt{s}=10~\mathrm{TeV}$ muon collider. The event yields correspond to an integrated luminosity of $\mathcal{L}=10~\mathrm{ab}^{-1}$. The SFOS $Z$ veto rejects events satisfying $\Delta m_Z^{\rm SFOS}<15~\mathrm{GeV}$, while events without an SFOS pair are retained.}
	\label{tab:cutflow_3l}
\end{table*}

The trilepton cut flow in Tab.~\ref{tab:cutflow_3l} shows that
the background decreases from $6.03\times10^3$ to $145.8$
events, dominated by $VVV$ and $\ell^+\ell^-\nu\bar\nu$ after
selection. The final signal yields are $9.65\times10^5$,
$8.77\times10^5$ and $3.72\times10^5$ for BP1--BP3.
The resulting discovery sensitivities are given together with the
other channels in Sec.~\ref{sec:collider_reach}.

\subsection{Four-lepton channel}
\label{subsec:4l_analysis}

The inclusive $N_\ell\geq4$ channel targets events in which both
heavy singlets decay through the charged cascade. The baseline
signal is predominantly $N_3N_3$, followed by $N_2N_3$,
with a negligible contribution from direct charged scalar pair
production (Tab.~\ref{Tab:FS_sig}). We retain all events
satisfying $\mathcal{C}_0$ with at least four selected leptons.
The four highest-$p_T$ leptons are used to construct the
lepton-based observables, including
$H_T^\ell=\sum_{i=1}^{4}p_T^{\ell_i}$, so events with more
than four selected leptons are not rejected. As in the previous channels, the baseline selection is denoted by $\mathcal{C}_0$ in Tab.~\ref{tab:cutflow_4l}. The first requirement beyond this baseline is the $b$-jet veto.

%%%%%%%%%%%%%%%%%%%%%%%%%%%  Signal and Background Yield 4 lepton %%%%%%%%%%%%%%%%%%%%%%%%%%%
\begin{table*}[tbh]
	\renewcommand{\arraystretch}{1.35}
	\centering
	\resizebox{\textwidth}{!}{%
		\begin{tabular}{l|ccc|cccccccc|c}
			\hline
			\multirow{2}{*}{Selection}
			&
			\multicolumn{3}{c}{Signal}
			&
			\multicolumn{8}{c|}{SM backgrounds}
			&
			\multirow{2}{*}{$B_{\rm tot}$}
			\\
			\cline{2-4}
			\cline{5-12}
			& BP1 & BP2 & BP3 & $\ell^+\ell^-$ & $\ell^+\ell^-\nu\bar{\nu}$ & $\tau^+\tau^-$& $t\bar{t}$ & $t\bar{t}Z$ & $VV$ & $VVV$& $VV\nu\bar{\nu}$& \\
			\hline

			Baseline cut ($\mathcal{C}_0$) & $5.75\times10^{5}$ & $5.29\times10^{5}$
			& $2.19\times10^{5}$ & $8.19$ & $22.65$ & $0.14$ & $0.03$ & $1.97$ & $9.12$ & $70.74$ & $2.83\times10^{3}$ & $2.94\times10^{3}$ \\

			$N_b=0$ & $5.75\times10^{5}$ & $5.28\times10^{5}$ & $2.19\times10^{5}$ &
			$8.19$ & $22.65$ & $0.14$ & $0.002$ & $0.19$ & $9.12$ & $70.48$ & $2.81\times10^{3}$ & $2.92\times10^{3}$ \\

			SFOS $Z$ veto & $5.55\times10^{5}$ & $5.10\times10^{5}$ & $1.97\times10^{5}$ & $8.19$ & $6.80$ & $0.12$ & $0.001$ & $0.01$ & $0.41$ & $3.62$ & $4.16$ & $23.31$ \\

			$H_T^\ell>300~{\rm GeV}$ & $5.55\times10^{5}$ & $5.09\times10^{5}$ & 	$1.97\times10^{5}$ & $8.19$ & $2.27$ & $0.12$ & $0.001$ & $0.01$ & $0.41$ & $3.62$ & $0$ & $14.62$ \\

			$E_T^{\rm miss}>250~{\rm GeV}$ & $5.35\times10^{5}$ & $4.91\times10^{5}$
			& $1.90\times10^{5}$ & $0$ & $0$ & $0.09$ & $0.001$ & $0.01$ & $0$ & $2.91$ & $0$ & $3.01$ \\
			\hline
		\end{tabular}}
	\caption{Cut flow for the inclusive $\geq4\ell+E_T^{\rm miss}$ signal region at a 	$\sqrt{s}=10~{\rm TeV}$ muon collider with $\mathcal{L}=10~{\rm ab}^{-1}$. The SFOS $Z$ veto rejects events with $\Delta m_Z^{\rm SFOS}<25~\mathrm{GeV}$, computed using the four leading leptons. Events without an SFOS pair are retained.}
	\label{tab:cutflow_4l}
\end{table*}

%%%%%%%%%%%%%%%%%%%%%%%%%%%%%%%%%%%%%%%%%%%%%%%%%%%%%%%%%%%%%%%%%%%%%%%%%%%%%%%%%%%%%%%%%%%%%

The SFOS mass variable in Eq.~\eqref{eq:delta_mZ}, evaluated
over the four leading leptons, is again the most effective
background discriminator. We use the wider window adopted in
this analysis, rejecting events with
$\Delta m_Z^{\rm SFOS}<25~\mathrm{GeV}$ and retaining those
without an SFOS pair. This veto suppresses the large on-shell-$Z$ contribution in the
four-lepton category;
it reduces the background from $2.92\times10^3$ to $23.31$
events, retaining about $90$--$97\%$ of the preceding signal.
The subsequent requirements $H_T^\ell>300~\mathrm{GeV}$ and
$E_T^{\rm miss}>250~\mathrm{GeV}$ reduce the residual
background to $3.01$ events, predominantly from $VVV$. The
signal yields remain large, at $5.35\times10^5$,
$4.91\times10^5$ and $1.90\times10^5$ events for the three
benchmarks, respectively.

\subsection{Charge correlations and the Majorana hypothesis}
\label{sec:majorana_charge}

The heavy singlet pair channels also provide a potential handle on the Majorana character of $N_{2,3}$. At tree level the two charge-conjugate modes $N_i\to H^+\ell^-$ and $N_i\to H^-\ell^+$ have equal partial widths. For two independent charged cascades, without charge-dependent acceptance or selection, the ideal charge counting of the two leptons emitted directly at the
heavy-singlet vertices is 
\begin{equation}
N_{++}:N_{--}:N_{\rm OS}=1:1:2,
\label{eq:majorana_charge_ideal}
\end{equation}
where $N_{\rm OS}$ includes both opposite-sign assignments. The
four-lepton topology itself has two positive and two negative
leptons before losses; it is the charge correlation of the two
\emph{primary} leptons that is of interest.

Since the primary leptons cannot be unambiguously identified from reconstructed objects, we exploit the compressed $H^\pm$--$N_1$ spectrum. The secondary leptons are soft in the charged scalar rest frame, and the two leading-$p_T$ leptons serve as primary lepton candidates, although the boost of the charged scalar and acceptance can lead to incorrect assignments. For this purpose we define a dedicated $N_\ell\geq4$ selection
consisting of $\mathcal{C}_0$, $N_b=0$, $H_T^\ell>300~\mathrm{GeV}$ and $E_T^{\rm miss}>250~\mathrm{GeV}$, \emph{without} the SFOS $Z$
veto. This avoids the charge dependent bias of the $Z$ veto, which preferentially rejects opposite-sign configurations in the simulated signal, particularly for BP3. This charge-correlation region is not the inclusive four-lepton discovery region in Sec.~\ref{subsec:4l_analysis}; its background level cannot be inferred from the latter's final cut flow.

We characterize the charges of the two leading selected leptons
using
\begin{equation}
f_c=\frac{N_c}{N_{++}+N_{--}+N_{\rm OS}},
\qquad c=++,--,\mathrm{OS},
\end{equation}
and the ratios
\begin{align}
R_{\rm SS/OS}&=\frac{N_{++}+N_{--}}{N_{\rm OS}},
\qquad
A_{\rm SS}=\frac{N_{++}-N_{--}}{N_{++}+N_{--}}.
\label{eq:majorana_observables}
\end{align}
The ideal values in Eq.~\eqref{eq:majorana_charge_ideal} are $f_{++}=f_{--}=1/4$, $f_{\rm OS}=1/2$,
$R_{\rm SS/OS}=1$ and $A_{\rm SS}=0$. The simulated
signal-only charge fractions for the individual heavy-singlet pair processes are reported in Tab.~\ref{tab:majorana_nominal}.

\begin{table}[tbh]
\renewcommand{\arraystretch}{1.25}
\setlength{\tabcolsep}{7.5pt}
	\centering
        \begin{tabular}{ccccccc}
		\hline
		BP & Process & $f_{++}$ & $f_{--}$ & $f_{\rm OS}$ &
		$R_{\rm SS/OS}$ & $A_{\rm SS}$ \\
		\hline
		\multirow{3}{*}{BP1} & $N_2N_2$ & 0.226 & 0.235 & 0.539 & 0.855 & $-0.019$ \\
		& $N_3N_3$ & 0.234 & 0.233 & 0.533 & 0.876 & $\phantom{-}0.004$ \\
		& $N_2N_3$ & 0.232 & 0.231 & 0.537 & 0.862 & $\phantom{-}0.003$ \\
		\hline
		\multirow{3}{*}{BP2} & $N_2N_2$ & 0.234 & 0.225 & 0.541 & 0.848 & $\phantom{-}0.020$ \\
		& $N_3N_3$ & 0.231 & 0.229 & 0.540 & 0.853 & $\phantom{-}0.005$ \\
		& $N_2N_3$ & 0.230 & 0.233 & 0.537 & 0.862 & $-0.005$ \\
		\hline
		\multirow{3}{*}{BP3} & $N_2N_2$ & 0.244 & 0.238 & 0.519 & 0.928 & $\phantom{-}0.013$ \\
		& $N_3N_3$ & 0.245 & 0.237 & 0.517 & 0.933 & $\phantom{-}0.017$ \\
		& $N_2N_3$ & 0.246 & 0.242 & 0.512 & 0.953 & $\phantom{-}0.008$ \\
		\hline
	\end{tabular}
	\caption{Signal-only reconstructed charge fractions for the individual heavy singlet pair channels in the dedicated $N_\ell\geq4$ region without an SFOS $Z$ veto. The two highest-$p_T$ leptons are used as primary lepton candidates. The displayed fractions and ratios are rounded independently.}
	\label{tab:majorana_nominal}
\end{table}

The selected Majorana signal has a same-sign fraction $f_{\rm SS}=f_{++}+f_{--}\simeq0.46$--$0.49$ and $|A_{\rm SS}|\lesssim0.02$, with $R_{\rm SS/OS}\simeq0.85$--$0.95$. The departures from the ideal values are consistent with migrations between primary and secondary leptons, detector acceptance and selection effects. The higher rates of $N_3N_3$ and $N_2N_3$ make these channels particularly promising for a charge-correlation measurement. However, the fractions in Tab.~\ref{tab:majorana_nominal} are signal predictions, not a significance for distinguishing the Majorana and Dirac hypotheses. Such a measurement requires the background yields and charge fractions in the dedicated no-$Z$ veto region, charge-misidentification effects, the combined signal composition and a corresponding Dirac simulation with identical reconstruction and selections.

\subsection{Discovery sensitivity and visible cross-section reach}
\label{sec:collider_reach}

Tab.~\ref{tab:collider_sensitivity} summarizes the final yields, Asimov significances and projected median $5\sigma$ visible-rate reach for the four selections. It uses the same statistical prescription in every region, as described in Sec.~\ref{subsec:event_simulation}. The $e\mu$ category is an alternative to the inclusive dilepton region, not an independent region for a combined statistical analysis. The trilepton and inclusive $\geq 4 \ell$ multiplicities are distinct categories.

\begin{table*}[tbh]
\centering
\renewcommand{\arraystretch}{1.25}
\setlength{\tabcolsep}{4.5pt}
\begin{adjustbox}{max width=\textwidth}
\begin{tabular}{l| c |c c| r r r |c}
\toprule
\multirow{2}{*}{Signal region} & \multirow{2}{*}{$B$} &
\multirow{2}{*}{BP} & \multirow{2}{*}{$S$} &
\multicolumn{3}{c|}{Asimov significance $Z_A$}
& $\sigma_{\rm vis}^{5\sigma}$ [fb] \\
\cmidrule(lr){5-7}
& & & & $\delta_B=0$ & $5\%$ & $10\%$ & $(0\%,\ 10\%)$ \\
\midrule
\multirow{3}{*}{Inclusive $2\ell$} & \multirow{3}{*}{$1.94\times10^5$}
& BP1 & $6.15\times10^6$ & 5652.3 & 150.3 & 75.2 & \multirow{3}{*}{$0.22,\ 11.4$} \\
& & BP2 & $5.88\times10^6$ & 5487.3 & 146.7 & 73.4 & \\
& & BP3 & $3.04\times10^6$ & 3484.6 & 101.5 & 50.8 & \\
\midrule
\multirow{3}{*}{$e\mu$} & \multirow{3}{*}{$4.32\times10^4$}
& BP1 & $3.11\times10^6$ & 4559.6 & 231.9 & 116.2 & \multirow{3}{*}{$0.10,\ 2.54$} \\
& & BP2 & $2.92\times10^6$ & 4386.3 & 224.6 & 112.5 & \\
& & BP3 & $1.50\times10^6$ & 2838.3 & 157.6 & 78.9 & \\
\midrule
\multirow{3}{*}{$3\ell$} & \multirow{3}{*}{$145.8$}
& BP1 & $9.65\times10^5$ & 3879.2 & 1594.2 & 1003.3 & \multirow{3}{*}{$6.4\times10^{-3},\ 1.1\times10^{-2}$} \\
& & BP2 & $8.77\times10^5$ & 3676.3 & 1519.9 & 956.6 & \\
& & BP3 & $3.72\times10^5$ & 2257.3 & 988.3 & 622.3 & \\
\midrule
\multirow{3}{*}{$\geq4\ell$} & \multirow{3}{*}{$3.01$}
& BP1 & $5.35\times10^5$ & 3444.0 & 2287.2 & 1943.3 & \multirow{3}{*}{$1.27\times10^{-3},\ 1.3\times10^{-3}$} \\
& & BP2 & $4.91\times10^5$ & 3286.6 & 2191.0 & 1861.7 & \\
& & BP3 & $1.90\times10^5$ & 1955.7 & 1362.7 & 1158.4 & \\
\bottomrule
\end{tabular}
\end{adjustbox}
\caption{Expected final signal ($S$) and total SM background ($B$)
yields and Asimov discovery significances at
$\sqrt{s}=10~\mathrm{TeV}$ and $\mathcal{L}=10~\mathrm{ab}^{-1}$,
assuming fractional background normalization uncertainties
$\delta_B=0$, $5\%$ and $10\%$. The last column gives the
visible cross-sections needed for median $5\sigma$ discovery for
$\delta_B=0$ and $10\%$, respectively. The statistics-only
$\geq4\ell$ reach is obtained from an exact Poisson calculation;
the nonzero-uncertainty reach is an Asimov estimate. The two dilepton selections overlap and are not combined. The tabulated event yields are rounded; the significance values
are retained from the original numerical analysis.}
\label{tab:collider_sensitivity}
\end{table*}

\paragraph*{Comparison of the benchmark sensitivities.}
The large benchmark signal yields imply very large formal $Z_A$ values in every category. In the statistics-only limit the inclusive dilepton category has the largest benchmark significance. Once background normalization uncertainties are included, the opposite-flavor region provides the stronger
dilepton sensitivity owing to its smaller background. For $\delta_B=10\%$, the trilepton and $\geq4\ell$ categories have the strongest projected benchmark significances despite smaller absolute signal yields, reflecting their favorable signal-to-background ratios. Even the smallest formal benchmark significance in the table is above $5\sigma$ by a wide margin. These numbers demonstrate the large nominal signal rates, but their quantitative interpretation depends on the background assumptions described above.

For illustration, scaling the tabulated signal and background rates linearly with luminosity and using a statistics-only exact Poisson counting calculation gives median $5\sigma$ discovery luminosities of order $10$--$100~\mathrm{pb}^{-1}$ across the benchmarks and selections. This idealized estimate is not a prediction of the luminosity required for an actual experimental
discovery, which also depends on detector and background validation.

\paragraph*{Reach beyond the benchmarks.}
The benchmark significances do not by themselves quantify the
reach for weaker Yukawa couplings. We therefore report
$\sigma_{\rm vis}^{5\sigma}$, the minimum post-selection signal
cross-section required for median $5\sigma$ discovery at the
assumed luminosity. In the statistics-only case the inclusive
dilepton and $e\mu$ regions require approximately $0.22$ and
$0.10~\mathrm{fb}$, respectively, whereas the trilepton
category reaches $6.4\times10^{-3}~\mathrm{fb}$.
For the $\geq4\ell$ region, $B=3.01$ implies a one-sided
$5\sigma$ Poisson threshold of $n_5=16$ observed events and
a median discovery signal of about $12.7$ events. Hence the
visible cross-section reach is $1.27\times10^{-3}~\mathrm{fb}$.
For $\delta_B=10\%$, the Asimov reaches are $11.4$,
$2.54$, $1.1\times10^{-2}$ and $1.3\times10^{-3}~\mathrm{fb}$
for the inclusive dilepton, $e\mu$, trilepton and $\geq4\ell$
regions, respectively. These estimates highlight the advantages
of higher lepton multiplicities for small visible signal rates.

For a particular production mode $a$ in region $r$,
$\sigma_{\rm vis}=\sigma_a\,\epsilon_{a,r}$, with the
efficiency including the relevant branching fractions and
selection as in Eq.~\eqref{eq:event_yield}. For example, the BP1
$N_3N_3$ baseline acceptance into the $\geq4\ell$ region is
$5.15\times10^5/(881\times10^4)\simeq0.058$.
Taking a comparable post-selection efficiency of order $5$--$6\%$
for illustrative purposes, the $\geq4\ell$ visible reach
corresponds to a production cross-section of order
$2\times10^{-2}~\mathrm{fb}$. At fixed BP1-like masses and
decay flavor structure, the scaling
$\sigma(N_3N_3)\propto|Y^\nu_{3\mu}|^4$ indicates sensitivity
to couplings of order $0.2$. This is only an indicative
translation: the final process-specific acceptance, branching
fractions, widths and kinematics must be reevaluated when
changing the Yukawa texture. A detector-level scan is needed to
establish the fraction of the cosmologically viable parameter
space that is within reach.

Taken together, the dilepton categories primarily probe charged scalar production, with an important contribution from heavy singlet processes, while the higher-multiplicity categories probe the charged cascades of the heavy singlets. The dedicated charge correlation analysis is complementary to discovery and motivates a subsequent comparison of Majorana and Dirac hypotheses. The collider observables thus provide information about the particle spectrum and muon-flavor couplings which, in conjunction with the remaining parameters that enter freeze-out, can help constrain the kination--radiation equality temperature.

%%%%%%%%%%%%%%%%%%%%%%%%%%%%%%%%%%%%%%%%%%%%%%%%%%%%%%%%%%%%%%%%%%%%%%%%%%%%%%%%%%%%%%%%%%%%
\section{Conclusion}
\label{sec:conclusion}

We have investigated thermal fermionic DM in the scotogenic model and its connection to high energy muon collider phenomenology when freeze-out takes place during an early kination-dominated epoch. For a compressed spectrum of $N_1$ and the inert scalars, the effective annihilation rate can be dominated by $s$-wave scalar-pair annihilations. Electroweak and Higgs portal processes provide a Yukawa independent contribution, while scalar annihilation into lepton pairs through singlet exchange can be highly efficient for small $\lambda_5$ and large $Y^\nu$. At fixed masses and Casas--Ibarra parameters, the latter rates scale approximately as $\lambda_5^{-2}$. The resulting DM abundance can be much smaller than the observed value in standard RD cosmology. Gauge and Higgs-portal annihilation alone can also lead to underabundance; the crossover mass is spectrum dependent and is approximately $355$~GeV for the exactly degenerate, pure-gauge example considered here.

Kination, characterized by $\rho_\phi\propto a^{-6}$, enhances the Hubble rate without modifying the particle physics cross-sections. Although residual annihilations continue after departure from equilibrium, the faster expansion can restore the observed thermal abundance. For the three illustrative spectra with $M_{N_1}\simeq260$--$481$~GeV, the equality temperatures $T_{\rm RH}=0.987$, $0.340$ and $0.273$~GeV yield the observed abundance, corresponding approximately to enhancements of $6$--$28$ relative to RD cosmology and $R_\Omega\simeq0.84$--$0.96$. These temperatures are comfortably above the BBN lower bound $T_{\rm RH}\gtrsim4$~MeV. The scan illustrates the correlation of the required equality temperature with the mass splittings, the scalar annihilation rates and the Yukawa scale $|Y^\nu|\propto|\lambda_5|^{-1/2}$: efficient thermal depletion tends to require a lower $T_{\rm RH}$. Crucially, an underabundant particle physics point can satisfy the relic density condition without suppressing the Yukawa interactions, if the required $T_{\rm RH}$ and all other constraints are satisfied.

The resulting large muon-flavor Yukawa couplings have direct consequences at a $10$~TeV muon collider. For the illustrative benchmarks, $|Y^\nu_{3\mu}|\simeq2$ enhances the charged scalar pair production cross-section from its electroweak value of about $0.3$~fb to $ \sim 861$~fb, while $N_3N_3$ production reaches $ \sim 881$~fb. Charged scalar decays and heavy singlet cascades yield complementary multilepton signatures with missing transverse momentum. Our detector-level analysis at $\mathcal{L}=10~\mathrm{ab}^{-1}$ finds that the opposite-flavor $e\mu$ selection improves the dilepton sensitivity in the presence of background normalization uncertainties. The trilepton and inclusive $\geq4\ell$ categories predominantly probe heavy-singlet pairs, with estimated post-selection SM yields of about $146$ and $3$ events, respectively. Under the simulation assumptions, all illustrative benchmarks are well above the median $5\sigma$ discovery threshold, even with a $10\%$ background normalization uncertainty. The smallest visible cross-section probed is about $1.3\times10^{-3}$~fb in the $\geq4\ell$ category; for a fixed BP1-like spectrum and selection efficiency, this corresponds to $|Y^\nu_{3\mu}|$ of order $0.2$. The same-sign fraction of the two leading leptons in that category is $46$--$49\%$ for the benchmarks, motivating a dedicated comparison with a Dirac-singlet hypothesis.

In conclusion, our results show that a non-standard pre-BBN expansion history can open regions of scotogenic parameter space with an otherwise underabundant thermal relic and enhanced Yukawa-mediated collider signals. Collider measurements of the spectrum and flavor couplings could help constrain the annihilation network and, within the assumed cosmology, the equality temperature. A dedicated detector-level scan, improved treatment of broad singlets and beam-induced backgrounds, and complementary probes of the Yukawa structure and primordial gravitational-wave spectrum would further clarify the connection between neutrino masses, DM and the early expansion history.

%%%%%%%%%%%%%%%%%%%%%%%%%%%%%%%%%%%%%%%%%%%%%%%%%%%%%%%%%%%%%%%%%%%%%%%%%%%%%%%

\acknowledgments{The work of S.M. is supported by KIAS Individual Grants (PG086002) at Korea Institute for Advanced Study. The work of AR is supported by Basic Science Research Program through the National Research Foundation of Korea (NRF) funded by the Ministry of Education through the Center for Quantum Spacetime (CQUeST) of Sogang University (RS-2020-NR049598) and by the Ministry of Science and ICT with grant number RS-2025-24523022. CS acknowledges the support received during her tenure at PRL, where part of this work was carried out. Research at PRL is funded by the Department of Space, Government of India. CS gratefully acknowledges the computational resources provided by the Param Vikram-1000 High Performance Computing Cluster at PRL. The later part of this work was carried out at IISc, and CS acknowledges the IISc Institute Postdoctoral Fellowship programme for financial support.}

\bibliographystyle{utphys}
\bibliography{bibitem.bib}

\providecommand{\href}[2]{#2}\begingroup\raggedright\begin{thebibliography}{100}

\bibitem{deSalas:2020pgw}
P.~F. de~Salas, D.~V. Forero, S.~Gariazzo, P.~Mart{\'\i}nez-Mirav{\'e},
  O.~Mena, C.~A. Ternes, M.~T{\'o}rtola, and J.~W.~F. Valle, ``{2020 global
  reassessment of the neutrino oscillation picture},''
  \href{http://dx.doi.org/10.1007/JHEP02(2021)071}{{\em JHEP} {\bfseries 02}
  (2021) 071}, \href{http://arxiv.org/abs/2006.11237}{{\ttfamily
  arXiv:2006.11237 [hep-ph]}}.

\bibitem{Esteban:2020cvm}
I.~Esteban, M.~C. Gonzalez-Garcia, M.~Maltoni, T.~Schwetz, and A.~Zhou, ``{The
  fate of hints: updated global analysis of three-flavor neutrino
  oscillations},'' \href{http://dx.doi.org/10.1007/JHEP09(2020)178}{{\em JHEP}
  {\bfseries 09} (2020) 178}, \href{http://arxiv.org/abs/2007.14792}{{\ttfamily
  arXiv:2007.14792 [hep-ph]}}.

\bibitem{Capozzi:2021fjo}
F.~Capozzi, E.~Di~Valentino, E.~Lisi, A.~Marrone, A.~Melchiorri, and
  A.~Palazzo, ``{Unfinished fabric of the three neutrino paradigm},''
  \href{http://dx.doi.org/10.1103/PhysRevD.104.083031}{{\em Phys. Rev. D}
  {\bfseries 104} no.~8, (2021) 083031},
  \href{http://arxiv.org/abs/2107.00532}{{\ttfamily arXiv:2107.00532
  [hep-ph]}}.

\bibitem{Planck:2018vyg}
{\bfseries Planck} Collaboration, N.~Aghanim {\em et~al.}, ``{Planck 2018
  results. VI. Cosmological parameters},''
  \href{http://dx.doi.org/10.1051/0004-6361/201833910}{{\em Astron. Astrophys.}
  {\bfseries 641} (2020) A6}, \href{http://arxiv.org/abs/1807.06209}{{\ttfamily
  arXiv:1807.06209 [astro-ph.CO]}}. [Erratum: Astron.Astrophys. 652, C4
  (2021)].

\bibitem{Ma:2006km}
E.~Ma, ``{Verifiable radiative seesaw mechanism of neutrino mass and dark
  matter},'' \href{http://dx.doi.org/10.1103/PhysRevD.73.077301}{{\em Phys.
  Rev. D} {\bfseries 73} (2006) 077301},
  \href{http://arxiv.org/abs/hep-ph/0601225}{{\ttfamily arXiv:hep-ph/0601225}}.

\bibitem{Tao:1996vb}
Z.-j. Tao, ``{Radiative seesaw mechanism at weak scale},''
  \href{http://dx.doi.org/10.1103/PhysRevD.54.5693}{{\em Phys. Rev. D}
  {\bfseries 54} (1996) 5693--5697},
  \href{http://arxiv.org/abs/hep-ph/9603309}{{\ttfamily arXiv:hep-ph/9603309}}.

\bibitem{AristizabalSierra:2008cnr}
D.~Aristizabal~Sierra, J.~Kubo, D.~Restrepo, D.~Suematsu, and O.~Zapata,
  ``{Radiative seesaw: Warm dark matter, collider and lepton flavour violating
  signals},'' \href{http://dx.doi.org/10.1103/PhysRevD.79.013011}{{\em Phys.
  Rev. D} {\bfseries 79} (2009) 013011},
  \href{http://arxiv.org/abs/0808.3340}{{\ttfamily arXiv:0808.3340 [hep-ph]}}.

\bibitem{Ahriche:2018ger}
A.~Ahriche, A.~Arhrib, A.~Jueid, S.~Nasri, and A.~de~La~Puente, ``{Mono-Higgs
  Signature in the Scotogenic Model with Majorana Dark Matter},''
  \href{http://dx.doi.org/10.1103/PhysRevD.101.035038}{{\em Phys. Rev. D}
  {\bfseries 101} no.~3, (2020) 035038},
  \href{http://arxiv.org/abs/1811.00490}{{\ttfamily arXiv:1811.00490
  [hep-ph]}}.

\bibitem{Vicente:2014wga}
A.~Vicente and C.~E. Yaguna, ``{Probing the scotogenic model with lepton flavor
  violating processes},'' \href{http://dx.doi.org/10.1007/JHEP02(2015)144}{{\em
  JHEP} {\bfseries 02} (2015) 144},
  \href{http://arxiv.org/abs/1412.2545}{{\ttfamily arXiv:1412.2545 [hep-ph]}}.

\bibitem{Chun:2023vbh}
E.~J. Chun, A.~Roy, S.~Mandal, and M.~Mitra, ``{Fermionic dark matter in
  Dynamical Scotogenic Model},''
  \href{http://dx.doi.org/10.1007/JHEP08(2023)130}{{\em JHEP} {\bfseries 08}
  (2023) 130}, \href{http://arxiv.org/abs/2303.02681}{{\ttfamily
  arXiv:2303.02681 [hep-ph]}}.

\bibitem{Roy:2025moo}
A.~Roy and R.~Sahu, ``{Scrutinizing fermionic Dark Matter in scotogenic model
  with low reheating temperature},''
  \href{http://dx.doi.org/10.1088/1475-7516/2026/03/014}{{\em JCAP} {\bfseries
  03} (2026) 014}, \href{http://arxiv.org/abs/2508.14726}{{\ttfamily
  arXiv:2508.14726 [hep-ph]}}.

\bibitem{Avnish:2023zbl}
Avnish and K.~Ghosh, ``{Radiative neutrino mass with electroweak scale Majorana
  dark matter in the Scotogenic model},''
  \href{http://dx.doi.org/10.1016/j.nuclphysb.2024.116524}{{\em Nucl. Phys. B}
  {\bfseries 1002} (2024) 116524},
  \href{http://arxiv.org/abs/2302.03634}{{\ttfamily arXiv:2302.03634
  [hep-ph]}}.

\bibitem{Lindner:2016kqk}
M.~Lindner, M.~Platscher, C.~E. Yaguna, and A.~Merle, ``{Fermionic WIMPs and
  vacuum stability in the scotogenic model},''
  \href{http://dx.doi.org/10.1103/PhysRevD.94.115027}{{\em Phys. Rev. D}
  {\bfseries 94} no.~11, (2016) 115027},
  \href{http://arxiv.org/abs/1608.00577}{{\ttfamily arXiv:1608.00577
  [hep-ph]}}.

\bibitem{Klasen:2013jpa}
M.~Klasen, C.~E. Yaguna, J.~D. Ruiz-Alvarez, D.~Restrepo, and O.~Zapata,
  ``{Scalar dark matter and fermion coannihilations in the radiative seesaw
  model},'' \href{http://dx.doi.org/10.1088/1475-7516/2013/04/044}{{\em JCAP}
  {\bfseries 04} (2013) 044}, \href{http://arxiv.org/abs/1302.5298}{{\ttfamily
  arXiv:1302.5298 [hep-ph]}}.

\bibitem{Baumholzer:2019twf}
S.~Baumholzer, V.~Brdar, P.~Schwaller, and A.~Segner, ``{Shining Light on the
  Scotogenic Model: Interplay of Colliders and Cosmology},''
  \href{http://dx.doi.org/10.1007/JHEP09(2020)136}{{\em JHEP} {\bfseries 09}
  (2020) 136}, \href{http://arxiv.org/abs/1912.08215}{{\ttfamily
  arXiv:1912.08215 [hep-ph]}}.

\bibitem{Garny:2017rxs}
M.~Garny, J.~Heisig, B.~L{\"u}lf, and S.~Vogl, ``{Coannihilation without
  chemical equilibrium},''
  \href{http://dx.doi.org/10.1103/PhysRevD.96.103521}{{\em Phys. Rev. D}
  {\bfseries 96} no.~10, (2017) 103521},
  \href{http://arxiv.org/abs/1705.09292}{{\ttfamily arXiv:1705.09292
  [hep-ph]}}.

\bibitem{DAgnolo:2017dbv}
R.~T. D'Agnolo, D.~Pappadopulo, and J.~T. Ruderman, ``{Fourth Exception in the
  Calculation of Relic Abundances},''
  \href{http://dx.doi.org/10.1103/PhysRevLett.119.061102}{{\em Phys. Rev.
  Lett.} {\bfseries 119} no.~6, (2017) 061102},
  \href{http://arxiv.org/abs/1705.08450}{{\ttfamily arXiv:1705.08450
  [hep-ph]}}.

\bibitem{Heeck:2022rep}
J.~Heeck, J.~Heisig, and A.~Thapa, ``{Dark matter and radiative neutrino masses
  in conversion-driven scotogenesis},''
  \href{http://dx.doi.org/10.1103/PhysRevD.107.015028}{{\em Phys. Rev. D}
  {\bfseries 107} no.~1, (2023) 015028},
  \href{http://arxiv.org/abs/2211.13013}{{\ttfamily arXiv:2211.13013
  [hep-ph]}}.

\bibitem{Sahoo:2026xlh}
S.~K. Sahoo, N.~Sahu, and V.~S. Thounaojam, ``{Anatomy of RHN DM relic in the
  vanilla scotogenic neutrino mass model},''
  \href{http://dx.doi.org/10.1088/1475-7516/2026/11/004}{{\em JCAP} {\bfseries
  11} (2026) 004}, \href{http://arxiv.org/abs/2601.00436}{{\ttfamily
  arXiv:2601.00436 [hep-ph]}}.

\bibitem{Molinaro:2014lfa}
E.~Molinaro, C.~E. Yaguna, and O.~Zapata, ``{FIMP realization of the scotogenic
  model},'' \href{http://dx.doi.org/10.1088/1475-7516/2014/07/015}{{\em JCAP}
  {\bfseries 07} (2014) 015}, \href{http://arxiv.org/abs/1405.1259}{{\ttfamily
  arXiv:1405.1259 [hep-ph]}}.

\bibitem{Hessler:2016kwm}
A.~G. Hessler, A.~Ibarra, E.~Molinaro, and S.~Vogl, ``{Probing the scotogenic
  FIMP at the LHC},'' \href{http://dx.doi.org/10.1007/JHEP01(2017)100}{{\em
  JHEP} {\bfseries 01} (2017) 100},
  \href{http://arxiv.org/abs/1611.09540}{{\ttfamily arXiv:1611.09540
  [hep-ph]}}.

\bibitem{Longas:2026yxq}
R.~Longas, A.~Rivera, and D.~Suarez, ``{FIMP dark matter in the scotogenic
  model at low-reheating temperatures},''
  \href{http://arxiv.org/abs/2609.21196}{{\ttfamily arXiv:2609.21196
  [hep-ph]}}.

\bibitem{Belanger:2026tpt}
G.~B{\'e}langer and A.~Roy, ``{SuperWIMPs in the Kination Era: Imprints on
  $N_{\rm eff}$ and CMB Spectral Distortions},''
  \href{http://arxiv.org/abs/2611.12148}{{\ttfamily arXiv:2611.12148
  [hep-ph]}}.

\bibitem{Allahverdi:2020bys}
R.~Allahverdi {\em et~al.}, ``{The First Three Seconds: a Review of Possible
  Expansion Histories of the Early Universe},''
  \href{http://dx.doi.org/10.21105/astro.2006.16182}{{\em Open J. Astrophys.}
  {\bfseries 4} (2021) astro.2006.16182},
  \href{http://arxiv.org/abs/2006.16182}{{\ttfamily arXiv:2006.16182
  [astro-ph.CO]}}.

\bibitem{Spokoiny:1993kt}
B.~Spokoiny, ``{Deflationary universe scenario},''
  \href{http://dx.doi.org/10.1016/0370-2693(93)90155-B}{{\em Phys. Lett. B}
  {\bfseries 315} (1993) 40--45},
  \href{http://arxiv.org/abs/gr-qc/9306008}{{\ttfamily arXiv:gr-qc/9306008}}.

\bibitem{Joyce:1996cp}
M.~Joyce, ``{Electroweak Baryogenesis and the Expansion Rate of the
  Universe},'' \href{http://dx.doi.org/10.1103/PhysRevD.55.1875}{{\em Phys.
  Rev. D} {\bfseries 55} (1997) 1875--1878},
  \href{http://arxiv.org/abs/hep-ph/9606223}{{\ttfamily arXiv:hep-ph/9606223}}.

\bibitem{Peebles:1998qn}
P.~J.~E. Peebles and A.~Vilenkin, ``{Quintessential inflation},''
  \href{http://dx.doi.org/10.1103/PhysRevD.59.063505}{{\em Phys. Rev. D}
  {\bfseries 59} (1999) 063505},
  \href{http://arxiv.org/abs/astro-ph/9810509}{{\ttfamily
  arXiv:astro-ph/9810509}}.

\bibitem{Kamionkowski:1990ni}
M.~Kamionkowski and M.~S. Turner, ``{Thermal Relics: Do We Know Their
  Abundances?},'' \href{http://dx.doi.org/10.1103/PhysRevD.42.3310}{{\em Phys.
  Rev. D} {\bfseries 42} (1990) 3310--3320}.

\bibitem{Pallis:2005hm}
C.~Pallis, ``{Quintessential kination and cold dark matter abundance},''
  \href{http://dx.doi.org/10.1088/1475-7516/2005/10/015}{{\em JCAP} {\bfseries
  10} (2005) 015}, \href{http://arxiv.org/abs/hep-ph/0503080}{{\ttfamily
  arXiv:hep-ph/0503080}}.

\bibitem{Arbey:2008kv}
A.~Arbey and F.~Mahmoudi, ``{SUSY constraints from relic density: High
  sensitivity to pre-BBN expansion rate},''
  \href{http://dx.doi.org/10.1016/j.physletb.2008.09.032}{{\em Phys. Lett. B}
  {\bfseries 669} (2008) 46--51},
  \href{http://arxiv.org/abs/0803.0741}{{\ttfamily arXiv:0803.0741 [hep-ph]}}.

\bibitem{Visinelli:2017qga}
L.~Visinelli, ``{(Non-)thermal production of WIMPs during kination},''
  \href{http://dx.doi.org/10.3390/sym10110546}{{\em Symmetry} {\bfseries 10}
  no.~11, (2018) 546}, \href{http://arxiv.org/abs/1710.11006}{{\ttfamily
  arXiv:1710.11006 [astro-ph.CO]}}.

\bibitem{Salati:2002md}
P.~Salati, ``{Quintessence and the relic density of neutralinos},''
  \href{http://dx.doi.org/10.1016/j.physletb.2003.07.073}{{\em Phys. Lett. B}
  {\bfseries 571} (2003) 121--131},
  \href{http://arxiv.org/abs/astro-ph/0207396}{{\ttfamily
  arXiv:astro-ph/0207396}}.

\bibitem{Delahaye:2019omf}
J.~P. Delahaye, M.~Diemoz, K.~Long, B.~Mansouli{\'e}, N.~Pastrone, L.~Rivkin,
  D.~Schulte, A.~Skrinsky, and A.~Wulzer, ``{Muon Colliders},''
  \href{http://arxiv.org/abs/1901.06150}{{\ttfamily arXiv:1901.06150
  [physics.acc-ph]}}.

\bibitem{Li:2023tbx}
P.~Li, Z.~Liu, and K.-F. Lyu, ``{Heavy neutral leptons at muon colliders},''
  \href{http://dx.doi.org/10.1007/JHEP03(2023)231}{{\em JHEP} {\bfseries 03}
  (2023) 231}, \href{http://arxiv.org/abs/2301.07117}{{\ttfamily
  arXiv:2301.07117 [hep-ph]}}.

\bibitem{InternationalMuonCollider:2025sys}
{\bfseries International Muon Collider} Collaboration, C.~Accettura {\em
  et~al.}, ``{The Muon Collider},''
  \href{http://arxiv.org/abs/2504.21417}{{\ttfamily arXiv:2504.21417
  [physics.acc-ph]}}.

\bibitem{Stratakis:2025ofm}
D.~Stratakis, ``{Essay: A Path for the Construction of a Muon Collider},''
  \href{http://dx.doi.org/10.1103/PhysRevLett.134.160001}{{\em Phys. Rev.
  Lett.} {\bfseries 134} no.~16, (2025) 160001},
  \href{http://arxiv.org/abs/2504.10295}{{\ttfamily arXiv:2504.10295
  [hep-ex]}}.

\bibitem{AlAli:2021let}
H.~Al~Ali {\em et~al.}, ``{The muon Smasher{\textquoteright}s guide},''
  \href{http://dx.doi.org/10.1088/1361-6633/ac6678}{{\em Rept. Prog. Phys.}
  {\bfseries 85} no.~8, (2022) 084201},
  \href{http://arxiv.org/abs/2103.14043}{{\ttfamily arXiv:2103.14043
  [hep-ph]}}.

\bibitem{Aime:2022flm}
C.~Aime {\em et~al.}, ``{Muon Collider Physics Summary},''
  \href{http://arxiv.org/abs/2203.07256}{{\ttfamily arXiv:2203.07256
  [hep-ph]}}.

\bibitem{Han:2020uak}
T.~Han, Z.~Liu, L.-T. Wang, and X.~Wang, ``{WIMPs at High Energy Muon
  Colliders},'' \href{http://dx.doi.org/10.1103/PhysRevD.103.075004}{{\em Phys.
  Rev. D} {\bfseries 103} no.~7, (2021) 075004},
  \href{http://arxiv.org/abs/2009.11287}{{\ttfamily arXiv:2009.11287
  [hep-ph]}}.

\bibitem{Mondal:2026gil}
N.~Mondal, D.~Pradhan, A.~Sarkar, B.~Bhattacherjee, and S.~Bhattacharya,
  ``{Vanilla Scotogenic Model at the future Muon Collider},''
  \href{http://arxiv.org/abs/2609.17530}{{\ttfamily arXiv:2609.17530
  [hep-ph]}}.

\bibitem{Casas:2001sr}
J.~A. Casas and A.~Ibarra, ``{Oscillating neutrinos and $\mu \to e, \gamma$},''
  \href{http://dx.doi.org/10.1016/S0550-3213(01)00475-8}{{\em Nucl. Phys. B}
  {\bfseries 618} (2001) 171--204},
  \href{http://arxiv.org/abs/hep-ph/0103065}{{\ttfamily arXiv:hep-ph/0103065}}.

\bibitem{Toma:2013zsa}
T.~Toma and A.~Vicente, ``{Lepton Flavor Violation in the Scotogenic Model},''
  \href{http://dx.doi.org/10.1007/JHEP01(2014)160}{{\em JHEP} {\bfseries 01}
  (2014) 160}, \href{http://arxiv.org/abs/1312.2840}{{\ttfamily arXiv:1312.2840
  [hep-ph]}}.

\bibitem{Barbieri:2006dq}
R.~Barbieri, L.~J. Hall, and V.~S. Rychkov, ``{Improved naturalness with a
  heavy Higgs: An Alternative road to LHC physics},''
  \href{http://dx.doi.org/10.1103/PhysRevD.74.015007}{{\em Phys. Rev. D}
  {\bfseries 74} (2006) 015007},
  \href{http://arxiv.org/abs/hep-ph/0603188}{{\ttfamily arXiv:hep-ph/0603188}}.

\bibitem{Cao:2007rm}
Q.-H. Cao, E.~Ma, and G.~Rajasekaran, ``{Observing the Dark Scalar Doublet and
  its Impact on the Standard-Model Higgs Boson at Colliders},''
  \href{http://dx.doi.org/10.1103/PhysRevD.76.095011}{{\em Phys. Rev. D}
  {\bfseries 76} (2007) 095011},
  \href{http://arxiv.org/abs/0708.2939}{{\ttfamily arXiv:0708.2939 [hep-ph]}}.

\bibitem{Pierce:2007ut}
A.~Pierce and J.~Thaler, ``{Natural Dark Matter from an Unnatural Higgs Boson
  and New Colored Particles at the TeV Scale},''
  \href{http://dx.doi.org/10.1088/1126-6708/2007/08/026}{{\em JHEP} {\bfseries
  08} (2007) 026}, \href{http://arxiv.org/abs/hep-ph/0703056}{{\ttfamily
  arXiv:hep-ph/0703056}}.

\bibitem{LEP:2000pgt}
{\bfseries LEP, ALEPH, DELPHI, L3, OPAL, Line Shape Sub-Group of the LEP
  Electroweak Working Group} Collaboration, ``{Combination procedure for the
  precise determination of Z boson parameters from results of the LEP
  experiments},'' \href{http://arxiv.org/abs/hep-ex/0101027}{{\ttfamily
  arXiv:hep-ex/0101027}}.

\bibitem{Lundstrom:2008ai}
E.~Lundstrom, M.~Gustafsson, and J.~Edsjo, ``{The Inert Doublet Model and LEP
  II Limits},'' \href{http://dx.doi.org/10.1103/PhysRevD.79.035013}{{\em Phys.
  Rev. D} {\bfseries 79} (2009) 035013},
  \href{http://arxiv.org/abs/0810.3924}{{\ttfamily arXiv:0810.3924 [hep-ph]}}.

\bibitem{Arcadi:2019lka}
G.~Arcadi, A.~Djouadi, and M.~Raidal, ``{Dark Matter through the Higgs
  portal},'' \href{http://dx.doi.org/10.1016/j.physrep.2019.11.003}{{\em Phys.
  Rept.} {\bfseries 842} (2020) 1--180},
  \href{http://arxiv.org/abs/1903.03616}{{\ttfamily arXiv:1903.03616
  [hep-ph]}}.

\bibitem{Ahriche:2017iar}
A.~Ahriche, A.~Jueid, and S.~Nasri, ``{Radiative neutrino mass and Majorana
  dark matter within an inert Higgs doublet model},''
  \href{http://dx.doi.org/10.1103/PhysRevD.97.095012}{{\em Phys. Rev. D}
  {\bfseries 97} no.~9, (2018) 095012},
  \href{http://arxiv.org/abs/1710.03824}{{\ttfamily arXiv:1710.03824
  [hep-ph]}}.

\bibitem{ALEPH:2005ab}
{\bfseries ALEPH, DELPHI, L3, OPAL, SLD, LEP Electroweak Working Group, SLD
  Electroweak Group, SLD Heavy Flavour Group} Collaboration, S.~Schael {\em
  et~al.}, ``{Precision electroweak measurements on the $Z$ resonance},''
  \href{http://dx.doi.org/10.1016/j.physrep.2005.12.006}{{\em Phys. Rept.}
  {\bfseries 427} (2006) 257--454},
  \href{http://arxiv.org/abs/hep-ex/0509008}{{\ttfamily arXiv:hep-ex/0509008}}.

\bibitem{Belyaev:2016lok}
A.~Belyaev, G.~Cacciapaglia, I.~P. Ivanov, F.~Rojas-Abatte, and M.~Thomas,
  ``{Anatomy of the Inert Two Higgs Doublet Model in the light of the LHC and
  non-LHC Dark Matter Searches},''
  \href{http://dx.doi.org/10.1103/PhysRevD.97.035011}{{\em Phys. Rev. D}
  {\bfseries 97} no.~3, (2018) 035011},
  \href{http://arxiv.org/abs/1612.00511}{{\ttfamily arXiv:1612.00511
  [hep-ph]}}.

\bibitem{Lu:2022bgw}
C.-T. Lu, L.~Wu, Y.~Wu, and B.~Zhu, ``{Electroweak precision fit and new
  physics in light of the W boson mass},''
  \href{http://dx.doi.org/10.1103/PhysRevD.106.035034}{{\em Phys. Rev. D}
  {\bfseries 106} no.~3, (2022) 035034},
  \href{http://arxiv.org/abs/2204.03796}{{\ttfamily arXiv:2204.03796
  [hep-ph]}}.

\bibitem{MEGII:2025gzr}
{\bfseries MEG II} Collaboration, K.~Afanaciev {\em et~al.}, ``{New limit on
  the ${\mu ^+ \rightarrow e^+ \gamma }$ decay with the MEG II experiment},''
  \href{http://dx.doi.org/10.1140/epjc/s10052-025-14906-3}{{\em Eur. Phys. J.
  C} {\bfseries 85} no.~10, (2025) 1177},
  \href{http://arxiv.org/abs/2504.15711}{{\ttfamily arXiv:2504.15711
  [hep-ex]}}. [Erratum: Eur.Phys.J.C 85, 1317 (2025)].

\bibitem{BaBar:2009hkt}
{\bfseries BaBar} Collaboration, B.~Aubert {\em et~al.}, ``{Searches for Lepton
  Flavor Violation in the Decays $\tau^\pm \to e^\pm \gamma$ and $\tau^\pm \to
  \mu^\pm \gamma$},''
  \href{http://dx.doi.org/10.1103/PhysRevLett.104.021802}{{\em Phys. Rev.
  Lett.} {\bfseries 104} (2010) 021802},
  \href{http://arxiv.org/abs/0908.2381}{{\ttfamily arXiv:0908.2381 [hep-ex]}}.

\bibitem{Belle:2021ysv}
{\bfseries Belle} Collaboration, A.~Abdesselam {\em et~al.}, ``{Search for
  lepton-flavor-violating tau-lepton decays to $\ell\gamma$ at Belle},''
  \href{http://dx.doi.org/10.1007/JHEP10(2021)019}{{\em JHEP} {\bfseries 10}
  (2021) 19}, \href{http://arxiv.org/abs/2103.12994}{{\ttfamily
  arXiv:2103.12994 [hep-ex]}}.

\bibitem{SINDRUM:1987nra}
{\bfseries SINDRUM} Collaboration, U.~Bellgardt {\em et~al.}, ``{Search for the
  Decay $\mu^+ \to e^+ e^+ e^-$},''
  \href{http://dx.doi.org/10.1016/0550-3213(88)90462-2}{{\em Nucl. Phys. B}
  {\bfseries 299} (1988) 1--6}.

\bibitem{Arhrib:2012ia}
A.~Arhrib, R.~Benbrik, and N.~Gaur, ``{$H\to \gamma \gamma$ in Inert Higgs
  Doublet Model},'' \href{http://dx.doi.org/10.1103/PhysRevD.85.095021}{{\em
  Phys. Rev. D} {\bfseries 85} (2012) 095021},
  \href{http://arxiv.org/abs/1201.2644}{{\ttfamily arXiv:1201.2644 [hep-ph]}}.

\bibitem{ATLAS:2022tnm}
{\bfseries ATLAS} Collaboration, G.~Aad {\em et~al.}, ``{Measurement of the
  properties of Higgs boson production at $\sqrt{s} = 13$ TeV in the
  $H\to\gamma\gamma$ channel using $139$ fb$^{-1}$ of $pp$ collision data with
  the ATLAS experiment},''
  \href{http://dx.doi.org/10.1007/JHEP07(2023)088}{{\em JHEP} {\bfseries 07}
  (2023) 088}, \href{http://arxiv.org/abs/2207.00348}{{\ttfamily
  arXiv:2207.00348 [hep-ex]}}.

\bibitem{CMS:2021kom}
{\bfseries CMS} Collaboration, A.~M. Sirunyan {\em et~al.}, ``{Measurements of
  Higgs boson production cross sections and couplings in the diphoton decay
  channel at $ \sqrt{\mathrm{s}} $ = 13 TeV},''
  \href{http://dx.doi.org/10.1007/JHEP07(2021)027}{{\em JHEP} {\bfseries 07}
  (2021) 027}, \href{http://arxiv.org/abs/2103.06956}{{\ttfamily
  arXiv:2103.06956 [hep-ex]}}.

\bibitem{Kraml:2019sis}
S.~Kraml, T.~Q. Loc, D.~T. Nhung, and L.~D. Ninh, ``{Constraining new physics
  from Higgs measurements with Lilith: update to LHC Run 2 results},''
  \href{http://dx.doi.org/10.21468/SciPostPhys.7.4.052}{{\em SciPost Phys.}
  {\bfseries 7} no.~4, (2019) 052},
  \href{http://arxiv.org/abs/1908.03952}{{\ttfamily arXiv:1908.03952
  [hep-ph]}}.

\bibitem{Belanger:2024wca}
G.~B{\'e}langer, J.~Dutta, R.~M. Godbole, S.~Kraml, M.~Mitra, R.~Padhan, and
  A.~Roy, ``{Revisiting the decoupling limit of the Georgi-Machacek model with
  a scalar singlet},'' \href{http://dx.doi.org/10.1007/JHEP10(2024)058}{{\em
  JHEP} {\bfseries 10} (2024) 058},
  \href{http://arxiv.org/abs/2405.18332}{{\ttfamily arXiv:2405.18332
  [hep-ph]}}.

\bibitem{ATLAS:2021kxv}
{\bfseries ATLAS} Collaboration, G.~Aad {\em et~al.}, ``{Search for new
  phenomena in events with an energetic jet and missing transverse momentum in
  $pp$ collisions at $\sqrt {s}$ =13 TeV with the ATLAS detector},''
  \href{http://dx.doi.org/10.1103/PhysRevD.103.112006}{{\em Phys. Rev. D}
  {\bfseries 103} no.~11, (2021) 112006},
  \href{http://arxiv.org/abs/2102.10874}{{\ttfamily arXiv:2102.10874
  [hep-ex]}}.

\bibitem{CMS:2021far}
{\bfseries CMS} Collaboration, A.~Tumasyan {\em et~al.}, ``{Search for new
  particles in events with energetic jets and large missing transverse momentum
  in proton-proton collisions at $ \sqrt{s} $ = 13 TeV},''
  \href{http://dx.doi.org/10.1007/JHEP11(2021)153}{{\em JHEP} {\bfseries 11}
  (2021) 153}, \href{http://arxiv.org/abs/2107.13021}{{\ttfamily
  arXiv:2107.13021 [hep-ex]}}.

\bibitem{ATLAS:2017mjy}
{\bfseries ATLAS} Collaboration, M.~Aaboud {\em et~al.}, ``{Search for squarks
  and gluinos in final states with jets and missing transverse momentum using
  36 fb$^{-1}$ of $\sqrt{s}=13$ TeV pp collision data with the ATLAS
  detector},'' \href{http://dx.doi.org/10.1103/PhysRevD.97.112001}{{\em Phys.
  Rev. D} {\bfseries 97} no.~11, (2018) 112001},
  \href{http://arxiv.org/abs/1712.02332}{{\ttfamily arXiv:1712.02332
  [hep-ex]}}.

\bibitem{ATLAS:2019lng}
{\bfseries ATLAS} Collaboration, G.~Aad {\em et~al.}, ``{Searches for
  electroweak production of supersymmetric particles with compressed mass
  spectra in $\sqrt{s}=$ 13 TeV $pp$ collisions with the ATLAS detector},''
  \href{http://dx.doi.org/10.1103/PhysRevD.101.052005}{{\em Phys. Rev. D}
  {\bfseries 101} no.~5, (2020) 052005},
  \href{http://arxiv.org/abs/1911.12606}{{\ttfamily arXiv:1911.12606
  [hep-ex]}}.

\bibitem{CMS:2021edw}
{\bfseries CMS} Collaboration, A.~Tumasyan {\em et~al.}, ``{Search for
  supersymmetry in final states with two or three soft leptons and missing
  transverse momentum in proton-proton collisions at $ \sqrt{s} $ = 13 TeV},''
  \href{http://dx.doi.org/10.1007/JHEP04(2022)091}{{\em JHEP} {\bfseries 04}
  (2022) 091}, \href{http://arxiv.org/abs/2111.06296}{{\ttfamily
  arXiv:2111.06296 [hep-ex]}}.

\bibitem{CMS:2025ttk}
{\bfseries CMS} Collaboration, V.~Chekhovsky {\em et~al.}, ``{General search
  for supersymmetric particles in scenarios with compressed mass spectra using
  proton-proton collisions at s=13{\,}{\,}TeV},''
  \href{http://dx.doi.org/10.1103/b26z-zmpy}{{\em Phys. Rev. D} {\bfseries 112}
  no.~11, (2025) 112023}, \href{http://arxiv.org/abs/2508.13900}{{\ttfamily
  arXiv:2508.13900 [hep-ex]}}.

\bibitem{ATLAS:2017oal}
{\bfseries ATLAS} Collaboration, M.~Aaboud {\em et~al.}, ``{Search for
  long-lived charginos based on a disappearing-track signature in pp collisions
  at $ \sqrt{s}=13 $ TeV with the ATLAS detector},''
  \href{http://dx.doi.org/10.1007/JHEP06(2018)022}{{\em JHEP} {\bfseries 06}
  (2018) 022}, \href{http://arxiv.org/abs/1712.02118}{{\ttfamily
  arXiv:1712.02118 [hep-ex]}}.

\bibitem{ATLAS:2022rme}
{\bfseries ATLAS} Collaboration, G.~Aad {\em et~al.}, ``{Search for long-lived
  charginos based on a disappearing-track signature using 136 fb$^{-1}$ of pp
  collisions at $\sqrt{s}$~=~13~TeV with the ATLAS detector},''
  \href{http://dx.doi.org/10.1140/epjc/s10052-022-10489-5}{{\em Eur. Phys. J.
  C} {\bfseries 82} no.~7, (2022) 606},
  \href{http://arxiv.org/abs/2201.02472}{{\ttfamily arXiv:2201.02472
  [hep-ex]}}.

\bibitem{CMS:2020atg}
{\bfseries CMS} Collaboration, A.~M. Sirunyan {\em et~al.}, ``{Search for
  disappearing tracks in proton-proton collisions at $\sqrt{s} =$ 13 TeV},''
  \href{http://dx.doi.org/10.1016/j.physletb.2020.135502}{{\em Phys. Lett. B}
  {\bfseries 806} (2020) 135502},
  \href{http://arxiv.org/abs/2004.05153}{{\ttfamily arXiv:2004.05153
  [hep-ex]}}.

\bibitem{ATLAS:2019gqq}
{\bfseries ATLAS} Collaboration, M.~Aaboud {\em et~al.}, ``{Search for heavy
  charged long-lived particles in the ATLAS detector in 36.1 fb$^{-1}$ of
  proton-proton collision data at $\sqrt{s} = 13$ TeV},''
  \href{http://dx.doi.org/10.1103/PhysRevD.99.092007}{{\em Phys. Rev. D}
  {\bfseries 99} no.~9, (2019) 092007},
  \href{http://arxiv.org/abs/1902.01636}{{\ttfamily arXiv:1902.01636
  [hep-ex]}}.

\bibitem{CMS:2015lsu}
{\bfseries CMS} Collaboration, V.~Khachatryan {\em et~al.}, ``{Constraints on
  the pMSSM, AMSB model and on other models from the search for long-lived
  charged particles in proton-proton collisions at sqrt(s) = 8 TeV},''
  \href{http://dx.doi.org/10.1140/epjc/s10052-015-3533-3}{{\em Eur. Phys. J. C}
  {\bfseries 75} no.~7, (2015) 325},
  \href{http://arxiv.org/abs/1502.02522}{{\ttfamily arXiv:1502.02522
  [hep-ex]}}.

\bibitem{Altakach:2024jwk}
M.~M. Altakach, S.~Kraml, A.~Lessa, S.~Narasimha, T.~Pascal, C.~Ramos,
  Y.~Villamizar, and W.~Waltenberger, ``{SModelS v3: going beyond $ \mathcal{Z}
  _{2}$ topologies},'' \href{http://dx.doi.org/10.1007/JHEP11(2024)074}{{\em
  JHEP} {\bfseries 11} (2024) 074},
  \href{http://arxiv.org/abs/2409.12942}{{\ttfamily arXiv:2409.12942
  [hep-ph]}}.

\bibitem{Griest:1990kh}
K.~Griest and D.~Seckel, ``{Three exceptions in the calculation of relic
  abundances},'' \href{http://dx.doi.org/10.1103/PhysRevD.43.3191}{{\em Phys.
  Rev. D} {\bfseries 43} (1991) 3191--3203}.

\bibitem{Edsjo:1997bg}
J.~Edsjo and P.~Gondolo, ``{Neutralino relic density including
  coannihilations},'' \href{http://dx.doi.org/10.1103/PhysRevD.56.1879}{{\em
  Phys. Rev. D} {\bfseries 56} (1997) 1879--1894},
  \href{http://arxiv.org/abs/hep-ph/9704361}{{\ttfamily arXiv:hep-ph/9704361}}.

\bibitem{Gondolo:1990dk}
P.~Gondolo and G.~Gelmini, ``{Cosmic abundances of stable particles: Improved
  analysis},'' \href{http://dx.doi.org/10.1016/0550-3213(91)90438-4}{{\em Nucl.
  Phys. B} {\bfseries 360} (1991) 145--179}.

\bibitem{Belanger:2026asz}
G.~Belanger, A.~Belyaev, N.~Bernal, F.~Boudjema, S.~Chakraborti, A.~Goudelis,
  and A.~Pukhov, ``{micrOMEGAs 7: Beyond standard cosmology},''
  \href{http://dx.doi.org/10.1016/j.cpc.2026.110557}{{\em Comput. Phys.
  Commun.} {\bfseries 332} (2027) 110557},
  \href{http://arxiv.org/abs/2606.06645}{{\ttfamily arXiv:2606.06645
  [hep-ph]}}.

\bibitem{Kubo:2006yx}
J.~Kubo, E.~Ma, and D.~Suematsu, ``{Cold Dark Matter, Radiative Neutrino Mass,
  $\mu \to e\gamma$, and Neutrinoless Double Beta Decay},''
  \href{http://dx.doi.org/10.1016/j.physletb.2006.08.085}{{\em Phys. Lett. B}
  {\bfseries 642} (2006) 18--23},
  \href{http://arxiv.org/abs/hep-ph/0604114}{{\ttfamily arXiv:hep-ph/0604114}}.

\bibitem{Ibarra:2016dlb}
A.~Ibarra, C.~E. Yaguna, and O.~Zapata, ``{Direct Detection of Fermion Dark
  Matter in the Radiative Seesaw Model},''
  \href{http://dx.doi.org/10.1103/PhysRevD.93.035012}{{\em Phys. Rev. D}
  {\bfseries 93} no.~3, (2016) 035012},
  \href{http://arxiv.org/abs/1601.01163}{{\ttfamily arXiv:1601.01163
  [hep-ph]}}.

\bibitem{Liu:2022byu}
J.~Liu, Z.-L. Han, Y.~Jin, and H.~Li, ``{Unraveling the Scotogenic model at
  muon collider},'' \href{http://dx.doi.org/10.1007/JHEP12(2022)057}{{\em JHEP}
  {\bfseries 12} (2022) 057}, \href{http://arxiv.org/abs/2207.07382}{{\ttfamily
  arXiv:2207.07382 [hep-ph]}}.

\bibitem{Schmidt:2012yg}
D.~Schmidt, T.~Schwetz, and T.~Toma, ``{Direct Detection of Leptophilic Dark
  Matter in a Model with Radiative Neutrino Masses},''
  \href{http://dx.doi.org/10.1103/PhysRevD.85.073009}{{\em Phys. Rev. D}
  {\bfseries 85} (2012) 073009},
  \href{http://arxiv.org/abs/1201.0906}{{\ttfamily arXiv:1201.0906 [hep-ph]}}.

\bibitem{Bringmann:2007nk}
T.~Bringmann, L.~Bergstrom, and J.~Edsjo, ``{New Gamma-Ray Contributions to
  Supersymmetric Dark Matter Annihilation},''
  \href{http://dx.doi.org/10.1088/1126-6708/2008/01/049}{{\em JHEP} {\bfseries
  01} (2008) 049}, \href{http://arxiv.org/abs/0710.3169}{{\ttfamily
  arXiv:0710.3169 [hep-ph]}}.

\bibitem{Garny:2015wea}
M.~Garny, A.~Ibarra, and S.~Vogl, ``{Signatures of Majorana dark matter with
  t-channel mediators},''
  \href{http://dx.doi.org/10.1142/S0218271815300190}{{\em Int. J. Mod. Phys. D}
  {\bfseries 24} no.~07, (2015) 1530019},
  \href{http://arxiv.org/abs/1503.01500}{{\ttfamily arXiv:1503.01500
  [hep-ph]}}.

\bibitem{deBoer:2021pon}
T.~de~Boer, R.~Busse, A.~Kappes, M.~Klasen, and S.~Zeinstra, ``{Indirect
  detection constraints on the scotogenic dark matter model},''
  \href{http://dx.doi.org/10.1088/1475-7516/2021/08/038}{{\em JCAP} {\bfseries
  08} (2021) 038}, \href{http://arxiv.org/abs/2105.04899}{{\ttfamily
  arXiv:2105.04899 [hep-ph]}}.

\bibitem{Kolb:1990vq}
E.~W. Kolb and M.~S. Turner,
  \href{http://dx.doi.org/10.1201/9780429492860}{{\em {The Early Universe}}},
  vol.~69.
\newblock Taylor and Francis, 5, 2019.

\bibitem{Jungman:1995df}
G.~Jungman, M.~Kamionkowski, and K.~Griest, ``{Supersymmetric dark matter},''
  \href{http://dx.doi.org/10.1016/0370-1573(95)00058-5}{{\em Phys. Rept.}
  {\bfseries 267} (1996) 195--373},
  \href{http://arxiv.org/abs/hep-ph/9506380}{{\ttfamily arXiv:hep-ph/9506380}}.

\bibitem{Steigman:2012nb}
G.~Steigman, B.~Dasgupta, and J.~F. Beacom, ``{Precise Relic WIMP Abundance and
  its Impact on Searches for Dark Matter Annihilation},''
  \href{http://dx.doi.org/10.1103/PhysRevD.86.023506}{{\em Phys. Rev. D}
  {\bfseries 86} (2012) 023506},
  \href{http://arxiv.org/abs/1204.3622}{{\ttfamily arXiv:1204.3622 [hep-ph]}}.

\bibitem{LopezHonorez:2006gr}
L.~Lopez~Honorez, E.~Nezri, J.~F. Oliver, and M.~H.~G. Tytgat, ``{The Inert
  Doublet Model: An Archetype for Dark Matter},''
  \href{http://dx.doi.org/10.1088/1475-7516/2007/02/028}{{\em JCAP} {\bfseries
  02} (2007) 028}, \href{http://arxiv.org/abs/hep-ph/0612275}{{\ttfamily
  arXiv:hep-ph/0612275}}.

\bibitem{Hambye:2009pw}
T.~Hambye, F.~S. Ling, L.~Lopez~Honorez, and J.~Rocher, ``{Scalar Multiplet
  Dark Matter},'' \href{http://dx.doi.org/10.1007/JHEP05(2010)066}{{\em JHEP}
  {\bfseries 07} (2009) 090}, \href{http://arxiv.org/abs/0903.4010}{{\ttfamily
  arXiv:0903.4010 [hep-ph]}}. [Erratum: JHEP 05, 066 (2010)].

\bibitem{Suematsu:2009ww}
D.~Suematsu, T.~Toma, and T.~Yoshida, ``{Reconciliation of CDM abundance and mu
  ---{\ensuremath{>}} e gamma in a radiative seesaw model},''
  \href{http://dx.doi.org/10.1103/PhysRevD.79.093004}{{\em Phys. Rev. D}
  {\bfseries 79} (2009) 093004},
  \href{http://arxiv.org/abs/0903.0287}{{\ttfamily arXiv:0903.0287 [hep-ph]}}.

\bibitem{Hagedorn:2018spx}
C.~Hagedorn, J.~Herrero-Garc{\'\i}a, E.~Molinaro, and M.~A. Schmidt,
  ``{Phenomenology of the Generalised Scotogenic Model with Fermionic Dark
  Matter},'' \href{http://dx.doi.org/10.1007/JHEP11(2018)103}{{\em JHEP}
  {\bfseries 11} (2018) 103}, \href{http://arxiv.org/abs/1804.04117}{{\ttfamily
  arXiv:1804.04117 [hep-ph]}}.

\bibitem{Chung:2007vz}
D.~J.~H. Chung, L.~L. Everett, and K.~T. Matchev, ``{Inflationary cosmology
  connecting dark energy and dark matter},''
  \href{http://dx.doi.org/10.1103/PhysRevD.76.103530}{{\em Phys. Rev. D}
  {\bfseries 76} (2007) 103530},
  \href{http://arxiv.org/abs/0704.3285}{{\ttfamily arXiv:0704.3285 [hep-ph]}}.

\bibitem{Co:2019wyp}
R.~T. Co and K.~Harigaya, ``{Axiogenesis},''
  \href{http://dx.doi.org/10.1103/PhysRevLett.124.111602}{{\em Phys. Rev.
  Lett.} {\bfseries 124} no.~11, (2020) 111602},
  \href{http://arxiv.org/abs/1910.02080}{{\ttfamily arXiv:1910.02080
  [hep-ph]}}.

\bibitem{Co:2021lkc}
R.~T. Co, D.~Dunsky, N.~Fernandez, A.~Ghalsasi, L.~J. Hall, K.~Harigaya, and
  J.~Shelton, ``{Gravitational wave and CMB probes of axion kination},''
  \href{http://dx.doi.org/10.1007/JHEP09(2022)116}{{\em JHEP} {\bfseries 09}
  (2022) 116}, \href{http://arxiv.org/abs/2108.09299}{{\ttfamily
  arXiv:2108.09299 [hep-ph]}}.

\bibitem{Gouttenoire:2021jhk}
Y.~Gouttenoire, G.~Servant, and P.~Simakachorn, ``{Kination cosmology from
  scalar fields and gravitational-wave signatures},''
  \href{http://arxiv.org/abs/2111.01150}{{\ttfamily arXiv:2111.01150
  [hep-ph]}}.

\bibitem{DEramo:2017gpl}
F.~D'Eramo, N.~Fernandez, and S.~Profumo, ``{When the Universe Expands Too
  Fast: Relentless Dark Matter},''
  \href{http://dx.doi.org/10.1088/1475-7516/2017/05/012}{{\em JCAP} {\bfseries
  05} (2017) 012}, \href{http://arxiv.org/abs/1703.04793}{{\ttfamily
  arXiv:1703.04793 [hep-ph]}}.

\bibitem{DEramo:2017ecx}
F.~D'Eramo, N.~Fernandez, and S.~Profumo, ``{Dark Matter Freeze-in Production
  in Fast-Expanding Universes},''
  \href{http://dx.doi.org/10.1088/1475-7516/2018/02/046}{{\em JCAP} {\bfseries
  02} (2018) 046}, \href{http://arxiv.org/abs/1712.07453}{{\ttfamily
  arXiv:1712.07453 [hep-ph]}}.

\bibitem{Redmond:2017tja}
K.~Redmond and A.~L. Erickcek, ``{New Constraints on Dark Matter Production
  during Kination},'' \href{http://dx.doi.org/10.1103/PhysRevD.96.043511}{{\em
  Phys. Rev. D} {\bfseries 96} no.~4, (2017) 043511},
  \href{http://arxiv.org/abs/1704.01056}{{\ttfamily arXiv:1704.01056
  [hep-ph]}}.

\bibitem{Profumo:2003hq}
S.~Profumo and P.~Ullio, ``{SUSY dark matter and quintessence},''
  \href{http://dx.doi.org/10.1088/1475-7516/2003/11/006}{{\em JCAP} {\bfseries
  11} (2003) 006}, \href{http://arxiv.org/abs/hep-ph/0309220}{{\ttfamily
  arXiv:hep-ph/0309220}}.

\bibitem{Figueroa:2019paj}
D.~G. Figueroa and E.~H. Tanin, ``{Ability of LIGO and LISA to probe the
  equation of state of the early Universe},''
  \href{http://dx.doi.org/10.1088/1475-7516/2019/08/011}{{\em JCAP} {\bfseries
  08} (2019) 011}, \href{http://arxiv.org/abs/1905.11960}{{\ttfamily
  arXiv:1905.11960 [astro-ph.CO]}}.

\bibitem{Redmond:2018xty}
K.~Redmond, A.~Trezza, and A.~L. Erickcek, ``{Growth of Dark Matter
  Perturbations during Kination},''
  \href{http://dx.doi.org/10.1103/PhysRevD.98.063504}{{\em Phys. Rev. D}
  {\bfseries 98} no.~6, (2018) 063504},
  \href{http://arxiv.org/abs/1807.01327}{{\ttfamily arXiv:1807.01327
  [astro-ph.CO]}}.

\bibitem{Chun:2026tsq}
E.~J. Chun, R.~Kumar, S.~Mandal, and A.~Roy, ``{From Kination to Detection:
  Scotogenic Scalar Dark Matter},''
  \href{http://arxiv.org/abs/2611.00930}{{\ttfamily arXiv:2611.00930
  [hep-ph]}}.

\bibitem{Alloul:2013bka}
A.~Alloul, N.~D. Christensen, C.~Degrande, C.~Duhr, and B.~Fuks, ``{FeynRules
  2.0 - A complete toolbox for tree-level phenomenology},''
  \href{http://dx.doi.org/10.1016/j.cpc.2014.04.012}{{\em Comput. Phys.
  Commun.} {\bfseries 185} (2014) 2250--2300},
  \href{http://arxiv.org/abs/1310.1921}{{\ttfamily arXiv:1310.1921 [hep-ph]}}.

\bibitem{Degrande:2011ua}
C.~Degrande, C.~Duhr, B.~Fuks, D.~Grellscheid, O.~Mattelaer, and T.~Reiter,
  ``{UFO - The Universal FeynRules Output},''
  \href{http://dx.doi.org/10.1016/j.cpc.2012.01.022}{{\em Comput. Phys.
  Commun.} {\bfseries 183} (2012) 1201--1214},
  \href{http://arxiv.org/abs/1108.2040}{{\ttfamily arXiv:1108.2040 [hep-ph]}}.

\bibitem{Alwall:2014hca}
J.~Alwall, R.~Frederix, S.~Frixione, V.~Hirschi, F.~Maltoni, O.~Mattelaer,
  H.~S. Shao, T.~Stelzer, P.~Torrielli, and M.~Zaro, ``{The automated
  computation of tree-level and next-to-leading order differential cross
  sections, and their matching to parton shower simulations},''
  \href{http://dx.doi.org/10.1007/JHEP07(2014)079}{{\em JHEP} {\bfseries 07}
  (2014) 079}, \href{http://arxiv.org/abs/1405.0301}{{\ttfamily arXiv:1405.0301
  [hep-ph]}}.

\bibitem{Bierlich:2022pfr}
C.~Bierlich {\em et~al.}, ``{A comprehensive guide to the physics and usage of
  PYTHIA 8.3},'' \href{http://dx.doi.org/10.21468/SciPostPhysCodeb.8}{{\em
  SciPost Phys. Codeb.} {\bfseries 2022} (2022) 8},
  \href{http://arxiv.org/abs/2203.11601}{{\ttfamily arXiv:2203.11601
  [hep-ph]}}.

\bibitem{deFavereau:2013fsa}
{\bfseries DELPHES 3} Collaboration, J.~de~Favereau, C.~Delaere, P.~Demin,
  A.~Giammanco, V.~Lema{\^\i}tre, A.~Mertens, and M.~Selvaggi, ``{DELPHES 3, A
  modular framework for fast simulation of a generic collider experiment},''
  \href{http://dx.doi.org/10.1007/JHEP02(2014)057}{{\em JHEP} {\bfseries 02}
  (2014) 057}, \href{http://arxiv.org/abs/1307.6346}{{\ttfamily arXiv:1307.6346
  [hep-ex]}}.

\bibitem{Boronat:2016tgd}
M.~Boronat, J.~Fuster, I.~Garcia, P.~Roloff, R.~Simoniello, and M.~Vos, ``{Jet
  reconstruction at high-energy electron{\textendash}positron colliders},''
  \href{http://dx.doi.org/10.1140/epjc/s10052-018-5594-6}{{\em Eur. Phys. J. C}
  {\bfseries 78} no.~2, (2018) 144},
  \href{http://arxiv.org/abs/1607.05039}{{\ttfamily arXiv:1607.05039
  [hep-ex]}}.

\bibitem{Costantini:2020stv}
A.~Costantini, F.~De~Lillo, F.~Maltoni, L.~Mantani, O.~Mattelaer, R.~Ruiz, and
  X.~Zhao, ``{Vector boson fusion at multi-TeV muon colliders},''
  \href{http://dx.doi.org/10.1007/JHEP09(2020)080}{{\em JHEP} {\bfseries 09}
  (2020) 080}, \href{http://arxiv.org/abs/2005.10289}{{\ttfamily
  arXiv:2005.10289 [hep-ph]}}.

\bibitem{Han:2020uid}
T.~Han, Y.~Ma, and K.~Xie, ``{High energy leptonic collisions and electroweak
  parton distribution functions},''
  \href{http://dx.doi.org/10.1103/PhysRevD.103.L031301}{{\em Phys. Rev. D}
  {\bfseries 103} no.~3, (2021) L031301},
  \href{http://arxiv.org/abs/2007.14300}{{\ttfamily arXiv:2007.14300
  [hep-ph]}}.

\bibitem{Accettura:2023ked}
C.~Accettura {\em et~al.}, ``{Towards a muon collider},''
  \href{http://dx.doi.org/10.1140/epjc/s10052-023-11889-x}{{\em Eur. Phys. J.
  C} {\bfseries 83} no.~9, (2023) 864},
  \href{http://arxiv.org/abs/2303.08533}{{\ttfamily arXiv:2303.08533
  [physics.acc-ph]}}. [Erratum: Eur.Phys.J.C 84, 36 (2024)].

\bibitem{MAIA:2025hzm}
{\bfseries MAIA} Collaboration, C.~Bell {\em et~al.}, ``{MAIA: A new detector
  concept for a 10 TeV muon collider},''
  \href{http://arxiv.org/abs/2502.00181}{{\ttfamily arXiv:2502.00181
  [hep-ex]}}.

\bibitem{Andreetto:2025mrd}
P.~Andreetto {\em et~al.}, ``{Music: a multi-purpose detector concept for
  physics at the 10 TeV muon collider},''
  \href{http://dx.doi.org/10.1140/epjc/s10052-026-15654-8}{{\em Eur. Phys. J.
  C} {\bfseries 86} no.~5, (2026) 554},
  \href{http://arxiv.org/abs/2511.23273}{{\ttfamily arXiv:2511.23273
  [hep-ex]}}.

\bibitem{Bartosik:2020xwr}
N.~Bartosik {\em et~al.}, ``{Detector and Physics Performance at a Muon
  Collider},'' \href{http://dx.doi.org/10.1088/1748-0221/15/05/P05001}{{\em
  JINST} {\bfseries 15} no.~05, (2020) P05001},
  \href{http://arxiv.org/abs/2001.04431}{{\ttfamily arXiv:2001.04431
  [hep-ex]}}.

\bibitem{Cowan:2010js}
G.~Cowan, K.~Cranmer, E.~Gross, and O.~Vitells, ``{Asymptotic formulae for
  likelihood-based tests of new physics},''
  \href{http://dx.doi.org/10.1140/epjc/s10052-011-1554-0}{{\em Eur. Phys. J. C}
  {\bfseries 71} (2011) 1554}, \href{http://arxiv.org/abs/1007.1727}{{\ttfamily
  arXiv:1007.1727 [physics.data-an]}}. [Erratum: Eur.Phys.J.C 73, 2501 (2013)].

\end{thebibliography}\endgroup
\end{document}